\documentclass[twocolumn]{aastex631}

\usepackage{url}
\usepackage{graphicx}
\usepackage{amsmath}
\usepackage{xcolor}
\usepackage{ifthen}

\newboolean{clean}
\setboolean{clean}{true}   %

\ifthenelse{\boolean{clean}}{%
  \newcommand{\jf}[1]{}
  \newcommand{\ef}[1]{}
  \newcommand{\dmj}[1]{}
  \newcommand{\notice}[1]{}%
}{%
  \newcommand{\jf}[1]{\textcolor{red}{[JF: #1]}}
  \newcommand{\ef}[1]{\textcolor{blue}{[EF: #1]}}
  \newcommand{\dmj}[1]{\textcolor{orange}{[DJ: #1]}}
  \newcommand{\notice}[1]{\textcolor{blue}{NOTICE: #1}}%
}

\begin{document}

\title{Soft X-ray Spectra of the Supernova Remnant Cassiopeia~A with the Micro-X Sounding Rocket}

\collaboration{999}{(The Micro-X Collaboration)}

\newcommand{\gsfc}{\affiliation{NASA Goddard Space Flight Center, Greenbelt, MD, USA}}
\newcommand{\umbc}{\affiliation{University of Maryland Baltimore County, Baltimore, MD, USA}}
\newcommand{\nwu}{\affiliation{Department of Physics and Astronomy, Northwestern University, Evanston, IL, USA}}
\newcommand{\kavli}{\affiliation{MIT Kavli Institute, Massachusetts Institute of Technology, Cambridge, MA, USA}}
\newcommand{\nistb}{\affiliation{National Institute of Standards and Technology, Boulder, CO, USA}}
\newcommand{\nistg}{\affiliation{National Institute of Standards and Technology, Gaithersburg, MD, USA}}
\newcommand{\llnl}{\affiliation{Lawrence Livermore National Laboratory, Livermore, CA, USA}}

\author[0000-0002-9159-6561]{Joshua~Fuhrman}
\umbc
\gsfc
\correspondingauthor{Joshua Fuhrman}
\email{joshua.d.fuhrman@nasa.gov}

\author[0000-0002-9247-3010]{Joseph~S.~Adams}
\gsfc

\author{Robert~Baker}
\gsfc

\author{Simon~R.~Bandler}
\gsfc

\author{No\"emie~Bastidon}
\nwu

\author[0000-0002-0394-3173]{Daniel~Castro}
\kavli

\author[0000-0002-7601-1860]{Meredith~E.~Danowski}
\nwu

\author[0000-0003-1107-6441]{William~B.~Doriese}
\nistb

\author[0000-0003-3894-5889]{Megan~E.~Eckart}
\llnl

\author[0000-0001-9285-5556]{Enectal\'i~Figueroa-Feliciano}
\nwu

\author[0000-0001-5268-8423]{David~C.~Goldfinger}
\nwu

\author[0000-0003-3469-7072]{Sophia~E.~Haight}
\nwu

\author[0000-0003-4081-6322]{Sarah~N.~T.~Heine}
\kavli

\author{Gene~Hilton}
\nistb

\author[0000-0003-3057-1536]{Antonia~J.~F.~Hubbard}
\llnl

\author[0000-0002-7601-1860]{Daniel~M.~Jardin}
\nwu
\nistg

\author[0009-0007-2283-3336]{Richard~L.~Kelley}
\gsfc

\author[0000-0001-9464-4103]{Caroline~A.~Kilbourne}
\gsfc

\author{Steven~W.~Leman}
\kavli

\author[0000-0002-8608-2056]{Ren\'ee~E.~Manzagol-Harwood}
\nwu

\author[0000-0001-5170-4567]{Dan~McCammon}
\affiliation{University of Wisconsin, Madison, WI, USA}

\author{Philip~H.~H.~Oakley}
\kavli

\author[0000-0002-6054-3432]{Takashi~Okajima}
\gsfc

\author[0000-0002-6374-1119]{Frederick~Scott~Porter}
\gsfc

\author[0000-0001-8505-4638]{Carl~D.~Reintsema}
\nistb

\author{John~Rutherford}
\kavli

\author[0000-0003-4463-6011]{Tarek~Saab}
\affiliation{Department of Physics, University of Florida, Gainesville, FL, USA}

\author[0000-0001-5774-1633]{Kosuke~Sato}
\kavli

\author{Peter~Serlemitsos}
\gsfc

\author{Stephen~J.~Smith}
\gsfc

\author[0000-0002-1367-4229]{Yang~Soong}
\gsfc

\author{Joel~Ullom}
\nistb

\author[0000-0002-7311-2439]{Patrick~Wikus}
\kavli

\begin{abstract}

On August 21, 2022, the Micro-X sounding rocket made the first astrophysical observation with transition-edge sensor (TES) microcalorimeters in space, measuring a remnant-integrated 0.7--2.5 keV spectrum of the supernova remnant Cassiopeia A (Cas A). Micro-X carries a 128-pixel TES microcalorimeter array read out by time-division multiplexed superconducting quantum interference device (SQUID) amplifiers, with a Wolter Type I X-ray mirror providing a 12~arcmin~$\times$~12~arcmin field of view. The flight demonstrates the TES detector and readout technology planned for future missions such as the European Space Agency's New Advanced Telescope for High-ENergy Astrophysics (NewAthena) and its X-ray Integral Field Unit (X-IFU) instrument. The telescope performed as designed and the flight met its comprehensive success criteria. The co-added energy resolution is 8.4 eV FWHM at the calibration lines and at most 11.9 eV across the science band. The band covers the Ne, Mg, Si, and Fe-L emission below 2 keV, complementing recent XRISM/Resolve observations of Cas A. The spectrum is well described by a 1.92~keV plane-parallel shock, a separate Fe-rich ejecta component, and a non-thermal power law, giving full-remnant ejecta mass ratios of Mg/Si~$=0.158$, Ne/Si~$=0.215$, and S/Si~$=0.760$. Because the spectrum requires continuum beyond a single thermal plasma, we tested several continuum models; across those that include a non-thermal component, Mg/Si changes by $\lesssim$6\% and Ne/Si by $\lesssim$20\%. We also detected 23 events with coincident pulses across the array, consistent with cosmic-ray interactions in the detector chip.

\end{abstract}


\section{Introduction}
\label{sec:Intro}

Micro-X is an X-ray space telescope and sounding rocket payload that observed the supernova remnant (SNR) Cassiopeia~A (Cas~A) on August 21, 2022. Its detector is a 128-pixel microcalorimeter array designed for high-resolution X-ray spectroscopy of extended sources. Micro-X first flew in 2018, becoming the first mission to operate transition-edge sensor (TES) microcalorimeters and their time-division multiplexed (TDM) superconducting quantum interference device (SQUID) readout in space, but an attitude control system failure prevented an astrophysical observation~\citep{flight1}. The second flight was a comprehensive success and returned the first astrophysical data collected with this technology. Earlier space microcalorimeters used silicon thermistors: the X-ray Quantum Calorimeter (XQC) sounding rocket~\citep{mccammon2002}, the Hitomi Soft X-ray Spectrometer (SXS)~\citep{Hitomi_2018, HitomiSXS}, and its successor, the Resolve instrument on the X-Ray Imaging and Spectroscopy Mission (XRISM)~\citep{XRISM-1, XRISM-RESOLVE-1}. Future X-ray instruments are instead based on TES microcalorimeters. These include the X-ray Integral Field Unit (X-IFU)~\citep{NewAthena-XIFU-1} on the New Advanced Telescope for High-ENergy Astrophysics (NewAthena)~\citep{NewAthena-1} and the instruments of the proposed Lynx~\citep{Lynx_2019,Lynx_2018} and Line Emission Mapper (LEM)~\citep{LEM1, LEM2} missions. Micro-X therefore provides flight heritage for the TES detector and SQUID readout technology of these missions. On its second flight, Micro-X measured a remnant-integrated soft X-ray spectrum (0.7 keV to 2.5 keV) of Cas A with an energy resolution of at most 11.9 eV FWHM across the band. That band complements the recent XRISM/Resolve observations of Cas~A, as discussed below.

Cas~A is the youngest known core-collapse SNR in the Galaxy and one of the most studied diffuse objects in the X-ray sky, which makes it an ideal target for early observations with non-dispersive microcalorimeter arrays. It is the remnant of a Type~IIb supernova~\citep{Krause:2008} that exploded around the year 1681~\citep{Fesen:2006}. Its progenitor had lost most of its hydrogen envelope before core collapse, and the remnant is oxygen-rich. The X-ray emission is dominated by shocked ejecta in non-equilibrium ionization (NEI)~\citep{Hwang2012, Rutherford:2013a}. The soft X-ray spectrum therefore consists mainly of lines from highly ionized Si, S, and other $\alpha$ elements, together with Fe-L emission from Fe-rich ejecta. Spatially resolved charge-coupled device (CCD) studies show that Si, S, Ar, and Ca are tightly correlated across the remnant~\citep{Willingale:2002}. The Fe-rich ejecta, by contrast, are concentrated in distinct clumps, some of which lie outside the Si-rich material~\citep{Hughes2000, Hwang2003, Hwang2012}. 

The continuum of Cas A combines thermal bremsstrahlung from shock-heated plasma with non-thermal synchrotron emission from the forward shock \citep{Gotthelf2001, Vink:2003} and the reverse shock \citep{HelderVink2008, Uchiyama2008}. Because the two components have similar slopes below $\sim$10 keV, their relative contributions remain uncertain \citep{HelderVink2008, Maeda2009}, as does the composition of the plasma that supplies the free electrons for the thermal continuum \citep{Vink:1996, Laming:2003, Hwang2012}. Elemental abundances are measured against this continuum, so both uncertainties propagate directly into the inferred ejecta composition (Section~\ref{sec:continuum}). A remnant-integrated spectrum with resolved lines offers a way to test them.

Chandra High-Energy Transmission Grating (HETG) studies of small, bright knots have diagnosed the plasma conditions in these structures~\citep{Lazendic:2006, Rutherford:2013a}, focusing on the prominent Si He$\alpha$ triplet. The knots span electron temperatures of $\sim$0.7~keV to $\sim$5~keV and bulk line-of-sight velocities of roughly $-2600$~km~s$^{-1}$ to $+4300$~km~s$^{-1}$. Doppler mapping of the optical ejecta finds a similar range of $-4000$~km~s$^{-1}$ to $+6000$~km~s$^{-1}$~\citep{Milisavljevic2013}, and the forward shock expands at a mean speed of 5800~km~s$^{-1}~\pm$~760~km~s$^{-1}$~\citep{Vink2022}. This wide range of conditions means that no single region represents the remnant as a whole. Remnant-averaged quantities, such as the emission-weighted temperature, ionization state, abundance ratios, and the velocity dispersion of the ejecta, instead require a global spectrum. These quantities are the natural point of comparison for nucleosynthesis yields and three-dimensional explosion models. They are also what future observatories will measure for unresolved or distant remnants. Until recently, global measurements of Cas~A were limited to CCD-resolution spectra, in which the line complexes that constrain these quantities are blended.

XRISM/Resolve has now opened high-resolution spectroscopy of extended sources, and Cas~A was observed in two regions, in the southeast (SE) and northwest (NW), during its performance verification phase. \citet{Plucinsky2025} present an overview of these observations. They map the spatial-spectral mixing caused by the mirror point-spread function, which is larger than a Resolve pixel, and compare recent releases of the AtomDB~\citep{atomdb} and SPEX~\citep{SPEX} atomic databases. Their spectra require two thermal components (a cooler ionizing plasma at $\sim$1~keV and a hotter plane-parallel shock at $\sim$3~keV to 4~keV) along with a non-thermal component, with separate Doppler shifts and line broadening in each thermal component. They also find that, in the SE region, the thermal/non-thermal partition of the continuum and some abundances shift substantially between atomic-data releases. \citet{Agarwal2026} extend this work with $>$350~ks of Resolve data, producing the first microcalorimeter-based maps of plasma properties in an SNR on a grid of 1~arcmin~$\times$~1~arcmin regions. Each region is fit with two pure-metal ejecta components, representing intermediate-mass and iron-group elements, plus synchrotron emission. They find that the iron-group ejecta generally move faster and are more broadened than the intermediate-mass ejecta. They also find that non-thermal emission makes up at least 47\% of the 4~keV to 6~keV continuum and dominates in the west. Further Resolve studies have mapped the Si and S Doppler velocities~\citep{Vink:2025} and the asymmetric expansion of the Fe ejecta~\citep{Bamba:2025}. Because the Resolve gate valve remains closed, its beryllium window strongly attenuates X-rays below $\sim$2~keV~\citep{Porter2025}. These observations therefore constrain Mg only weakly, Ne not at all, and the Si He$\alpha$ complex is attenuated. Micro-X covers this soft band, including the Ne, Mg, Si, and Fe-L emission. Its 12~arcmin~$\times$~12~arcmin field of view also captures the entire remnant in a single pointing. The two observations together span the soft and hard X-ray bands at microcalorimeter resolution.

Here we present the measurement conditions, data, instrument response, and spectral modeling of the Micro-X observation of Cas~A. Section~\ref{sec:Rocket} gives a brief overview of the key instrument subsystems and their performance relevant to the science observation; a complete description of the instrument is given by~\citet{flight1} and~\citet{FuhrmanThesis}. Section~\ref{sec:Detector} discusses the performance and energy resolution of the TES detectors, the pulse-processing techniques used to recover data lost in flight, and the generation of the instrument response files. Section~\ref{sec:CasA} presents the spectral modeling of Cas~A. That section covers the global plasma state and ejecta mass ratios, the origin of the X-ray continuum, and limits on charge exchange, motivated by its detection with Resolve in N132D~\citep{Gu2025}. We conclude in Section~\ref{sec:cosmic-rays} with the cosmic-ray interactions observed in the detector array.

\section{Rocket Systems and Performance}
\label{sec:Rocket}

This section is a brief overview of the flight system. For a complete review of the instrument, see \citet{flight1}, and for additional details on the 2022 flight operations, procedures, and performance, see \citet{FuhrmanThesis}.

\begin{figure*}[htbp]
    \begin{center}
        \includegraphics[width=0.95\textwidth]{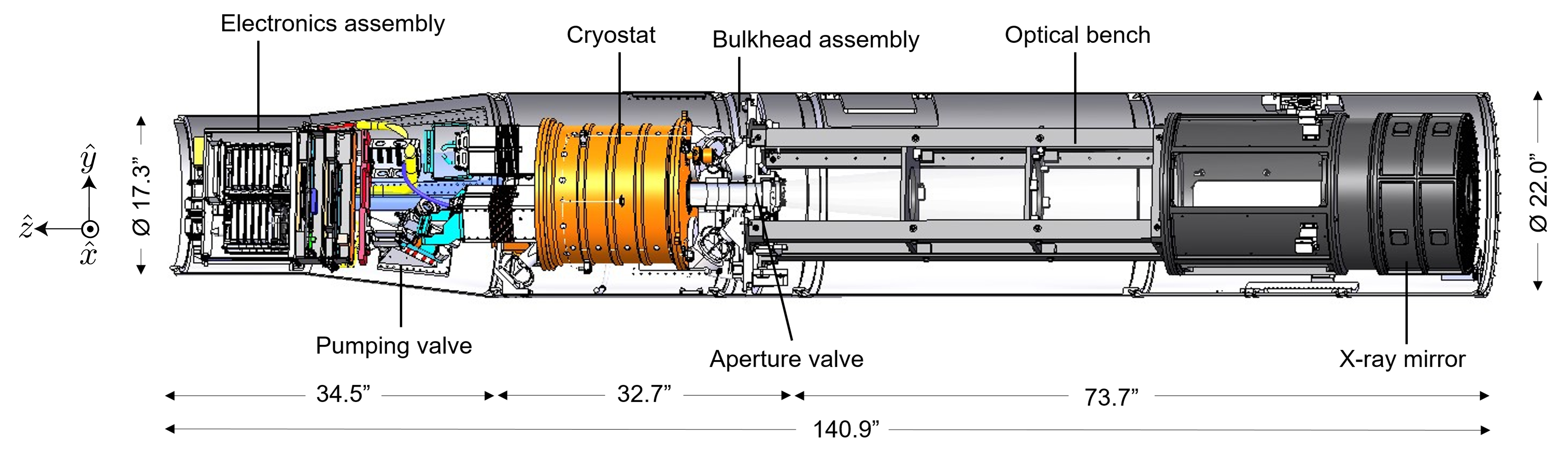}
    \end{center}
    \caption{CAD rendering of the Micro-X science instrument. The NASA-provided sounding rocket flight systems that attach to the forward end (left) and the two-stage thruster that attaches to the aft end (right) are not shown.}
    \label{fig:MicroX_CAD}
\end{figure*}

A diagram of the Micro-X science instrument is shown in Figure~\ref{fig:MicroX_CAD}. The TES array is housed in the central cryostat to maintain its 75~mK operating temperature. Above the cryostat sits the electronics assembly responsible for controlling the cryostat refrigeration cycle, providing detector bias and readout signals, and collecting and demultiplexing the detector outputs. The electronics section connects to the telemetry systems in the NASA Sounding Rocket Operations Contract (NSROC) portion of the payload (not shown). On the aft end of the cryostat is a bulkhead assembly with an aperture valve that maintains the vacuum state of the cryostat on the ground and opens in space to allow X-rays to reach the detectors. The X-ray mirror is supported by an optical bench fixed to the aft side of the bulkhead.

\begin{figure}[htbp]
    \centering
    \includegraphics[width=\columnwidth]{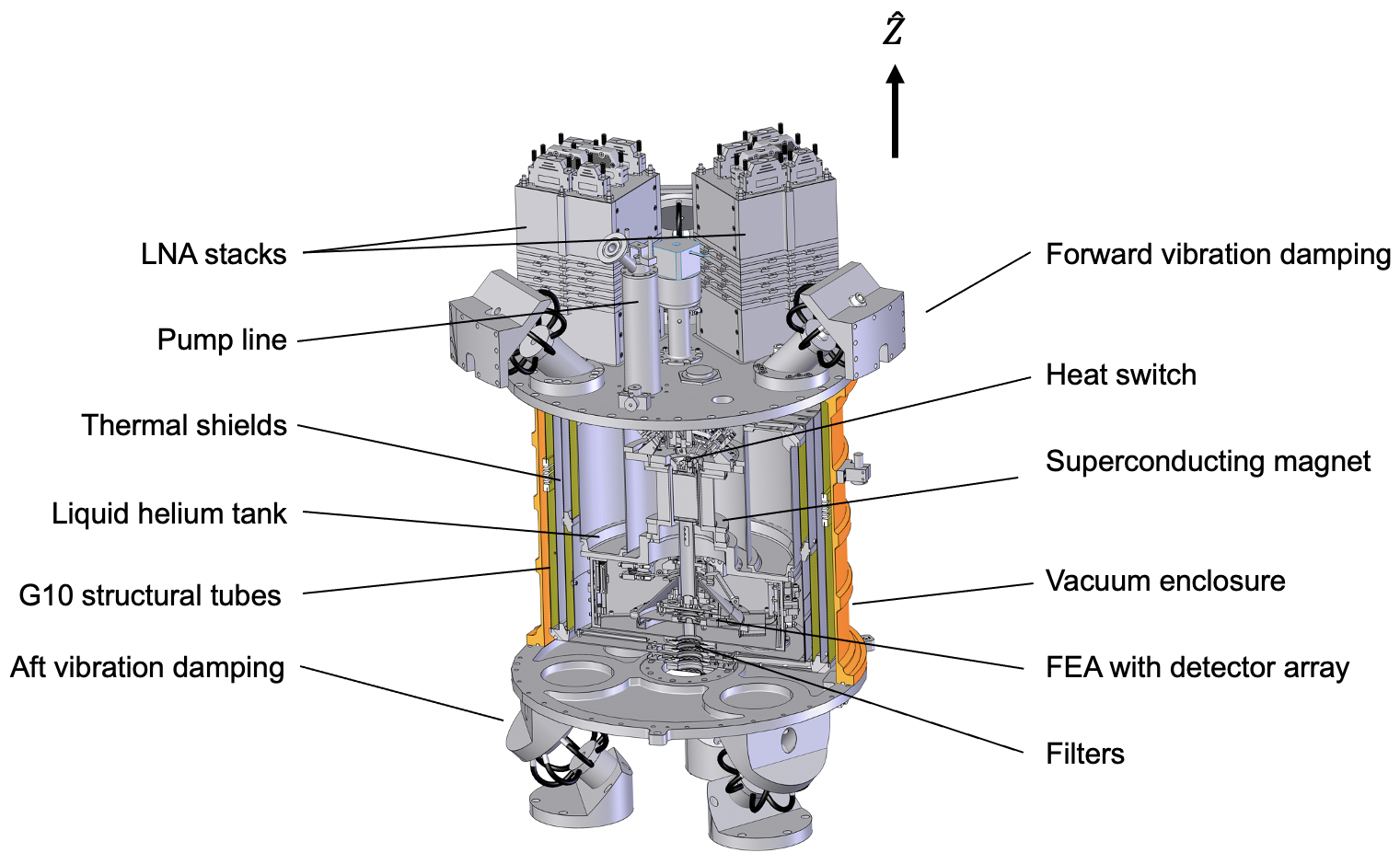}
    \caption{CAD rendering of the Micro-X cryostat. The detector array is housed in the FEA, which is suspended within several nested thermal shields. The entire cryostat sits on vibration dampers to isolate it from the strong vibrations of the rocket skin during powered flight. LNA stacks on the forward end (top) interface with the electronics assembly, while IR filters on the aft end (bottom) allow X-rays to enter the cryostat from the optics assembly.}
    \label{fig:cryostat}
\end{figure}

The internal cryostat structure is shown in Figure~\ref{fig:cryostat}. The cryostat is mechanically attached to the rocket skin through six wire-rope vibration isolators mounted at the top and bottom of the cryostat. Low-noise amplifier (LNA) stacks sit on top of the cryostat and interface between the cryostat and electronics assembly. Inside, layers of thermal shielding connect to G10 structural tubes to create the structure and passive insulation of the cryostat. The G10 tubes attach to a liquid helium (LHe) tank that is pumped to 1.5~K and provides the cold bath for an adiabatic demagnetization refrigerator (ADR). A mechanical heat switch controls the thermal contact between the ADR and the LHe bath as part of the refrigeration cycle. A stack of infrared (IR) blocking filters is placed in the optical path from the aperture valve to the detectors to allow X-ray transmission but prevent IR radiation from warming the detectors or adding shot noise. 

\begin{figure}[htbp]
    \includegraphics[width=\columnwidth]{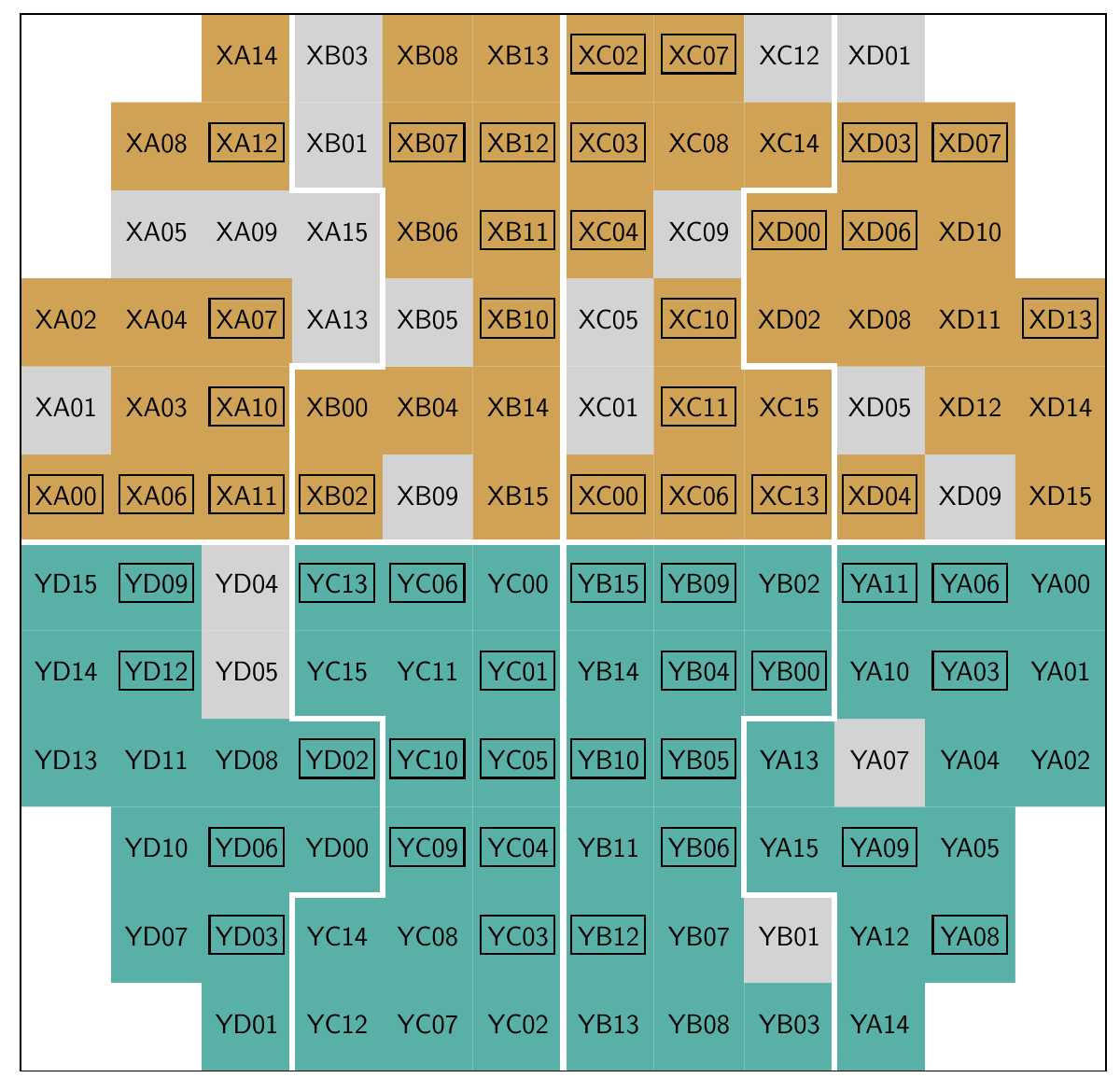}
    \caption{Naming convention and physical layout of the 128 Micro-X pixels, designated by readout chain (X and Y, shown in orange and blue, respectively), TDM readout column (A--D, separated by white borders), and timing row (0--15). Pixels in the flight pixel mask that are transmitted via telemetry are indicated with boxes, and known bad pixels are colored gray.
    }
    \label{fig:pixmask}
\end{figure}

The TES array is housed in an enclosure called the front-end assembly (FEA), which is mechanically and thermally connected to the ADR. A superconducting shield around the FEA protects the TESs and superconducting readout from both the ambient magnetic field and the magnetic field created by the ADR magnet. A KCl X-ray fluorescence source sits adjacent to the FEA, inside the superconducting shield, and is used for on-board detector calibration before, during, and after flight. It is excited by a radioactive $^{55}$Fe source outside the detector sight line. The KCl source emits fluorescence X-rays corresponding to Cl K$\alpha$ (2.62~keV), Cl K$\beta$ (2.82~keV), K K$\alpha$ (3.31~keV), K K$\beta$ (3.59~keV), and a weak Mn K$\alpha$ (5.90~keV). At the time of the second Micro-X flight, the activity of the source was 6.5~mCi, producing a count rate on the array of $\sim$1~count~pixel$^{-1}$~s$^{-1}$. The TES array is divided into two halves (referred to as X and Y) with independent readout electronics for redundancy. Each detector half is arranged into four multiplexing columns (A, B, C, and D) of 16 rows each. 
The telemetry system bandwidth supports live transmission for only 26 of 64 pixels per side to the ground station during flight. Data from all pixels were stored in a solid-state drive in the onboard electronics stack and recovered after flight. The physical layout and multiplexing order of the array and the in-flight pixel mask are shown in Figure~\ref{fig:pixmask}.

The Micro-X sounding rocket was launched from White Sands Missile Range (WSMR) with T-0 at 11:30~PM local time on August 21, 2022.
The flight timeline is shown in Table~\ref{table:countdown}. The science observation window was between T+100.4~s and T+428.8~s, when the attitude control system was holding the instrument pointing stable on Cas~A and the detectors were measuring X-rays. During the first 18~s of this window, the TES detector temperature was still stabilizing after powered flight. Events from this stabilizing period are included in the spectra discussed in Section~\ref{sec:CasA} but may have slightly degraded energy resolution.
The launch took place 1.2~km above sea level, and the rocket reached an altitude of 245.7~km at apogee. The rocket impacted the ground at T+902.2~s and was recovered downrange via helicopter the following morning.

\begin{deluxetable*}{clcl}
    \tablecaption{Timeline of the Second Micro-X Flight\label{table:countdown}}
    \tablehead{
        \colhead{Task} & \colhead{Time} & \colhead{Altitude (km)} & \colhead{Event}
        }
    \startdata
        Prepare cryogenics & T$-$9:00~hr & 1.2 & LHe transfer \\
         & T$-$8:25~hr & 1.2 & Pump down LHe tank \\
        \hline
        \multicolumn{4}{c}{\textit{NSROC operations}} \\
        \hline
        Prepare instrument & T$-$180~min & 1.2 & ADR magnet cycle \\
         & T$-$100~min & 1.2 & Tune detectors at 75~mK \\
         & T$-$10~min & 1.2 & Ramp up to 200~mK \\
         & T$-$6~min & 1.2 & Close LHe pumping valve \\
        \hline
        \textbf{Launch} & \textbf{T = 0} & 1.2 & \textbf{Ignition} \\
        \hline
        Powered flight & T+0.1~s & 1.2 & Start writing to on-board flash memory \\
         & T+43.5~s & 37.8 & \textit{Rocket motor burnout} \\
        \hline
        Prepare for observation & T+51.0~s & 52.4 & Begin ADR temperature regulation \\
         & T+62.0~s & 72.7 & \textit{Rocket de-spin} \\
         & T+64.0~s & 76.3 & \textit{ACS enabled} \\
         & T+70.0~s & 86.8 & Open LHe valve (pump on LHe) \\
         & T+72.0~s & 90.2 & Open shutter door \\
        \hline
        Science observation & T+92.2~s & $\sim$120 & Open aperture valve (open detectors to space) \\
         & T+100.4~s & 134.7 & ACS on target \\
         & \textbf{T+256.4~s} & 245.7 & \textbf{Apogee} \\
         & T+428.0~s & $\sim$110 & Close aperture valve \\
        \hline
        Prepare for re-entry & T+438.0~s & 94.9 & Close LHe pumping valve \\
         & T+438.0~s & 94.9 & Close shutter door \\
        \hline
        Descent & T+609.0~s & 4.6 & \textit{Deploy parachute} \\
         & T+835.0~s & $\sim$1.2 & ADR ramp down \\
         & T+870.0~s & $\sim$1.2 & Experiment power off \\
        \hline
        \textbf{Payload impact} & \textbf{T+902.2~s} & 1.2 & 
    \enddata
    \tablecomments{Pre-flight and flight operations prepared the instrument for the
    science observation while keeping it in a protected configuration during launch
    and impact. Flight trajectory milestones are shown in bold and NSROC events in
    italics. Times are relative to ignition (T = 0). ACS is the attitude control
    system.}
\end{deluxetable*}

\subsection{Cryogenic Performance}
\label{sec:Cryo}

The cryogenic support systems enable TES operation, which requires tight temperature control at millikelvin temperatures. Cooling is achieved by the pumped liquid helium bath and the ADR. A suite of thermometers is used to monitor the temperature of each stage inside the cryostat before and during flight. The thermometers are read out by the ADR electronics stack, and their values are packaged into a 1.5~Mbit/s housekeeping data stream transmitted to the ground station in real time. The ADR superconducting magnet current was also supplied by the electronics stack. The magnet current is modulated to precisely control the temperature of the detector assembly. See \citet{flight1} for a full description of the cryostat, LHe bath and pump design, ADR specifications, and operation. 

To achieve the best energy resolution, the TES detectors were operated at 75~mK with $\pm$10~$\mu$K temperature stability during the science observation.
However, the detector assembly must also be able to absorb a vibration-induced heat load caused by the rocket motors. The ADR absorbs more thermal energy and recovers to equilibrium more quickly at a higher magnetic field, which is set by the magnet current in the thermal control loop. To accommodate both requirements, the rocket was launched with the detectors at 200~mK and a correspondingly higher magnet current. After the second-stage rocket motor burned out at T+43.5~s, the ADR magnet current PID controller was enabled at T+51~s and the detectors began to cool to 75~mK. The first Micro-X flight launched at 300 mK; analysis of its data showed that this margin for heat absorption was unnecessary, and the lower 200 mK launch temperature shortened the time between motor burnout and stable TES temperature regulation.

The LHe temperature, monitored by a GaAs thermometer, rose slightly during the science observation, likely due to thermalization of vibrational heat produced during powered flight. The detector temperature, controlled with germanium resistance thermometer (GRT) A and independently monitored with GRT B, reached stable regulation at 75~mK~$\pm$~10~$\mu$K at T+118~s, 75~s after motor burnout and 32~s earlier than on the first flight because of the reduced launch temperature. The ADR magnet current stabilized at 205~mA during the observation window, corresponding to approximately 3~hours of hold time at 75~mK under normal laboratory conditions. See \citet{FuhrmanThesis} for a complete accounting of the thermal performance of the rocket in flight. %

\subsection{Optical Alignment}
\label{sec:Optics}

\begin{figure}[htbp]
    \centering
    \includegraphics[width=\columnwidth]{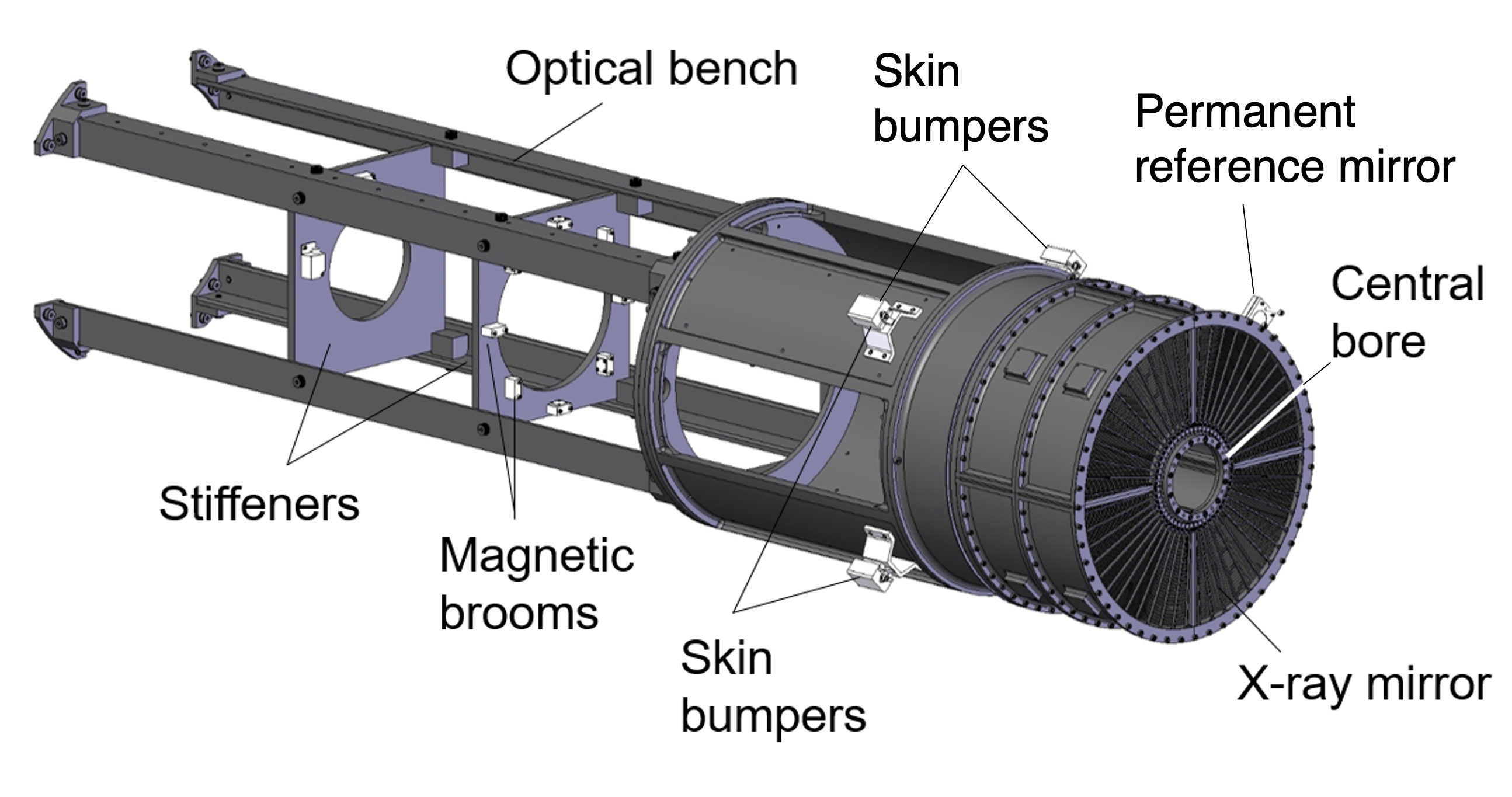}
    \caption{CAD rendering of the X-ray optical assembly. Stiffeners and skin bumpers protect the mirror from damage or misalignment due to rocket motor vibrations. Magnets mounted to the optical bench form a magnetic broom to reduce the particle flux on the detectors. A removable flat mirror that fits in the central bore (not pictured) and the permanent reference flat mirror are used to align the star tracker (not pictured) to the X-ray mirror.}
    \label{fig:Mirror}
\end{figure}

\begin{figure}[htbp]
    \centering
    \includegraphics[width=\columnwidth]{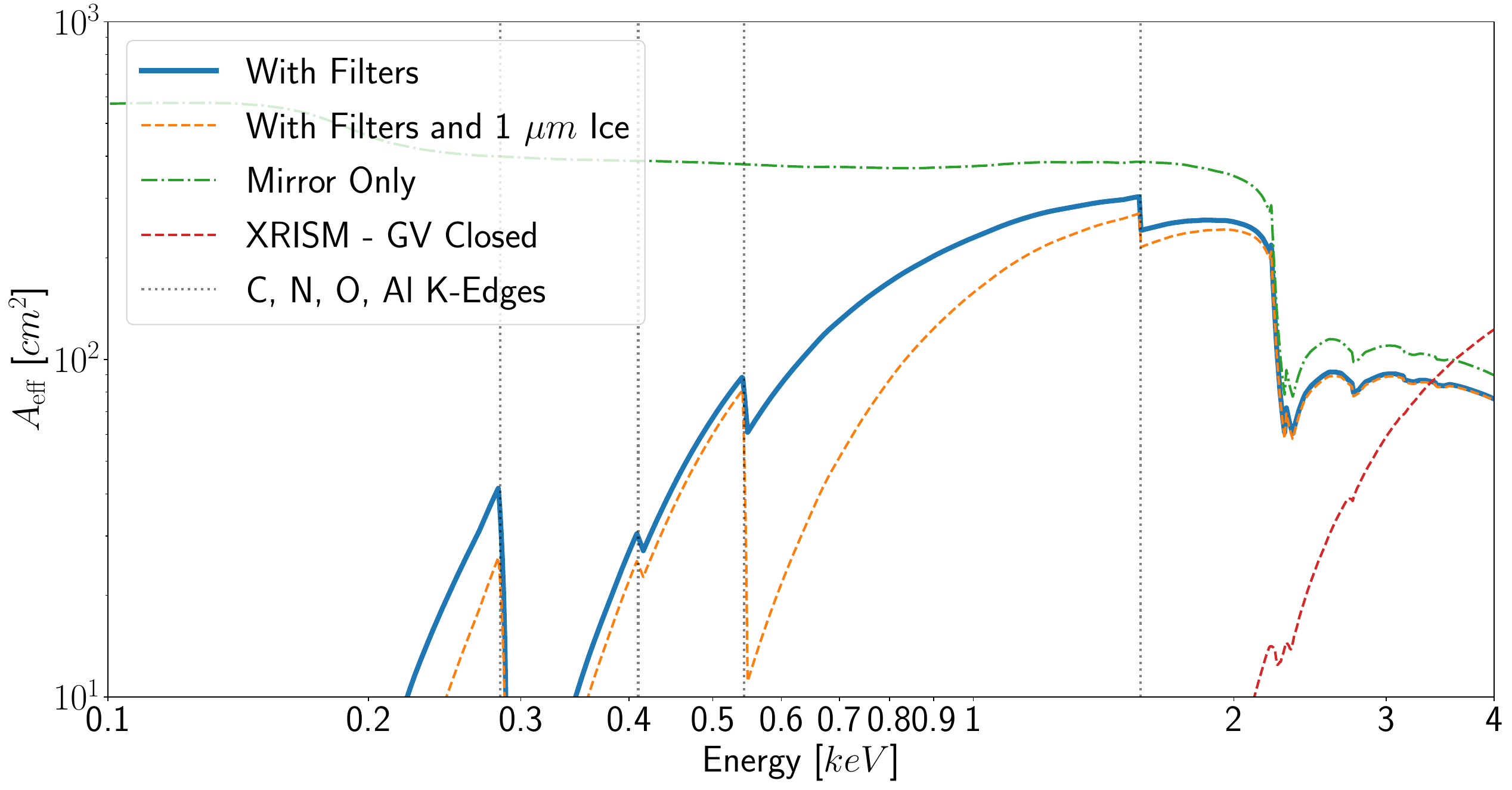}
    \caption{Effective area of the Micro-X mirror and full optical chain. The effective area at low energies is reduced by polyimide in the IR filters. Water ice contamination of the filters is possible, which primarily reduces X-ray transmission just above the oxygen K-edge at 543~eV. The XRISM/Resolve response for an on-axis point source is included to highlight how Micro-X complements the XRISM observation while the gate valve (GV) remains closed.}
    \label{fig:optics_aeff}
\end{figure}

The Micro-X optical assembly was mounted on the aft side of the hermetic bulkhead  (Figure~\ref{fig:MicroX_CAD}), which contains the aperture gate valve that opens to expose the TES array to the incoming X-rays during flight. Figure~\ref{fig:Mirror} shows the optical assembly, which consists of a rigid optical bench that supports the mirror. The X-ray mirror is a conical approximation to a Wolter Type I grazing-incidence mirror~\citep{Serlemitsos:1988} with a focal length of 2.1~m and an effective area of over 300~cm$^2$ at 1.5~keV (Figure~\ref{fig:optics_aeff}; \citealt{flight1}). The mirror housing was built at the NASA Goddard Space Flight Center in 1987 for the Supernova X-ray Spectrometer, a sounding rocket payload designed to search for X-ray emission from SN~1987A~\citep{Marshall:1987, Petre:2010}. The housing was refurbished for Micro-X and now holds 68 nested, gold-coated aluminum foils, which are spares from Astro-E2 (Suzaku)~\citep{Serlemitsos:2007, flight1}. The optical bench also comes from the Supernova X-ray Spectrometer and was shortened for Micro-X to place the focal point at the detector plane~\citep{Figueroa-Feliciano:2008, Wikus:2010, flight1}.
An ST5000 celestial star tracker, not pictured in Figure~\ref{fig:Mirror}, was mounted in the central bore of the X-ray mirror and provided pointing information to the rocket's attitude control system~\citep{Percival:2008}. The X-ray mirror must be precisely aligned to the TES array before flight to ensure X-rays from Cas~A reach the focal plane. The comprehensive success criteria required a maximum pointing error between Cas~A and the TES array of 5~\mbox{arcmin}. To meet this requirement, the pre-flight alignment error budget was set to 2.4 arcmin, leaving margin for an alignment shift in flight.

\begin{figure}[htbp]
    \centering
        \includegraphics[width=\columnwidth]{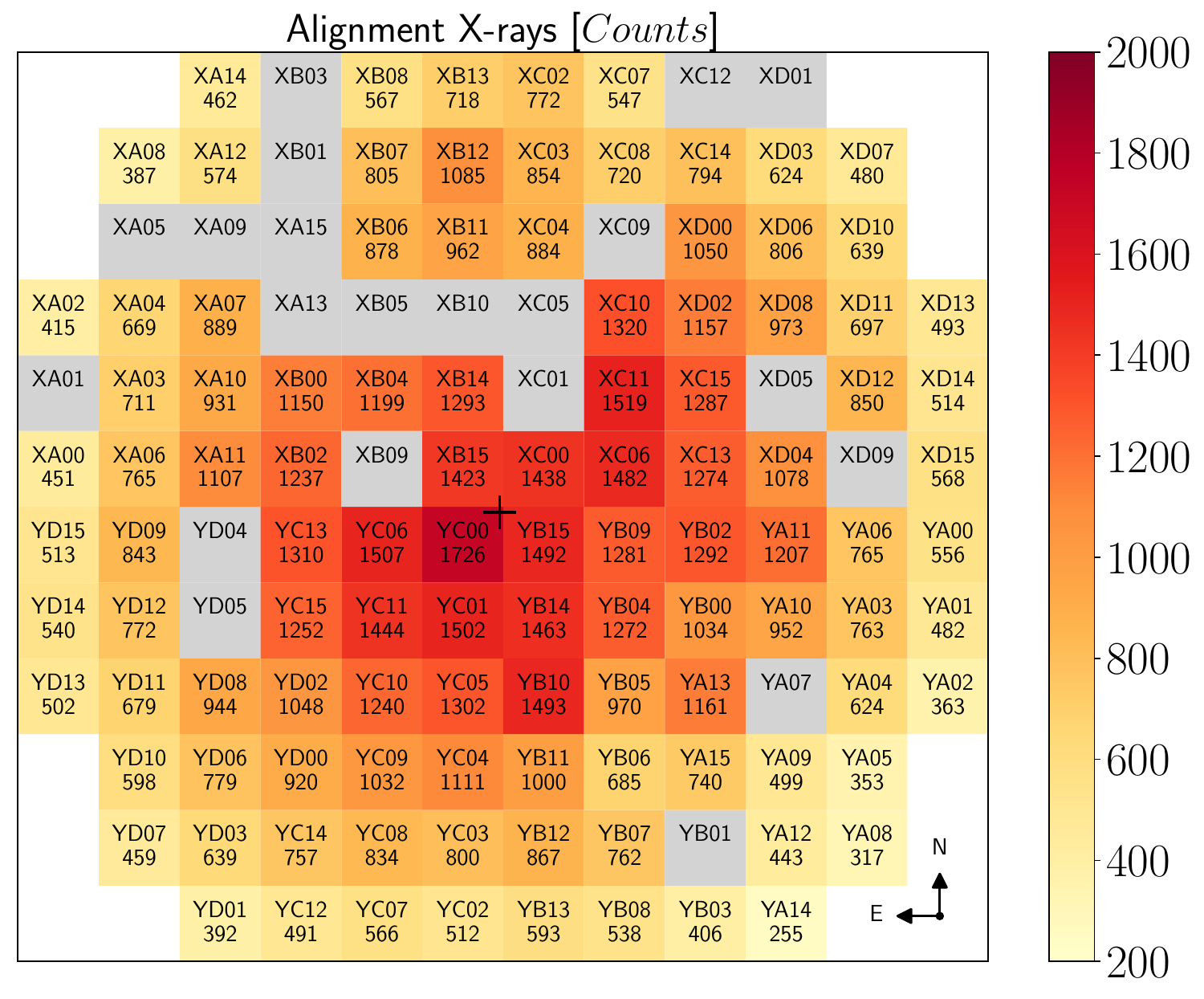}
    \caption{Pre-flight alignment heat map of X-rays per pixel from the cryogenic alignment step. The centroid of the X-ray image is marked with a ``+'' and is 5~arcsec~$\pm$~5~arcsec off center. Pixels that are inoperable for various reasons are colored gray.}
    \label{fig:optics_cold_alignment}
\end{figure}

The X-ray mirror was aligned to the TES array in two parts: a cryogenic procedure to calculate the position of the TES array relative to the aperture valve, and a room-temperature procedure to align the mirror to the calculated array position. The mirror cannot be aligned to the TES array directly because the IR filters inside the cryostat obscure the detectors. In the cryogenic step, a tall vacuum assembly was attached to a flange with a small pinhole on the aperture valve stage\footnote{The pinhole installed on the aperture valve is referred to as Stage 1 (S1) in other publications~\citep{ManzagolThesis, FuhrmanThesis}.}, the chamber was evacuated, and the aperture valve was opened. Inside the vacuum assembly was a removable $^{55}$Fe X-ray source mounted over a hole on a 2-axis moving stage\footnote{The moving stage with a hole for the $^{55}$Fe X-ray source is referred to as Stage 2 (S2) in other publications~\citep{ManzagolThesis, FuhrmanThesis}.} that projected X-rays through the pinhole on the aperture valve onto the TES array. The position of the $^{55}$Fe source was then adjusted until the X-ray image was centered on the array. The result of this step for the second flight is shown in Figure~\ref{fig:optics_cold_alignment}, with the centroid of a 2D Gaussian fit measuring 5~arcsec~$\pm$~5~arcsec from the center of the TES array. The aperture valve was then closed, the alignment assembly was opened to air, and the $^{55}$Fe source was removed from the moving stage. At the end of the cryogenic alignment step, the pinhole aperture and the $^{55}$Fe mounting hole were collinear with the center of the TES array and visible through the central bore of the X-ray mirror.

\begin{figure}[htbp]
    \centering
        \includegraphics[width=\columnwidth]{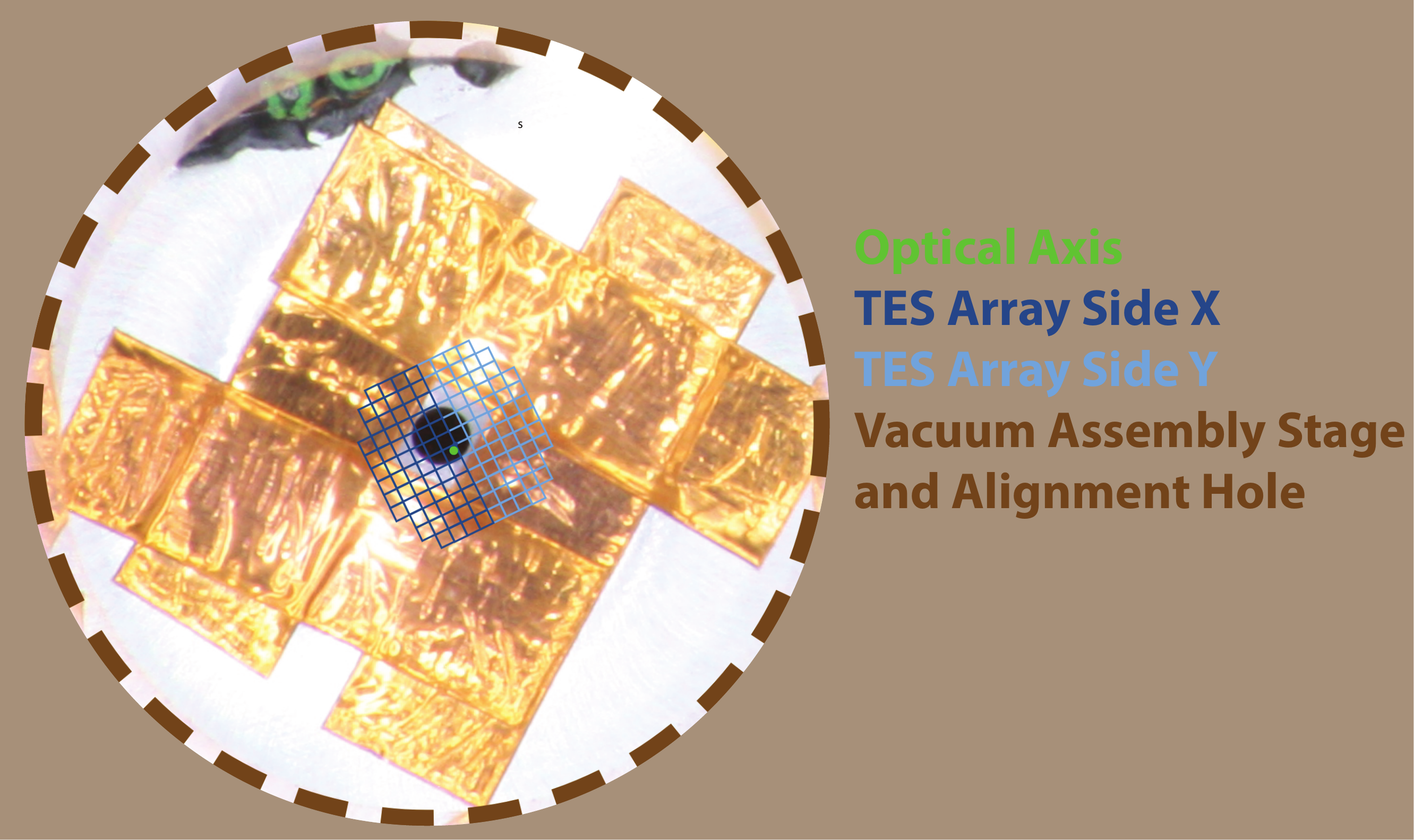}
    \caption{Pre-flight alignment camera image, taken after rocket vibration testing, of the alignment pinhole between the copper tape on the aperture valve. The blue squares indicate the location of the Micro-X TES array, and the green dot indicates the optical axis of the X-ray mirror, which lies less than 1~arcmin from the array center. The moving stage of the vacuum alignment assembly has been colored tan to emphasize the $^{55}$Fe mounting hole (brown dashed line).}
    \label{fig:optics_alignment}
\end{figure}

Next, the X-ray mirror was aligned to the TES array based on the axis formed by the pinhole aperture and the $^{55}$Fe mounting hole. An alignment camera was attached to the central bore of the X-ray mirror, pointing in the direction of the rocket nose towards the cryostat. The spring-loaded camera mounting system was designed to consistently reproduce the same position and angle of the camera every time it is installed. The optical axis of the camera mount, and therefore that of the X-ray mirror when it is installed, had previously been calibrated at the NASA Goddard Space Flight Center, and the camera's focal length is fixed. An image of the vacuum alignment assembly was then taken with the alignment camera. The observed positions of the pinhole aperture and the $^{55}$Fe mounting hole, together with the geometry of the system, were used to calculate the center of the TES array. This calculation accounts for the perspective projection of the image onto the focal plane of the alignment camera. Stainless-steel washer shims were then added to the three bolts between the X-ray mirror and the optical bench as needed to align the optical axis with the calculated TES array location. The mirror alignment was then checked with another camera image, and the shims were iteratively adjusted until the alignment was within the tolerance of the 0.0254~mm (0.001~in) shims. The final alignment camera image before flight is shown in Figure~\ref{fig:optics_alignment}, with a calculated alignment offset of 27~arcsec~$\pm$~8~arcsec. The aperture valve pinhole, vacuum alignment assembly, and alignment camera were removed before flight. Further details of this alignment procedure can be found in Chapter 3 of~\cite{ManzagolThesis}.

Before flight, the entire rocket payload was vibration tested. To ensure the mirror alignment did not change during the vibration test, the vacuum alignment assembly and alignment camera were remounted. A change of 12~arcsec was observed, which is consistent with the amount of variation introduced by remounting the alignment camera.

A removable flat reference mirror was then temporarily mounted in the central bore of the X-ray mirror where the alignment camera had been, and a theodolite was used to verify the alignment of a permanent flat reference mirror attached to the outside of the X-ray mirror (Figure~\ref{fig:Mirror}). The temporary reference mirror was then removed, and the star tracker was installed in the central bore, pointing aftward. The theodolite was used to align the star tracker to the X-ray mirror using the permanent flat reference mirror.

\begin{figure}[htbp]
    \centering
        \includegraphics[width=\columnwidth]{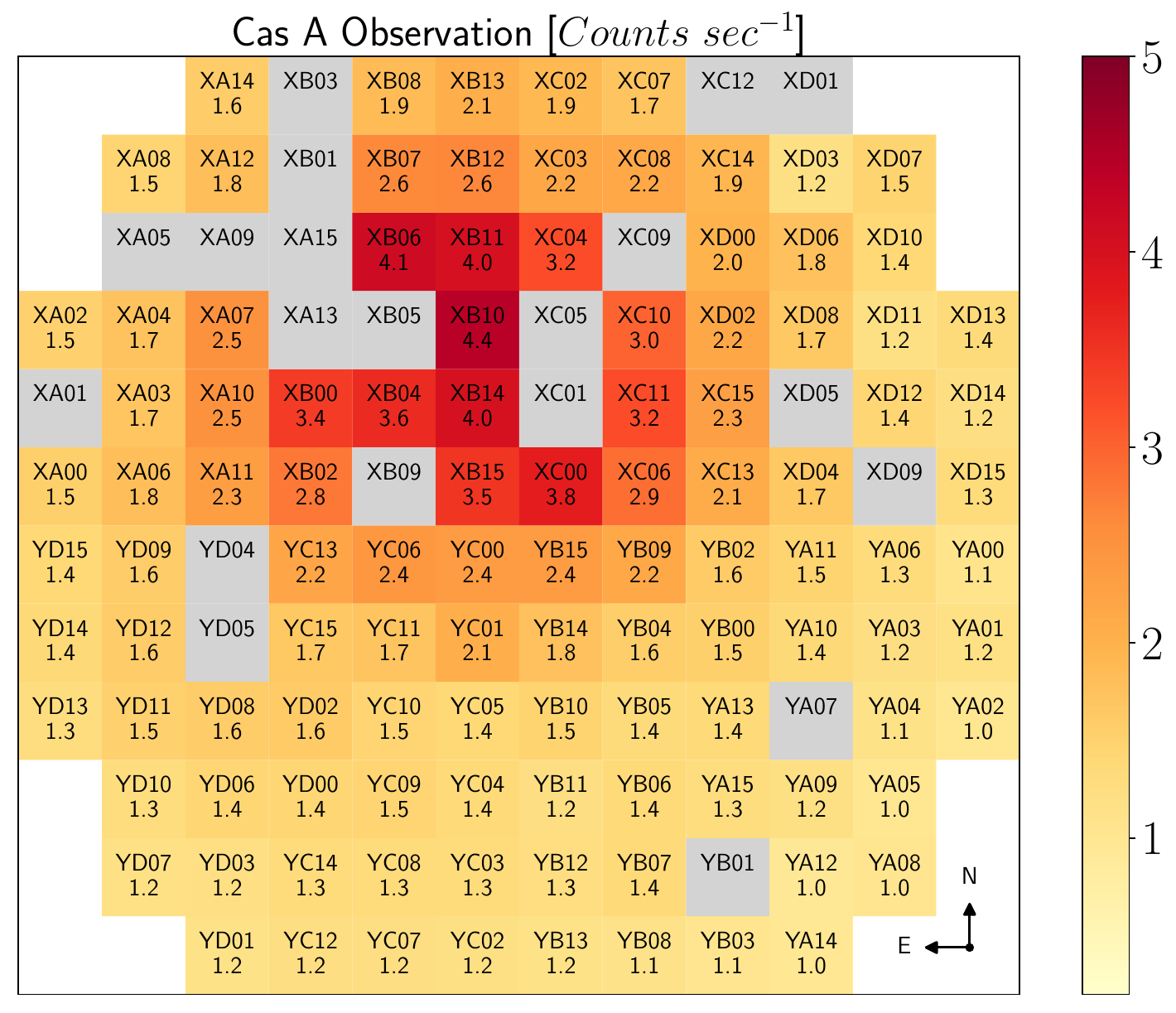}
    \caption{X-ray count rate heat map accounting for pixel live time during the Cas~A observation period, including events from the on-board X-ray calibration source. Pixels that are inoperable for various reasons, such as open row-select lines, are colored gray.}
    \label{fig:optics_xrays}
\end{figure}

The star tracker held steady during the Cas~A observation at (RA, Dec) = (350.85$^\circ$, 58.81$^\circ$), with a standard deviation during the observation window of 14~arcsec. Combined with the pre-flight alignment measurement, this suggests a total uncertainty of 31~arcsec. The rate of X-rays measured per pixel during the Cas~A observation is shown in Figure~\ref{fig:optics_xrays}, including X-rays from the calibration source inside the cryostat. Cas~A appears approximately 2~arcmin NNE of the detector array center. The vacuum alignment assembly and alignment camera were remounted after flight, and an alignment offset of 1.7~arcmin~$\pm$~0.2~arcmin was measured. This is consistent with the observed image placement of Cas~A on the TES array and suggests a modest alignment shift during powered flight. Measurements made before the first rocket flight in 2018 saw vibration-induced alignment changes of 1~arcmin between the X-ray mirror and TES array, and 0.5~arcmin between the star tracker and X-ray mirror. The observed end-to-end alignment error between Cas A and the TES focal plane is somewhat larger than these 2018 shifts but remains within the 5 arcmin pointing requirement.

\subsection{Data Acquisition}
\label{sec:Data}

The two detector sides, X and Y, were read out by independent electronics chains so that one could operate if the other failed. Each side has its own TDM readout, cryogenic harnessing, and electronics assembly. The electronics assemblies controlled the detector feedback loops and digitized their outputs, sampling each pixel at 21.7~kHz. Sets of 280 samples per pixel, along with some housekeeping data, were bundled into data major frames (MFs), each with a unique ID number. During flight operations, each MF was recorded onto flash memory in the electronics assembly at a net data rate of 66 Mbit/s per side. The MF was then passed through a pixel mask that selects data from 26 of the side's 64 pixels to pass along to telemetry, which can accept 20 Mbit/s per side. These data were transmitted to the ground station in real time as a backup in case the flash data could not be recovered after flight.

Flash recording was initiated at T+0.1 s by a physical lanyard attached to the rocket skin, and side X began recording 426 samples (19.6 ms) before side Y. The data streams were aligned using full-array coincident pulses that resulted from cosmic rays hitting the Si frame of the TES detector chip (see Section~\ref{sec:cosmic-rays}). Side Y was assumed to have begun recording at T+0.1~s, and Side X times were adjusted to match.

Some data losses were expected in the four data streams (flash and telemetry, sides X and Y) during flight due to the extreme environmental conditions. In both Micro-X rocket flights, the most significant losses occurred during powered flight and atmospheric re-entry, with fewer MFs lost during the comparatively calm observation period. In the second flight, however, a large number of MFs were lost in the side Y flash data for an undetermined reason. 
For each detector side, the flash and telemetry data streams were combined using the unique ID number for each MF to align the data. On neither side was any MF lost from both the flash and telemetry streams. Therefore, no data was lost for pixels in the telemetry pixel mask. However, some flash data was lost for pixels not included in the telemetry pixel mask. The number of lost MFs per data stream and the resulting dead time for pixels in and out of the pixel mask are shown in Table~\ref{tab:MFdrops}. 
A small number of single bit-flip errors were identified in each data stream. These were corrected by applying a median filter to the data and comparing it to the original data stream. Deviations of $> 2^8$ ADC counts were considered a bit-flip error and corrected.

\begin{deluxetable}{llrr}
    \tablecaption{Major Frame Losses and Dead Time\label{tab:MFdrops}}
    \tablehead{
      \colhead{Interval} & \colhead{Quantity} & \colhead{Side X} & \colhead{Side Y}
    }
    \startdata
        Full flight & Lost flash MFs & 818 & 25,372 \\
         & Lost telemetry MFs & 111 & 2 \\
         & In-mask dead time & 0\% & 0\% \\
         & Out-of-mask dead time & 1.3\% & 40.9\% \\
        \hline
        Cas~A & Lost flash MFs & 28 & 5287 \\
         & Lost telemetry MFs & 42 & 0 \\
         & In-mask dead time & 0\% & 0\% \\
         & Out-of-mask dead time & 0.1\% & 20.8\%
    \enddata
    \tablecomments{Major frame (MF) losses are given for the 801~s when the rocket
    was in communication with the ground station (full flight) and for the 328.4~s
    observation of Cas~A. In-mask and out-of-mask refer to pixels inside and
    outside the telemetry pixel mask. No data were lost for in-mask pixels because
    of the redundancy between the flash and telemetry data streams.}
\end{deluxetable}

The 26 pixels per side in the telemetry mask were chosen for pre-flight performance and proximity to the array center, where the Cas A flux was expected to be highest, and were spread across TDM columns and rows to limit losses if a row or column failed (Figure~\ref{fig:pixmask}).

The effective exposure time, accounting for the lost MFs and the non-uniform distribution of Cas~A X-rays on the array, was estimated from the raw exposure time $t_{\mathrm{exp}}$ as
\begin{equation}
    t_{\mathrm{exp,eff}} = \frac{ \sum_{\mathrm{pix}} C_{\mathrm{pix}} }{ \sum_{\mathrm{pix}} \hat{C}_{\mathrm{pix}} } t_{\mathrm{exp}}~,
\label{eqn:eff_exposure}
\end{equation}
where $C_{\mathrm{pix}}$ and $\hat{C}_{\mathrm{pix}}$ are the numbers of observed and expected counts per pixel with energies from 0.3~keV to 2.5~keV. The values of $\hat{C}_{\mathrm{pix}}$ were calculated as
\begin{equation}
\label{eqn:exp_counts}
    \hat{C}_{\mathrm{pix}} = C_{\mathrm{pix}} / \mathrm{LT}_{\mathrm{pix}}~,
\end{equation}
where $\mathrm{LT}_{\mathrm{pix}}$ is the pixel live-time fraction from T+100.4~s to T+428.8~s, if the pixel live time was not zero. Otherwise, $\hat{C}_{\mathrm{pix}}$ was estimated as the mean $\hat{C}_{\mathrm{pix}}$ of all live nearest-neighbor pixels. The total expected science counts were 24,749, and the total observed counts in the science band were 17,899, 72.3\% of the expected counts, for an estimated effective exposure $t_{\mathrm{exp,eff}}$=237.5~s for the global, co-added observation.%

Traditional microcalorimeter pulse processing requires an uninterrupted data stream immediately before and after the arrival of the X-ray. The dead time for side Y pixels outside of the pixel mask was significant enough that these standard methods could not be consistently applied. The pulse-processing techniques used to overcome this challenge are described in Section~\ref{sec:XrayPulseProc}.

\section{Detector Performance and Data Reduction}
\label{sec:Detector}

An X-ray measured by a detector pixel produces a transient pulse in the electrical current through the TES, the height of which is proportional to the energy of the X-ray~\citep{McCammon2005, Irwin:2005}. Normal X-ray pulse processing techniques involve a specialized version of a matched filter, known as the ``optimal filter'' (OF), to measure the pulse height (PH) of each X-ray transient~\citep{szymkowiak_signal_1993}. Using the PH of a known X-ray energy, a gain scale can then be applied to convert the measured PH into an energy measurement for each recorded X-ray.

Traditional OF techniques can only be applied to X-ray pulses that are sufficiently isolated in time such that a responsivity template can be matched to the pulse. X-ray events that produce pulse transients overlapping in time are referred to as ``pile-up'' and cannot be analyzed with an OF. Pile-up events are typically discarded in lab operations. However, employing the OF technique for a short-duration rocket flight observing a relatively bright source such as Cas~A would reject too many pulses due to pile-up, especially with the lost data MFs discussed in Section~\ref{sec:Data}.

To produce the best possible energy estimate of every X-ray pulse, we employed a modified multi-pulse (MP) fitting technique developed by NIST for high-count-rate microcalorimeter data~\citep{fowler_microcalorimeter_2015}. The MP model provided the benefits of being able to fit several pulse transients simultaneously while remaining an unbiased and minimum-variance PH estimator, provided that the pulse transients were not so overlapping that thermal effects distorted the detector responsivity. Additionally, the MP model allowed simultaneous fitting of nuisance terms, such as the quiescent DC current through the detector. The MP model becomes equivalent to the time-domain version of the OF technique in the case of a single pulse sufficiently isolated in time.

The application of the MP model to the Micro-X observation of Cas~A is discussed in Section~\ref{sec:XrayPulseProc}, and overall detector performance is discussed in Section~\ref{sec:dE}. Supplemental pixel performance metrics can be found in Appendix~\ref{ap:performance}, and descriptions of all calculated quantities per triggered X-ray event are included in Appendix~\ref{ap:files}.

\subsection{X-ray Pulse Processing}
\label{sec:XrayPulseProc}

X-ray pulse events were triggered for each pixel after flight by convolution of a Gaussian derivative kernel with the continuous data stream. A trace of 4096 samples was extracted around each trigger, with 1024 of those samples taken as a pretrigger. As the arrival of X-rays at the detector is stochastic, multiple X-ray pulses may be present in a trace. Because each X-ray pulse event was triggered independently, the same piled-up pulses may appear in multiple traces. The X-ray that triggered a trace is referred to as its primary pulse, and the analysis of that trace yields the PH estimate for the primary pulse only. Preliminary PH estimates were made of each pulse trace to identify X-ray events likely to have originated from the on-board calibration source. X-rays belonging to the Cl K$\alpha$ calibration line were selected and averaged to create an average pulse template for each pixel. If there was a significantly long gap between pulse triggers, a noise trace with 8192 samples was randomly triggered between pulse triggers.

Some Micro-X pixels pick up a transient RF signal from the transmission of data MFs to the telemetry system. This noise is coherent for each pixel within the 77.5~Hz MF cycle and primarily affects pixels at the end of the multiplexing row cycle due to the layout of the analog signal wires in the electronics stack. This noise was minimized in the pre-flight lab environment by reducing cable lengths carrying analog signals into the cryostat, improving the cable routing and shielding, and adding signal filtering. However, the noise power increased in the compact flight configuration with the science instrument connected to the rocket telemetry systems. The effects of this noise were mitigated by preprocessing each triggered trace. First, the coherent MF pickup was calculated for each pixel by averaging MFs from the noise traces. Then the average MF response was subtracted from every MF in the data stream. Additionally, the phase of each pulse trigger within the MF cycle was recorded for use as a PH correction variable. This preprocessing did not measurably change the energy resolution of pixels with little MF noise and improved that of high-pickup pixels by a few~eV.

The MP analysis method developed by NIST uses the noise covariance matrix $\bf{R}$ as the weighting matrix for a least-squares regression~\citep{fowler_microcalorimeter_2015}. For each preprocessed noise trace $\bf{y}$, the unbiased sample auto-covariance function $\bf{\hat{r}}_k$ at lag $k$ was calculated as
\begin{equation}
    \bf{\hat{r}}_k = \frac{1}{n-k} \sum_{i=1}^{n-k} (\bf{y}_i - \bf{\overline{y}}) (\bf{y}_{i+k} - \bf{\overline{y}})~,
\end{equation}
where $\bf{\overline{y}}$ is the mean of $\bf{y}$ and $n$ is the number of samples in $\bf{y}$~\citep{brockwell_introduction_2016}. The noise auto-covariance function for each pixel was estimated by averaging $\bf{\hat{r}}_k$ at each $k$. Then an estimate of $\bf{R}$ was constructed from the average noise auto-covariance function as $\bf{R}_{ij} = \bf{\hat{r}}_{|i-j|}$ where $i,j < 4096$. Noise traces were taken with twice as many samples as pulse traces to improve the estimate of $\bf{\hat{r}}_k$ at large $k$ and ensure the estimate of $\bf{R}$ remains positive definite. In the case where the estimate of $\bf{R}$ is not positive definite, the biased version of $\bf{\hat{r}}_k$ was used instead, normalizing by $n$ rather than $n-k$. 

For each pulse trace $\bf{d}$, a unique MP model matrix $\bf{M}$ was constructed. Each column of $\bf{M}$ corresponded to a parameter to be estimated by the model, such as an X-ray PH or the DC offset of the TES. To fit the PH of a pulse in the trace, the corresponding column in $\bf{M}$ was the average pulse template, normalized to unity PH and offset to the pulse trigger. Such terms were included for triggers up to 300 samples before the start of the trace to remove any influence from the tail of a still-decaying pulse. PH estimates can be affected when the X-ray arrival time varies on scales shorter than the sampling interval. To fit the X-ray arrival time, a pulse derivative template, offset to the pulse trigger, was also included in $\bf{M}$. The DC baseline and slope were fit with a column of ones and a column of integers from 0 to 4095, respectively.

The parameters to be estimated form the vector $\bf{p}$, each corresponding to a column in $\bf{M}$. For a linear regression model with weighting matrix $\bf{R^{-1}}$, it can be shown that the best parameter estimate is
\begin{equation}
    \bf{\hat{p}} = (\bf{M}^T \bf{R}^{-1} \bf{M})^{-1} \bf{M}^T \bf{R}^{-1} \bf{d} = \bf{\hat{f}}^T \bf{d}~,
\label{eqn:MPfit}
\end{equation}
where $\bf{\hat{f}}^T$ is the MP version of the OF. This is equivalent to the generalized least-squares formulation, and it can be shown that $\bf{\hat{p}}$ is an unbiased, minimum-variance estimator of $\bf{p}$. 

For a trace without data losses, Equation~\ref{eqn:MPfit} was used directly to fit all terms affecting the trace and estimate the PH of the primary pulse. However, some traces had missing data due to the lost MFs discussed above. When this was the case, a submatrix of $\bf{R}$ was calculated as $\bf{R}_{\mathrm{sub}} = \bf{R}(\{n\},\{n\})$ where $\{n\}$ is the set of sample indices remaining in $\bf{d}$. This maintained the covariance between all data points available in the pulse trace. A model equivalent to $\bf{M}$ was then constructed and \texttt{\path{scipy.optimize.curve_fit}} \citep{2020SciPy-NMeth} was used with covariance matrix $\bf{R}_{\mathrm{sub}}$ to fit the data. This method was tested on data without losses and found to be equivalent to Equation~\ref{eqn:MPfit}. Data losses were then artificially added to complete traces, and reliable PH estimates were maintained so long as the rising edge, peak, and one fall time of the X-ray pulse were left intact. Missing data increased the PH estimate uncertainty, which depended on where the data was missing in the trace. Missing data in the pretrigger degraded the PH estimate the most, likely due to reduced efficacy of the baseline current correction. Data missing from the falling edge after one fall time had a more moderate impact, while missing data at the end of the trace degraded the PH estimate the least. No bias was found in the PH estimate related to the location of the lost data. Flags indicating if and where data in a trace was lost are included in the event files and defined in Appendix~\ref{ap:files}.

\begin{figure}[htbp]
    \begin{center}
        \includegraphics[width=\columnwidth]{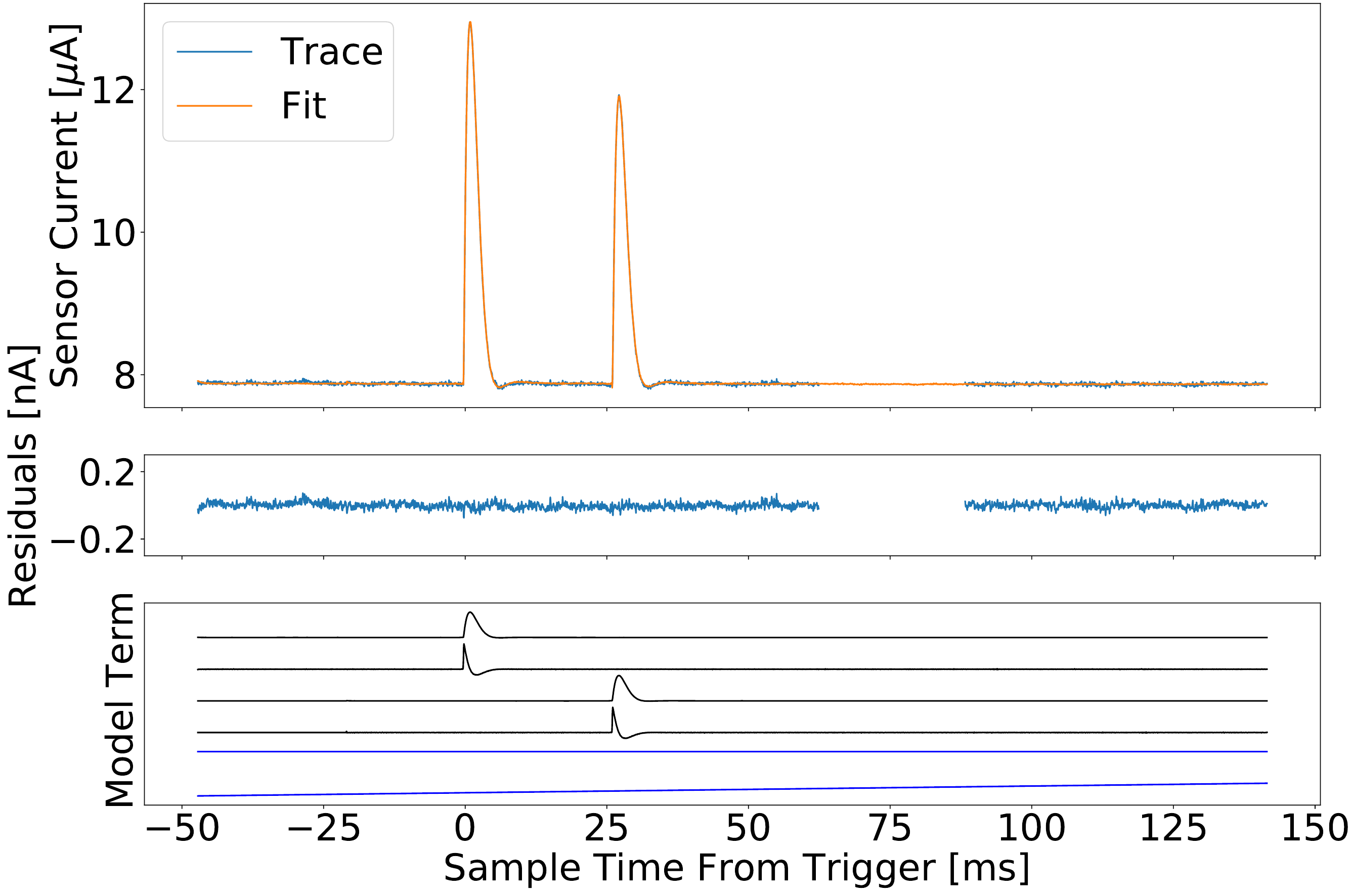}
    \end{center}
    \caption{Example fit to an X-ray pulse trace using the modified NIST MP fitting technique. (Top) Trace and fit for an X-ray with a pile-up X-ray in the trace and (center) the residuals of the fit. A dropped MF (280 samples) affects the trace starting from 60~ms after the trigger. (Bottom) The MP model terms used to fit the trace. Pairs of black terms fit the pulse height and arrival time of each X-ray in the trace. The blue terms fit to the DC offset and linear drift. }
    \label{fig:MP_fit}
\end{figure}

An example trace that includes two pulses and a lost MF is shown in Figure~\ref{fig:MP_fit}. The raw data and best fit are shown in the top plot, with the residual between the data and fit in the middle plot. The model $\bf{M}$ terms are shown in the bottom plot. The TES DC baseline and slope terms are shown in blue, and the PH and arrival-time terms for each of the pulses are shown in black.

In addition to the PH of the primary pulse, a list of reduced quantities (RQs) was calculated for each event. The RQs were used to make quality cuts on the data and to make corrections to the MP-estimated PH. The RQs are described in Table~\ref{tab:RQs} in Appendix~\ref{ap:files} and are available in the observation event file (\texttt{.evt}) for data reduction. The PH corrections were applied to each X-ray event based on fits of the RQs to the K K$\alpha$ and Cl K$\alpha$ calibration lines. Fits between the RQ and calibration line PHs were calculated for each pixel by minimizing the Shannon entropy $H$ of the K K$\alpha$ and Cl K$\alpha$ calibration spectrum as
\begin{equation}
    H = -\sum_{i} n_i \log_2 n_i~,
\end{equation}
where $n_i$ is the number of events in bin $i$ of the spectrum histogram. Spectral features are the sharpest when $H$ is minimized~\citep{fowler2016}. The correction was then applied as a fractional energy correction to all events for that pixel, but the correction was only kept if the Shannon entropy of the pixel's full spectrum decreased; otherwise, the correction was deemed to overfit the limited calibration data and was discarded. The most important correction was a linear correction fit to the MeanBase RQ, which accounts for most of the variation in detector gain due to baseline temperature changes. A quadratic correction was fit to the Lagphase RQ to account for X-ray arrival times between detector samples. A sinusoidal correction was fit to the MFPhi RQ to account for the X-ray arrival time within the 280-sample MF. 
Finally, a cubic polynomial gain curve was fit to the calibration lines in order to convert PH to X-ray energy. Higher-order gain curves were considered but found to overfit the calibration lines and produce poor results in the science band. These fits used the baseline (0~eV noise traces), Cl K$\alpha$, Cl K$\beta$, K K$\alpha$, and K K$\beta$ lines.
When enough counts were available, the Mn K$\alpha$ line was also included.

\subsection{Detector Energy Response}
\label{sec:dE}

\begin{figure}[htbp]
    \centering
    \includegraphics[width=\columnwidth]{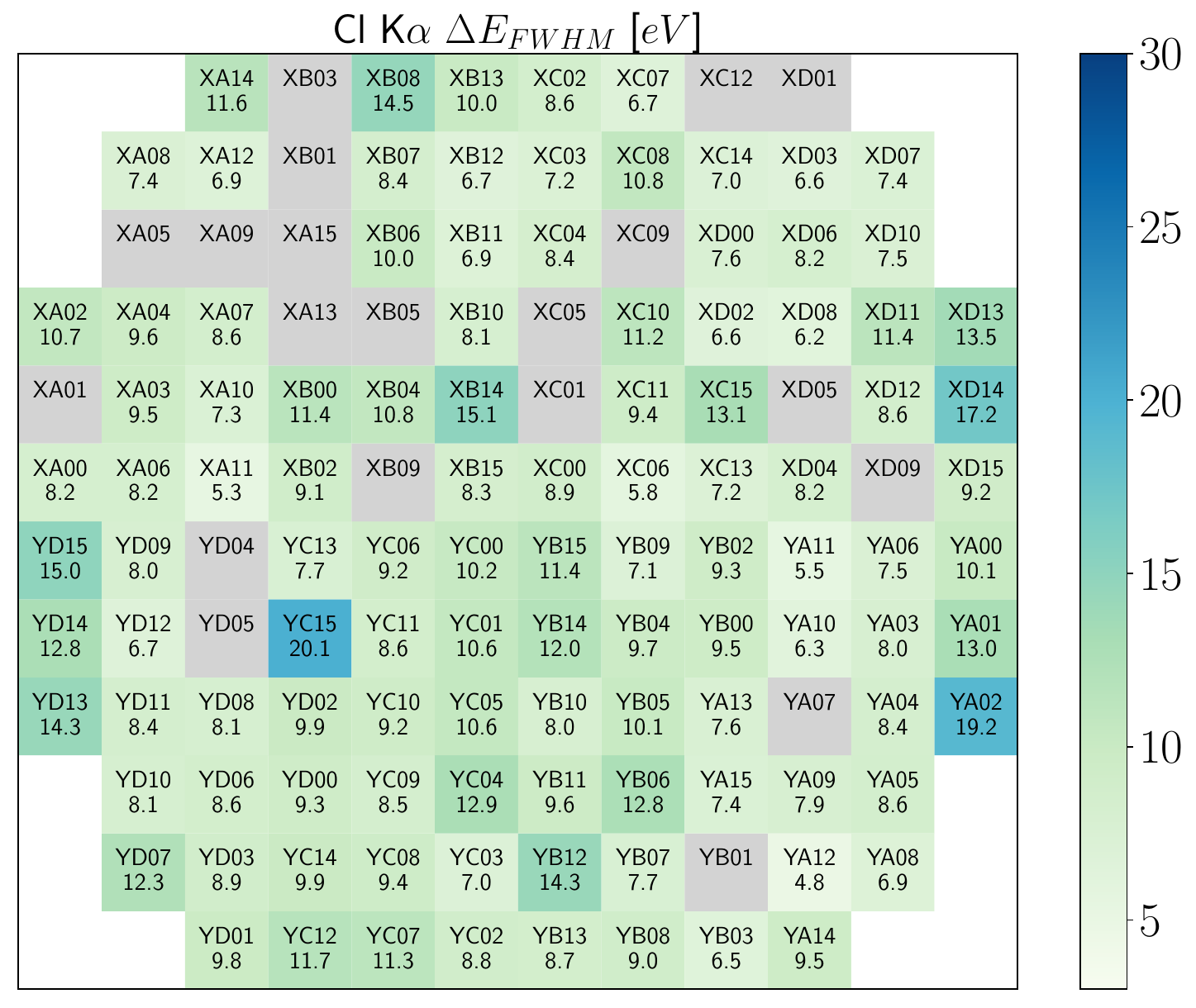}
    \caption{Pixel energy resolution estimates during the Cas~A observation from line fits to the Cl K$\alpha$ calibration line. Some pixels at the end of the TDM row timing order (rows 13--15) are more susceptible to RF noise, which degrades their energy resolution.}
    \label{fig:fwhm_maps}
\end{figure}

The energy resolution of individual pixels was estimated by fitting a Gaussian line spread function to the Cl K$\alpha$ and K K$\alpha$ calibration source lines, as well as to PH estimates of randomly triggered noise traces. 
Fits to the Cl K$\alpha$ line, as the lowest-energy calibration line, were used as the best estimate of the energy resolution of the science X-rays below 2.5~keV, shown per pixel in Figure~\ref{fig:fwhm_maps}. In general, pixels near the end of the multiplexing cycle (with higher row numbers) are observed to be more susceptible to system noise and have degraded energy resolution as a result.

The Micro-X detectors are known to have low-energy tails, a byproduct of stochastic energy loss to long-lived phonon trapping sites or energy carried away by photoelectrons that escape when an X-ray is absorbed near the absorber surface~\citep{oneil_low-energy_2020}. These effects can be accounted for in the spectral fit by modifying the Gaussian line spread function $G_{\sigma}(E)$ with standard deviation $\sigma$ to include a low-energy tail. The modified line spread function is
\begin{equation}
\label{eqn:tails}
    G^{\prime}_{\sigma, \alpha, \tau}(E) = (1-\alpha)G_\sigma(E) + \alpha H_{\sigma, \tau}(E)~,
\end{equation}
where $\alpha$ is the fraction of events in the low-energy tail and $H_{\sigma, \tau}$ is a Gaussian convolved with an exponential decay with energy loss $\tau$. The form of $H_{\sigma, \tau}(E)$ is 
\begin{equation}
    H_{\sigma, \tau}(E) = \frac{1}{2 \tau} e^{\frac{\sigma^2}{2\tau^2}} e^{E / \tau} \text{erfc} \left(  \frac{E + \sigma^2 / \tau}{\sigma \sqrt{2}} \right)~,
\end{equation}
where erfc is the complementary error function. The Micro-X detector low-energy tails have been measured in a low-noise lab setting to affect 13.4\% of pulses with an energy loss of 27.8~eV. An additional 5\% of events were measured in the electron loss continuum with uniformly random pulse heights below the incident X-ray energy. These events occur when an X-ray is absorbed near the surface of the detector, and a photoelectron escapes with an arbitrary fraction of the incident X-ray energy. To determine the pixel and array energy resolutions, Equation~\ref{eqn:tails} was convolved with the natural line shape, with $\alpha$ and $\tau$ fixed to the Micro-X detector values, and $\sigma$ determined through least-squares fitting.

\subsubsection{Gain Uncertainty Estimation}
\label{sec:gain}

\begin{figure}[htbp]
    \centering
    \includegraphics[width=\columnwidth]{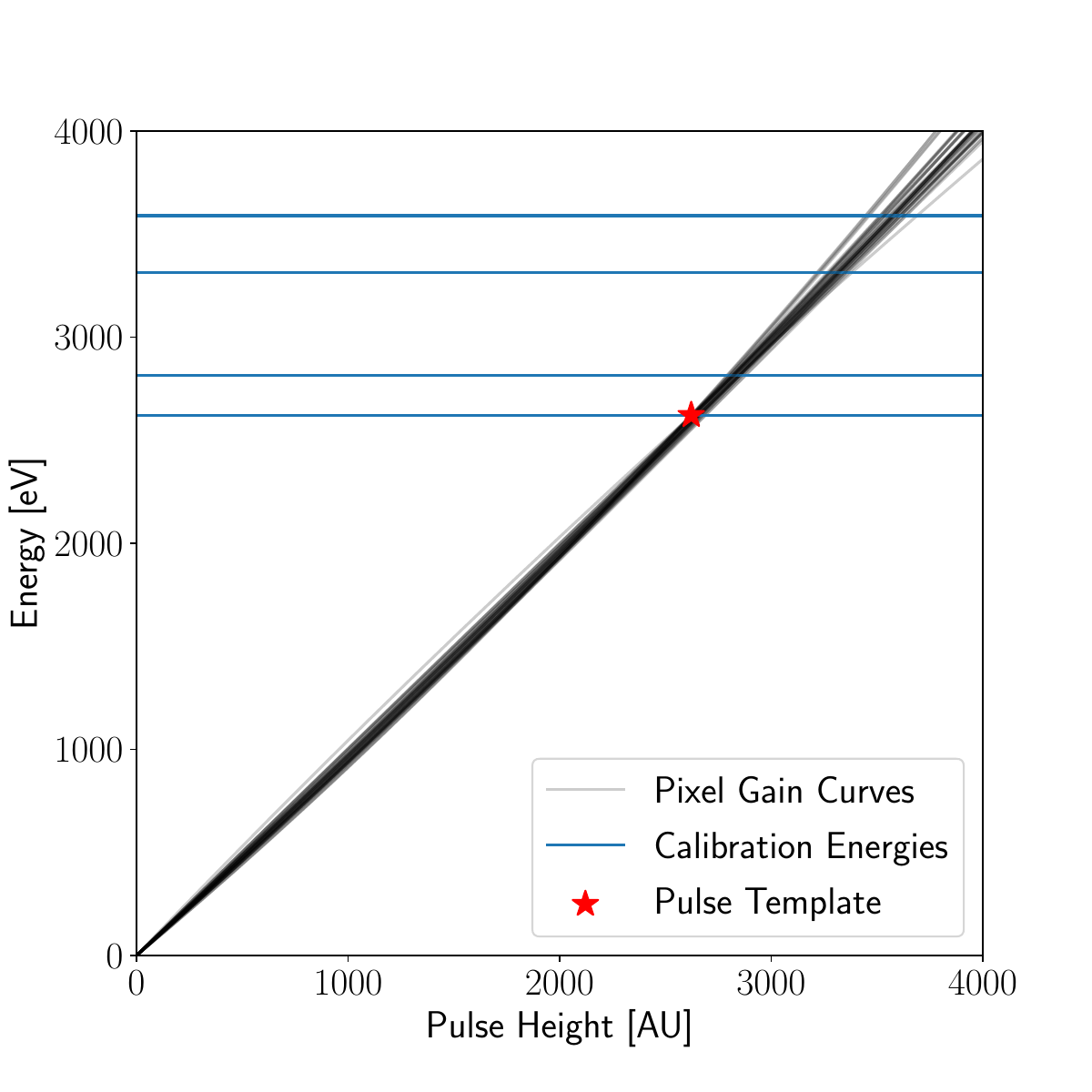}
    \caption{Example Micro-X gain scale curves for interpolation of PH to X-ray energy. Horizontal lines mark four primary calibration line energies, and the pulse template is marked with a red star.}
    \label{fig:simple_gain}
\end{figure}

The PH-to-energy gain scales of the Micro-X pixels are quite linear throughout the science band, as shown in Figure~\ref{fig:simple_gain}. However, TES gain curves are sensitive to environmental factors, such as bath temperature and magnetic field, which can shift the energy calibration by tens of electron volts. The continuous measurement of four calibration lines constrains the in-flight gain curves, but the uncertainty in the PH-energy gain curves remains the dominant systematic uncertainty of the Micro-X observation. Satellite microcalorimeter missions undergo extensive gain characterization efforts to define multiple gain curves covering their full bandpass and under a range of environmental conditions, and then use the PH of calibration lines to interpolate between these gain curves throughout an observation. The XRISM Resolve instrument uses a single X-ray line to adjust the gain for changes in base temperature~\citep{Porter2025}, and the NewAthena X-IFU plans to use at least two lines to adjust for base temperature and magnetic field strength~\citep{Smith:2023}. The short Micro-X observation window precluded these methods, so gain variations must instead be accounted for in post-flight analysis. The impact of the gain curve uncertainty is studied here.

The energy response of the co-added spectra is the sum of the individual pixel responses with energy offsets originating from errors in the gain. Since we cannot know these errors, we assume that each pixel has an offset drawn from a Gaussian distribution with width $\sigma_{\mathrm{gain}}(E)$ centered on the true energy. In the many-pixel limit, the co-added energy response converges to a Gaussian with width
\begin{equation}
\label{eqn:coadd_error}
    \sigma_{\mathrm{coadd}}(E) = \sqrt{\sigma_{\mathrm{gain}}^2(E) + \sigma_{\mathrm{pix}}^2}~,
\end{equation}
where $\sigma_{\mathrm{pix}}$ is the single-pixel energy resolution. However, correlated errors originating from common environmental changes, such as temperature or magnetic field drift, challenge the assumption of Gaussianity. %

\begin{figure}[htbp]
    \centering
    \includegraphics[width=\columnwidth]
        {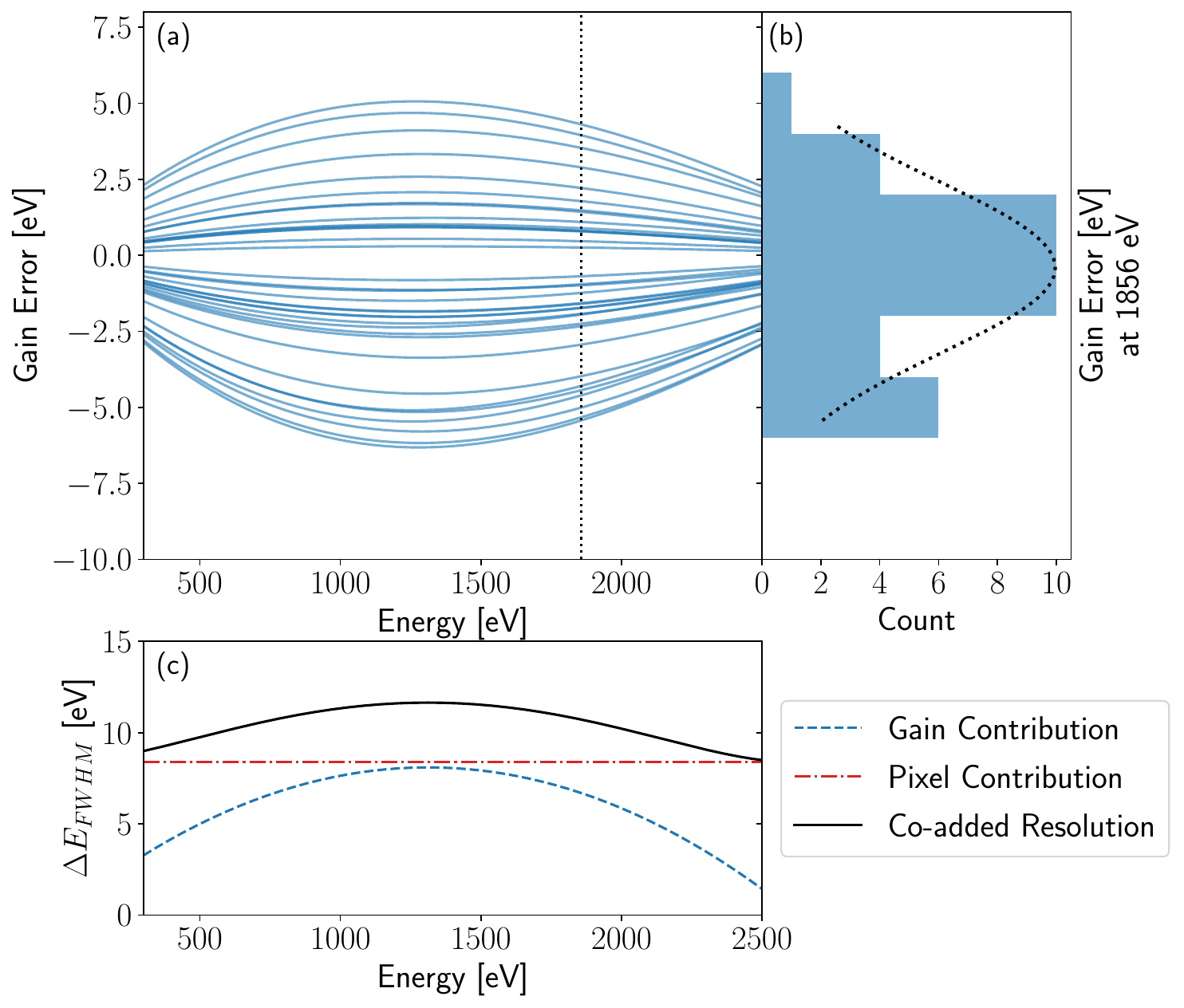}
    \caption{Effect of the gain curve uncertainty on the array energy resolution. Gain error is estimated per pixel by comparing the cubic polynomial gain curve fit to the calibration lines with an equivalent gain curve that also includes the Si~He$\alpha$ complex in the fit. (a) Curves are plotted for all pixels with sufficient Mn~K$\alpha$ counts to be included in the gain fit. (b) Histogram of gain curve error estimates at 1856~eV, projected from the dashed line in subfigure (a), and fit with a Gaussian of $\sigma=2.8$~eV. This value is used to constrain $m$ in Equation~\ref{eqn:gain_error}. (c) The energy-dependent co-added energy resolution $\Delta E_{\mathrm{FWHM}}$ (black line), resulting from the quadrature sum of the statistical pixel term (red dot-dashed line) and energy-dependent gain uncertainty term (blue dashed line).}
    \label{fig:gain-error}
\end{figure}

To estimate $\sigma_{\mathrm{gain}}(E)$, two gain curves were fit to each pixel with sufficient counts from Cas~A: one using the calibration lines as described above, and one including the centroid of the Si~He$\alpha$ complex with an assumed nominal energy of 1856~eV.\footnote{This is equivalent to line ratios of f/i = 1.75 and f/r = 0.5 (taken as the average of the regions measured by \citealt{Lazendic:2006}), corresponding to a plasma temperature of 1.0~keV.} The difference between these curves is an estimate of the energy-dependent gain error of the pixel. Therefore, the set of gain curve differences plotted in Figure~\ref{fig:gain-error}(a) is a sample population of $\sigma_{\mathrm{gain}}(E)$. To characterize this set of curves, the gain error estimates at 1856~eV were recorded into a histogram and fit with a Gaussian to find $\sigma_{\mathrm{gain}}(1856~\mathrm{eV})=2.8$~eV (Figure~\ref{fig:gain-error}(b)).

We then assume that the fractional gain error increases with distance from the nearest calibration line at $E_\mathrm{ref}$ (Cl~K$\alpha$, 2622~eV), with the form
\begin{equation}
\label{eqn:gain_error}
    \sigma_{\mathrm{gain}}(E) / E = m \lvert E - E_{\mathrm{ref}} \rvert^p~,
\end{equation}
where the prefactor $m$ and the power $p$ determine how $\sigma_{\mathrm{gain}}(E)$ scales with energy. While, in principle, $p$ could vary, we find $p=1$ to be representative of gain error samples calculated for each pixel, especially in the case where sufficient Mn~K$\alpha$ X-rays were available. Therefore, we use $p=1$, and determine $m=2.0$~eV per keV$^2$ so that $\sigma_{\mathrm{gain}}(1856~\mathrm{eV})=2.8$~eV. 

Relying on the Si He$\alpha$ line to estimate $\sigma_\mathrm{gain}$ is possible only because the half-power diameter of the X-ray mirror blends much of the Doppler structure of Cas A across the TES array. No significant spatial correlation is seen among the gain error curves shown in Figure~\ref{fig:gain-error}, but we acknowledge that this method could overestimate $\sigma_{\mathrm{gain}}$. Any error in $\sigma_{\mathrm{coadd}}(E)$ will be absorbed by the fit parameter $\sigma_v$, with little impact on other parameters. This effect is discussed below in the context of the best-fit model presented in Section~\ref{sec:abund}.

\subsubsection{RMF Generation}
\label{sec:rmf}

\begin{figure}[htbp]
    \centering
    \includegraphics[width=\columnwidth]{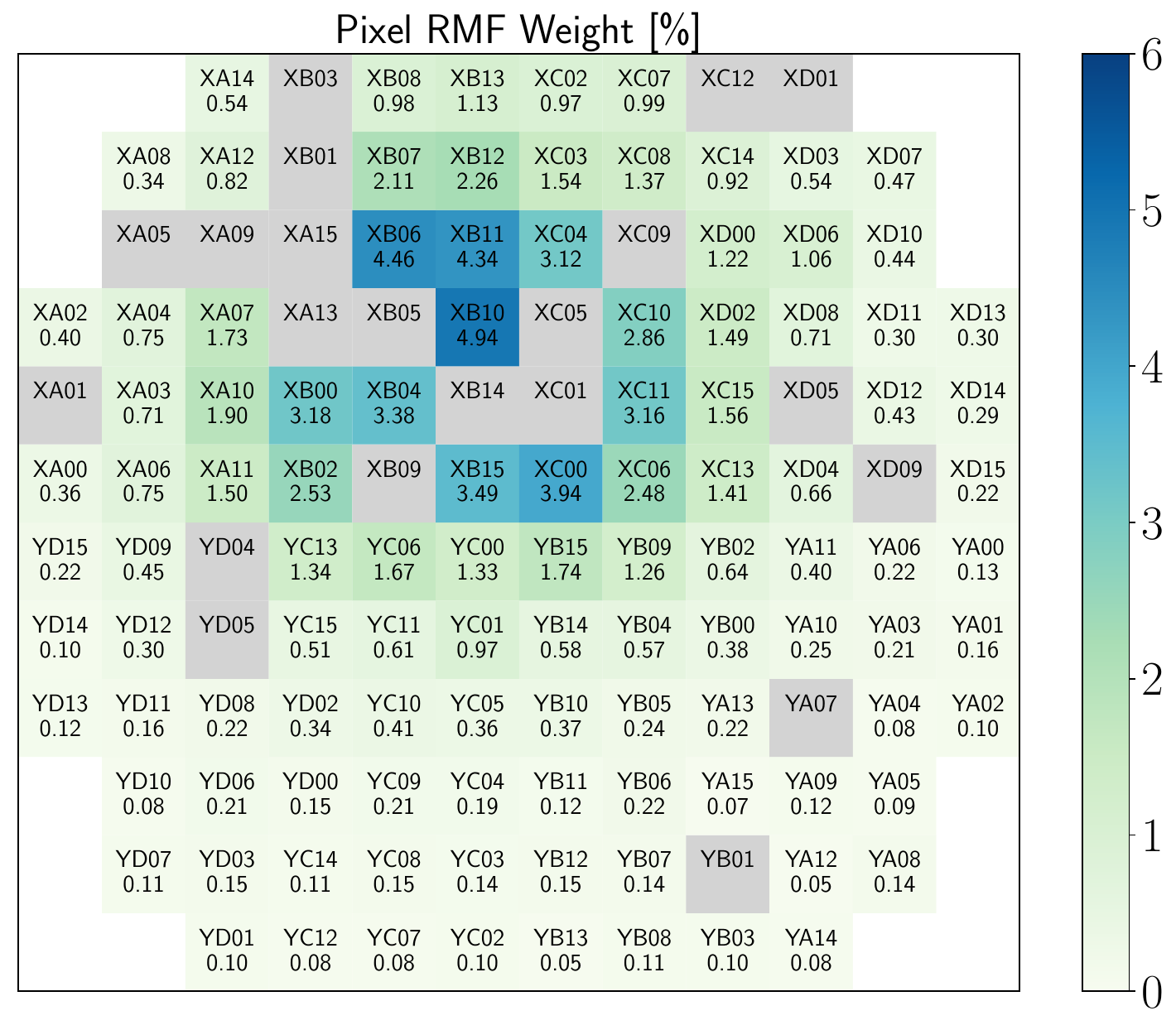}
    \caption{Pixel RMF weights used to calculate the array RMF. Equivalent to the share of science band X-rays (0.7~keV to 2.5~keV) recorded during the Cas~A observation period. Pixel XB14 was excluded, despite its high pulse count, due to poor energy resolution and a highly nonlinear gain scale that could not be corrected without significant systematic errors.}
    \label{fig:rmf-weights-map}
\end{figure}

For each pixel, a redistribution matrix file (RMF) was generated with $\sigma_{\mathrm{pix}}$ taken from Figure~\ref{fig:fwhm_maps}, the low-energy tail from Equation~\ref{eqn:tails}, and the energy-dependent $\sigma_{\mathrm{gain}}$ from Equation~\ref{eqn:gain_error}. Then the full observation RMF was generated by averaging the pixel RMFs, weighted by the number of pulses between 0.7~keV and 2.5~keV that were recorded during the observation window. An electron-loss continuum RMF was also included with a 5\% weight that uniformly distributes events below the incident energy. The weights of the pixel RMFs in the full Cas~A observation RMF are shown in Figure~\ref{fig:rmf-weights-map}. From the resulting RMF, we estimate the observation energy resolution $\Delta E_{\mathrm{FWHM}}=8.4$~eV at the calibration lines, 11.0~eV at the Si~He$\alpha$ peak, and a maximum of 11.9~eV at 1.31~keV. Figure~\ref{fig:gain-error}(c) shows the resulting $\Delta E_{\mathrm{FWHM}}$ curve, including the flat pixel contribution and energy-dependent gain error contribution.

 \section{Cas A Observation, Modeling and Discussion}
\label{sec:CasA}

\begin{figure*}
    \centering
    \includegraphics[width=0.95\textwidth]{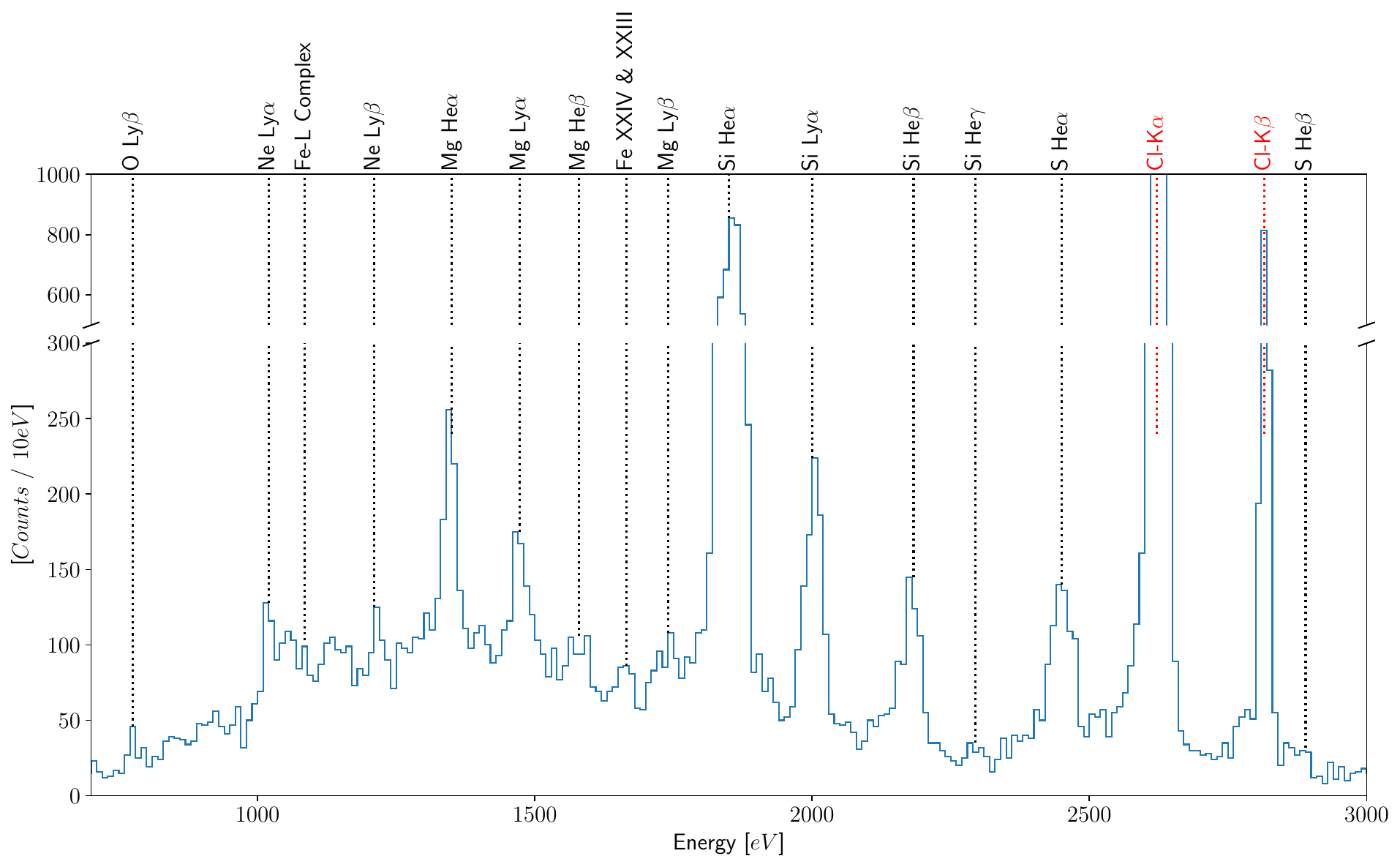}
    \caption{Histogram of measured X-rays during the Micro-X Cas~A observation, including counts from the on-board X-ray calibration source, binned to 10~eV. Calibration lines are marked in red and notable Cas A lines are labeled in black. The y-axis is split between two different scales to show both the Si~He$\alpha$ peak and the lower intensity line emission.}
    \label{fig:spectra_counts}
\end{figure*}

The counts per 10~eV bin observed during the 328.4~s (237.5~s effective exposure) science observation are shown in Figure~\ref{fig:spectra_counts}. 
Nominal energies of notable plasma emission lines and the two lowest-energy calibration lines are marked with vertical lines in black and red, respectively. The spectrum is dominated by the Si He$\alpha$ complex at 1.85~keV (with an estimated total of 4200 counts), with other significant emission from Si Ly$\alpha$ (2.0~keV), Si Ly$\beta$ (2.4~keV), Mg He$\alpha$ (1.35~keV) and S He$\alpha$ (2.45~keV). The line ratios within the He$\alpha$ complexes are sensitive to plasma temperature and electron density, but in the remnant-integrated spectrum this information is blurred by velocity broadening and spatial-spectral mixing. The X-ray continuum contains both thermal and non-thermal emission (Section~\ref{sec:continuum}), and Fe-rich ejecta in parts of Cas~A contribute Fe-L emission around 1~keV.

The Micro-X Cas~A spectrum shown in Figure~\ref{fig:spectra_counts} differs significantly from the XRISM spectra~\citep[see][Figure~8]{Plucinsky2025}. The XRISM gate valve strongly attenuates the Si~He$\alpha$ complex at 1.85~keV and effectively blocks lower-energy X-rays, leaving the S~He$\alpha$ complex at 2.45~keV as the dominant low-energy feature in their spectra. Figure~\ref{fig:optics_aeff} compares the effective areas of the two missions in the soft X-ray band.

\subsection{Spectral Modeling}
\label{sec:models}

Spectral fitting was performed with XSPEC version 12.14~\citep{xspec}, the solar abundances of~\citet{wilm:2000}, and AtomDB version 3.1.3~\citep{atomdb}, which contains updated atomic data necessary to model Cas~A spectra at microcalorimeter resolution~\citep{Plucinsky2025}. We used the C-statistic~\citep{Cash1979}. The spectrum was binned to 4~eV to balance counts per bin against the energy resolution of the detectors. Absorption by the interstellar medium (ISM) was modeled with \texttt{tbabs}~\citep{wilm:2000}. The shocked ejecta were modeled with a velocity-broadened plane-parallel shock (\texttt{bvpshock},~\citealt{2001ApJ...548..820B}) with free temperature, ionization timescale, and abundances of Ne, Mg, Si, S, Ar and Fe, with Fe+Ni and Ar+Ca tied. All other abundances, including H--O, were fixed at solar values.
The velocity broadening and redshift were also free; the fitted redshift of $9.5~\times 10^{-4}$ (1.8 eV at Si He$\alpha$) may reflect a residual gain offset, a net Doppler shift of the ejecta, or both. A \texttt{power law} with photon index fixed at 3.1~\citep{Maeda2009} represents the non-thermal continuum. Fluorescent X-rays from the KCl target, excited by the $^{55}$Fe source, were modeled as eight \texttt{lorentz} lines~\citep{FuhrmanThesis}, modified by a \texttt{gsmooth} term to account for the different RMF pixel weights of the Cas~A and calibration spectra. Including the calibration spectrum in the model was essential, because the energy-loss continuum of the calibration source is a meaningful background to the Cas~A observation.

Each model was fit in two steps. First, the full 0.5~keV to 5.6~keV range was fit with the calibration-line normalizations free. The calibration model was then frozen and the fit restricted to the 0.7~keV to 2.5~keV science band. Excluding X-rays below 0.7~keV avoids uncertainty from variations in interstellar absorption across Cas~A and from possible ice on the IR filter, both of which mainly affect the flux just above the O~K edge at 543~eV. Because the Ar He$\alpha$ line at 3.12~keV lies outside the science band, the Ar+Ca abundance was tied to Si after the first step, fixing the Ar/Si ratio determined over the full range. Any additional plasma components discussed below were added for the second step.

\begin{figure}[htbp]
    \centering
    \includegraphics[width=\columnwidth]{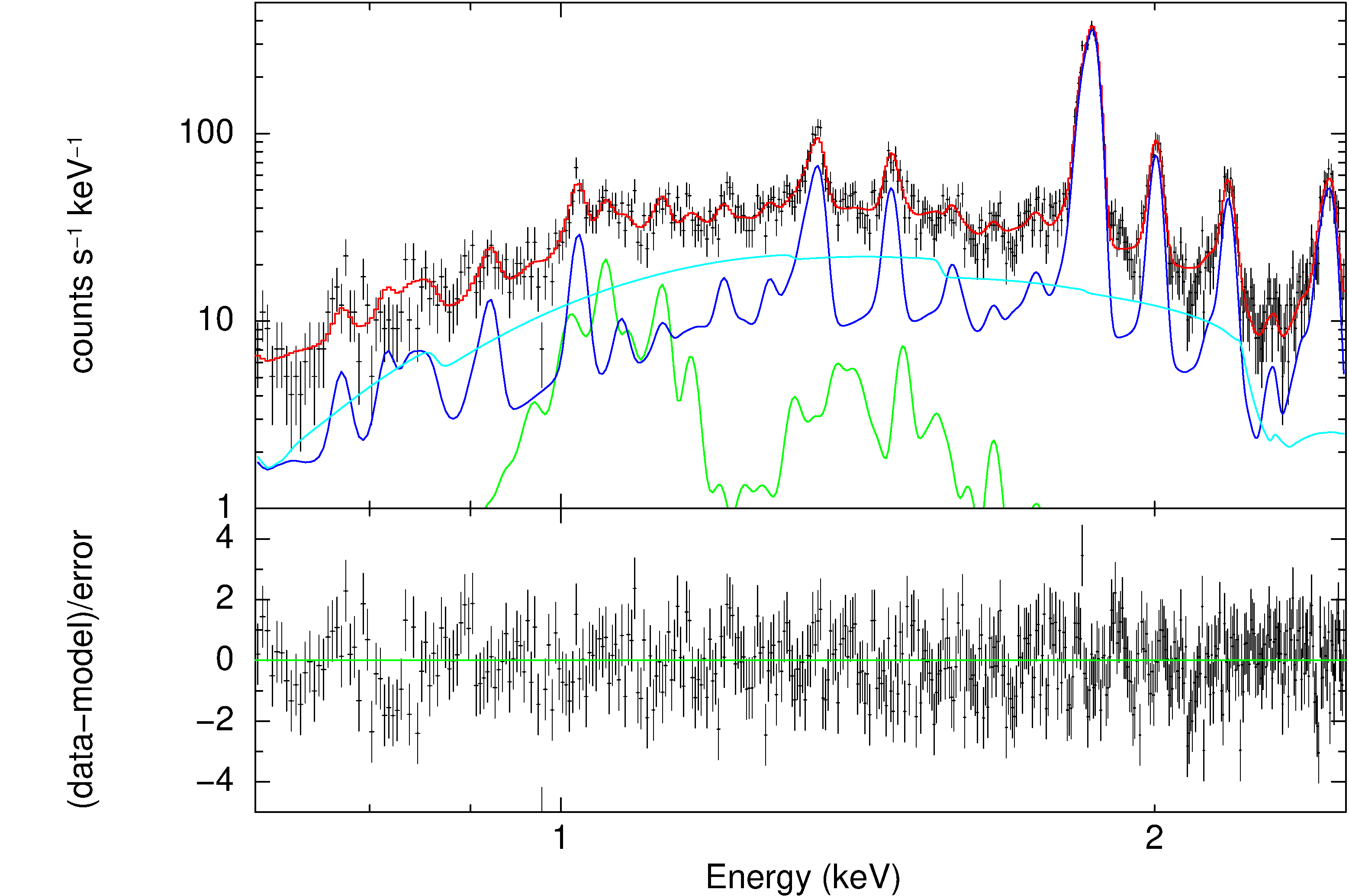}
    \caption{Best-fit Cas~A spectral model and residuals. The full model is shown in red, the \texttt{bvpshock} component in blue, the Fe-rich \texttt{bvnei} component in green, and the \texttt{power law} component in cyan.}
    \label{fig:xspec-model}
\end{figure}

Initial fits with this model left structured residuals around the Ne Ly lines and the Fe-L complex between 0.9~keV and 1.4~keV (C/d.o.f.\ $=534.5/437$). We therefore added a velocity-broadened NEI plasma (\texttt{bvnei}) to capture the Fe-L emission. Its Fe+Ni abundance was set to $10^{4}$ times solar, approximating nearly pure Fe ejecta, with all other abundances at solar, similar to the pure-Fe component of~\citet{Hwang2012} and the Fe-rich ejecta of~\citet{Hwang2003}. The redshift and velocity broadening of the two plasma components were tied. This gives the best-fit model (C/d.o.f.\ $=487.0/434$), shown in Figure~\ref{fig:xspec-model}, with parameters and 90\% confidence intervals listed in Table~\ref{tab:xspec-model}.

\begin{deluxetable}{lrr}
    \tablecaption{Best-fit Parameters for the Base Model\label{tab:xspec-model}}
    \tablehead{
      \colhead{Parameter} & \colhead{Value} & \colhead{90\% CI}
    }
    \startdata
        \multicolumn{3}{c}{ISM Absorption (\texttt{tbabs})} \\
        \hline
        $N_{\mathrm{H}}$ ($10^{22}$~cm$^{-2}$) & 1.48 & (1.46, 1.58) \\
        \hline
        \multicolumn{3}{c}{Shocked Ejecta (\texttt{bvpshock})} \\
        \hline
        $kT_{\mathrm{e}}$ (keV) & 1.92 & (1.70, 2.18) \\
        Ne & 0.661 & (0.531, 1.12) \\
        Mg & 1.39 & (1.12, 1.87) \\
        Si & 10.3 & (8.56, 14.0) \\
        S & 10.4 & (8.45, 14.3) \\
        Ar, Ca & 8.10 & Tied\tablenotemark{a} \\
        Fe, Ni & $\sim$0 & (0, 0.39) \\
        $\tau_{\mathrm{lower}}$ (s~cm$^{-3}$) & 0 & Fixed \\
        $\tau_{\mathrm{upper}}$ ($10^{11}$~s~cm$^{-3}$) & 1.12 & (0.97, 1.32) \\
        Redshift ($10^{-4}$) & 9.5 & (6.0, 10.7) \\
        $\sigma_v$ (km~s$^{-1}$) & 1900 & (1785, 1946) \\
        Norm & 0.446 & (0.327, 0.552) \\
        \hline
        \multicolumn{3}{c}{Fe-rich Ejecta (\texttt{bvnei})} \\
        \hline
        $kT_{\mathrm{e}}$ (keV) & 5.39 & (3.49, 8.63) \\
        Fe, Ni & $10^{4}$ & Fixed \\
        $\tau$ ($10^{10}$~s~cm$^{-3}$) & 6.14 & (4.80, 6.98) \\
        Norm ($10^{-5}$) & 2.73 & (1.88, 3.26) \\
        \hline
        \multicolumn{3}{c}{Non-thermal (\texttt{powerlaw})} \\
        \hline
        Index & 3.1 & Fixed \\
        Norm & 0.652 & (0.610, 0.748) \\
        \hline
        \multicolumn{3}{c}{Fit} \\
        \hline
        C-stat / d.o.f. & \multicolumn{2}{r}{487.0 / 434}
    \enddata
    \tablecomments{Abundances are relative to solar, and all unlisted abundances
    are fixed at 1. Fe+Ni and Ar+Ca are tied in both plasma components, and the
    redshift and $\sigma_v$ are tied between components.}
    \tablenotetext{a}{Tied to Si after the initial fit over the extended energy
    band, fixing the Ar/Si abundance ratio.}
\end{deluxetable}

We evaluated alternative models against the best fit using the Akaike information criterion (AIC), which accounts for differences in the number of free parameters~\citep{AIC1974}. At least four distinct ejecta components are present in Cas~A: Si-dominated, Fe-dominated, low-energy-continuum-enhanced, and continuum-dominated~\citep{delaney:2004b}. Bright X-ray knots show temperatures from 0.4~keV to 4.8~keV, with most between 0.7~keV and 1.0~keV~\citep{Lazendic:2006}. Fitting the four ejecta components individually, following the approach applied to Kepler's SNR by~\citet{Holland-Ashford_2023}, gave nonphysical results when the temperatures were free and poor fits when they were fixed. A two-temperature model with abundances linked between components, following~\citet{Plucinsky2025} (C/d.o.f.$=517.4/434$), improves on the single-plasma model ($\Delta{\rm AIC}=-11.2$) but is strongly disfavored relative to the best fit ($\Delta{\rm AIC}=+30.4$). %
Alternative continuum models, including a synchrotron (\texttt{srcut}) component and different electron sources for the thermal plasma, are examined in Section~\ref{sec:continuum}.

\subsection{Global Plasma State and Elemental Abundances}
\label{sec:abund}

The \texttt{bvpshock} component describes the emission-weighted average of the shocked ejecta across the remnant. Its Si and S abundances of $\sim$10 times solar identify it with reverse-shocked ejecta rather than swept-up circumstellar material. Because our band contains the Mg, Si, and S lines but not Fe~K, the component's parameters are weighted toward the intermediate-mass-element ejecta. Its temperature varies by less than 10\% (1.86~keV to 2.09~keV) across the continuum models that fit the data (Section~\ref{sec:continuum}).
 
The best-fit temperature, $kT=1.92$~keV, lies between the two thermal components XRISM/Resolve requires in its SE and NW regions: a cooler ionizing plasma at 0.9~keV to 1.1~keV and a hotter plane-parallel shock at 2.8~keV (SE) and 3.8~keV (NW), the latter constrained largely by Fe~K~\citep{Plucinsky2025}. It is close to the $\sim$1.7~keV average of single-component fits across the Chandra 1~Ms survey~\citep{Hwang2012} and within the range of bright knots~\citep{Lazendic:2006}. Like Resolve,~\citet{Willingale:2002} required two NEI components throughout the remnant, with the hotter at 2~keV to 6~keV. Our band does not separate these phases: the linked-abundance two-temperature model (Section~\ref{sec:models}) converges to similar temperatures of 1.88~keV and 2.26~keV rather than to a cool and a hot component. A single $\sim$2~keV plasma is best read as an average weighted by the Si and S emission of a multi-temperature ejecta population. The hot phase identified by XRISM also contributes to these lines, but its distinguishing signatures (Fe K and the $>3$ keV continuum) lie above our band.

The ionization timescale, $\tau_{\rm u}=1.12\times10^{11}$~s~cm$^{-3}$, matches the hot \texttt{bvvpshock} component in the Resolve NW region ($1.07\times10^{11}$~s~cm$^{-3}$) and lies below its SE value ($1.88\times10^{11}$~s~cm$^{-3}$; AtomDB 3.1.0,~\citealt{Plucinsky2025}). \citet{Willingale:2002} found cool-component ionization ages of a few $\times10^{11}$~s~cm$^{-3}$ on the northern rim, rising toward $10^{12}$~s~cm$^{-3}$ to $10^{13}$~s~cm$^{-3}$ in the Fe-rich east, and $\sim10^{11}$~s~cm$^{-3}$ for the hot component. The remnant-averaged Si/S-emitting ejecta are therefore well short of ionization equilibrium. For an age of $\approx350$~yr ($\approx1.1\times10^{10}$~s), $\tau_{\rm u}$ implies an emission-weighted electron density $n_e\gtrsim10$~cm$^{-3}$. This is a lower bound, because most of the ejecta were shocked well after the explosion.
 
The best-fit velocity broadening is $\sigma_v=1900$~km~s$^{-1}$, equating to 11.8~eV at the Si~He$\alpha$ complex, and is significantly broader than the detector energy resolution ($\sigma=4.7$~eV). In a remnant-integrated spectrum this includes the bulk Doppler spread of the expanding shell as well as small thermal and turbulent broadening contributions. 
An optically thin, uniformly emitting shell produces a flat-topped profile rather than a Gaussian, but a Gaussian fit still recovers the profile's second moment, $\sigma_v=V/\sqrt{3}$ for a thin shell of speed $V$. Our width therefore corresponds to a thin shell expanding at $\approx 3300$~km~s$^{-1}$, or to a thicker shell with slower expansion velocities.
This is consistent with the bulk line-of-sight velocities of bright knots, which span $-2600$~km~s$^{-1}$ to $+4100$~km~s$^{-1}$ in~\citet{Lazendic:2006} and $-2340$~km~s$^{-1}$ to $+4300$~km~s$^{-1}$ in~\citet{Rutherford:2013a}, and below the mean forward-shock speed of $(5800\pm760)$~km~s$^{-1}$~\citep{Vink2022}. \citet{Plucinsky2025} fit separate redshifts and broadening velocities to each Resolve region. In the SE, $\sigma_v=1074$~km~s$^{-1}$ and 1322~km~s$^{-1}$ for the cool and hot components, with blueshifts of $-420$~km~s$^{-1}$ and $-1300$~km~s$^{-1}$. In the NW, $\sigma_v=2067$~km~s$^{-1}$ and 1856~km~s$^{-1}$, with redshifts of $+2270$~km~s$^{-1}$ and $+1930$~km~s$^{-1}$. 
A global fit absorbs both these intrinsic widths and the $\sim$3000~km~s$^{-1}$ separation between the two sides' bulk shifts: combining the four components with equal weight gives $\sigma_v\approx2200$~km~s$^{-1}$, comparable to our value. The difference is plausibly due to the regions' unequal flux weights and the parts of the remnant that Resolve did not cover. The NW region also has the largest non-thermal contribution in the Resolve fits, which we discuss in Section~\ref{sec:continuum}. We did not attempt separate SE or NW spectral fits because the 2.4~arcmin half-power diameter of the X-ray mirror mixes emission from both sides; the global width should therefore be read as a remnant-averaged velocity dispersion. As noted in Section~\ref{sec:gain}, an overestimate of $\sigma_{\mathrm{gain}}$ would absorb part of the measured Cas~A velocity broadening. Assuming the large Si~He$\alpha$ peak provides the strongest constraint on $\sigma_v$, if $\sigma_{\mathrm{gain}}(1856~\mathrm{eV})$ has been overestimated by 1~eV, the true value of $\sigma_v$ would be higher by 32~km~s$^{-1}$, or about $+1\sigma$ relative to its statistical uncertainty. In the limit where $\sigma_{\mathrm{gain}}$ is actually zero, the true value of $\sigma_v$ would only be higher by a total of 53~km~s$^{-1}$.
 
The Fe-L emission is carried by the separate Fe-rich component (\texttt{bvnei}), and the \texttt{bvpshock} Fe abundance is consistent with zero (Table~\ref{tab:xspec-model}). The Fe-rich component is strongly required: removing it worsens the fit by $\Delta C=47.5$ ($\Delta{\rm AIC}=+41.5$), even though the \texttt{bvpshock} Fe abundance rises to 0.74 to compensate. This single-plasma model fits an Fe/Si mass ratio of 0.21, which remains an order of magnitude below the 2.50 (SE) and 2.21 (NW) Fe/Si ratios measured with Resolve, where Fe is constrained by Fe~K and the abundances are shared between the two thermal components~\citep{Plucinsky2025}. A second plasma that shares the \texttt{bvpshock} abundances does not reproduce the Fe-L emission either (Section~\ref{sec:models}). The Fe is therefore better described by a distinct composition than by a distinct temperature alone, consistent with the pure-Fe ejecta of~\citet{Hwang2003, Hwang2012} and the iron-group component of~\citet{Agarwal2026}. The Fe-rich component's parameters, $kT=5.39$~keV and $\tau=6.14\times10^{10}$~s~cm$^{-3}$, differ from the 1.95~keV and $8\times10^{11}$~s~cm$^{-3}$ that~\citet{Hwang2012} adopt for pure-Fe regions. With Fe~L alone, however, they are constrained mainly through the Fe charge-state distribution, which is degenerate between $kT$ and $\tau$. Co-fitting with Resolve data that include Fe~K would break this degeneracy.

Mass ratios of the elements in the \texttt{bvpshock} component are compared with XRISM, Chandra and XMM-Newton results in Table~\ref{tab:xspec-mass-ratios}. Our model assigns most of the Fe to the Fe-rich component, which is not included in the mass ratios of Table~\ref{tab:xspec-mass-ratios}. The confidence intervals for the X/Si ratios are also notably smaller than the individual abundance uncertainties imply, because those uncertainties are inflated by a degeneracy between the \texttt{bvpshock} and \texttt{powerlaw} component normalizations. The most directly constrained of our ratios is Mg/Si, from the Mg He$\alpha$ line at 1.35~keV. Our value of 0.158~$\pm 0.005$~(1$\sigma$) is close to those of~\citet[0.186]{Hwang2012} and~\citet[0.148]{Willingale:2002}, and about half the Resolve values (0.30 to 0.33). Resolve, with its gate valve closed, measures Mg mainly through the weak Mg Ly$\beta$ line, which is confused by the neutral Si line in the detector background~\citep{Plucinsky2025}. Our S/Si of 0.760~$\pm 0.032$ is similarly well constrained but higher than the Resolve values (0.52 to 0.57) and~\citet[0.52]{Hwang2012}. Here the comparison favors the broader-band measurements, since only S He$\alpha$ lies within our band and at its edge. Our lower-energy bandpass additionally allows for the observation of Ne through its Ly$\alpha$ and Ly$\beta$ lines. Our Ne/Si ratio of $0.215~\pm 0.039$ is a factor of $\sim$3 below the CCD values in Table 4; it is less well constrained because the Ne lines are faint and blended with Fe-L emission. We attribute most of this difference to the treatment of the continuum: both CCD analyses fit the ejecta with an O-dominated thermal continuum and no non-thermal component, and applying the same assumptions to our spectrum raises Ne/Si by more than a factor of 2, to 0.479, although that model fits our data poorly (Section~\ref{sec:continuum}). The remaining factor of $\sim$1.2 to 1.5 is likely due to Fe-L emission that is unresolved from the Ne lines at CCD resolution, attenuation of the Ne lines by ice on the Micro-X IR filters, or both. Ar/Si and Ca/Si, fixed by the extended-band pre-fit, agree with Resolve to within $\sim$25\%. These abundances, and the thermal continuum they imply, depend on how the continuum is divided between thermal and non-thermal emission, which we examine next.

\begin{deluxetable*}{lcccccc}
    \tablecaption{Ejecta Mass Ratios Relative to Si\label{tab:xspec-mass-ratios}}
    \tablehead{
      \colhead{} & \multicolumn{2}{c}{This Work} &
      \multicolumn{2}{c}{\citeauthor{Plucinsky2025}} &
      \colhead{\citeauthor{Hwang2012}} &
      \colhead{\citeauthor{Willingale:2002}} \\
      \colhead{Observatory} & \multicolumn{2}{c}{Micro-X} &
      \multicolumn{2}{c}{XRISM/Resolve} &
      \colhead{Chandra/ACIS} & \colhead{XMM/EPIC-MOS} \\
      \colhead{Region} & \colhead{Global} & \colhead{90\% CI} &
      \colhead{SE} & \colhead{NW} &
      \colhead{Global} & \colhead{Mean of Grid}
    }
    \startdata
        O & 1.46 & (1.17, 1.85)\tablenotemark{a} & 1.24 & 3.13 & 47.6 & 23.1 \\
        Ne & 0.215 & (0.157, 0.282) & \nodata & \nodata & 0.714 & 0.598 \\
        Mg & 0.158 & (0.150, 0.168) & 0.299 & 0.329 & 0.186 & 0.148 \\
        S & 0.760 & (0.706, 0.815) & 0.515 & 0.568 & 0.524 & 0.652 \\
        Ar\tablenotemark{b} & 0.154 & Fixed & 0.130 & 0.149 & 0.267 & 0.200 \\
        Ca\tablenotemark{b} & 0.095 & Fixed & 0.097 & 0.124 & \nodata & 0.134 \\
        Fe & $\sim$0 & $<$0.067\tablenotemark{c} & 2.50 & 2.21 & \nodata & 2.07\tablenotemark{d}
    \enddata
    \tablecomments{Values from this work are X/Si mass ratios in the
    \texttt{bvpshock} component, with 90\% confidence intervals calculated from the
    X/Si distributions in a Markov chain Monte Carlo run of length 50,000. The
    comparison values are from the AtomDB 3.1.0 fits of \citet{Plucinsky2025}, from
    \citet{Hwang2012}, and from the mean mass ratios of \citet{Willingale:2002}. The
    O abundance is fixed at solar in this work and in \citet{Plucinsky2025};
    \citet{Hwang2012} assume that O supplies the thermal continuum.}
    \tablenotetext{a}{The O/Si interval reflects only the uncertainty in Si and is not a measurement of O.}
    \tablenotetext{b}{For this work, the Ar/Si and Ca/Si abundance ratios were fixed after the initial extended-band fit.}
    \tablenotetext{c}{One-sided 90\% upper limit; does not include the Fe-rich model
    component.}
    \tablenotetext{d}{Sum of Fe~L and Fe~K.}
\end{deluxetable*}

\subsection{Origin of the X-ray Continuum}
\label{sec:continuum}

The abundances in Section~\ref{sec:abund} are measured against the continuum, so they depend on how that continuum is attributed. In Cas~A the continuum combines thermal bremsstrahlung from shock-heated plasma with non-thermal emission. The non-thermal emission traces thin filaments at the forward shock, where it has been interpreted as synchrotron radiation from $\sim$40~TeV to 60~TeV electrons~\citep{Gotthelf2001,Vink:2003}, and an inner ring coincident with the reverse shock, brightest in the west, where year-scale variability points to synchrotron radiation from $\sim$10~TeV electrons~\citep{HelderVink2008,Uchiyama2008}. Below $\sim$10~keV the two components are co-spatial and have similar slopes~\citep{HelderVink2008,Uchiyama2008}, so separating them requires either leverage at higher energies or an assumed spectral shape. Image-based estimates attribute 54\% of the 4.2~keV to 6~keV emission to the non-thermal component when regions flatter than a photon index $\Gamma=3.1$ (with $dN/dE\propto E^{-\Gamma}$) are counted as non-thermal, falling to 33\% when the boundary is set at $\Gamma=2.8$, the slope of a 3.5~keV bremsstrahlung continuum~\citep{HelderVink2008}. Broadband Suzaku fits over 3.4~keV to 40~keV attribute only 10\% to 20\% of the 4~keV to 10~keV continuum to thermal emission~\citep{Maeda2009}. At XRISM resolution, the partition shifts by tens of percent between atomic-data releases~\citep{Plucinsky2025}.

Our 0.7~keV to 2.5~keV band cannot measure this partition directly. We instead ask three narrower questions: whether the spectrum requires a continuum beyond a single thermal plasma, which continuum treatments it rejects, and whether the plasma parameters and mass ratios of Section~\ref{sec:abund} hold up under the treatments it allows. We do not attempt to identify a definitive continuum model.

We compare the five models in Table~\ref{tab:continuum}, which differ in two choices. The first is the non-thermal component added to the \texttt{bvpshock} plasma: none (thermal-only, Th); a power law with $\Gamma$ fixed at 3.1 (Th+PL); or the synchrotron model \texttt{srcut} anchored to the radio flux (Th+SR). We adopt $\Gamma=3.1$ from the remnant-integrated hard X-ray slope~\citep{Maeda2009}; it lies between the values used by~\citet{Plucinsky2025}. The second choice is the electron source of the thermal plasma, which sets its bremsstrahlung continuum: solar H--N (Low-Z); Low-Z with O free (Mixed); or a plasma with H, He, C and N set to zero, in which O and heavier elements supply all free electrons (Metal-only).

\textit{Thermal-only (Th).} We first test the convention of the Chandra ejecta surveys, in which no element lighter than O is included and O supplies the continuum~\citep{Vink:1996,Laming:2003,Hwang2003,Hwang2012}. This metal-only Th model gives $C=685.9$, compared with $C=487.0$ for the best-fitting model (Th+PL, Low-Z; $\Delta{\rm AIC}=+196.9$). Keeping a hydrogen continuum does not rescue a single thermal plasma ($C=573.1$, $\Delta{\rm AIC}=+84.1$). The spectrum therefore requires a continuum component beyond a single thermal plasma. This rejection applies to the remnant-integrated spectrum; it does not test the~\citet{Hwang2012} fits to small, ejecta-dominated regions.

\textit{Thermal plus power law (Th+PL).} Once the power law is included, the electron source of the thermal plasma is unconstrained: the Low-Z, Mixed ($\mathrm{O}=0.66$) and Metal-only models are statistically indistinguishable ($\Delta{\rm AIC}\le1.7$). Removing H--N lowers the thermal 4~keV to 10~keV continuum by a factor of $\sim$2.7. The power-law normalization rises by 29\% to compensate, while the temperature and the line-bearing abundances change by $\lesssim$10\%. In this regime the \texttt{bvpshock} component acts as a template for the line emission, and the soft band cannot say whether the remaining continuum is thermal or non-thermal. O, whose strong lines lie below 0.7~keV or are heavily absorbed, is effectively a continuum parameter and inherits this degeneracy.

\textit{Thermal fraction.} We describe how each model divides the continuum by the thermal fraction in a band, $f_{\rm Th}=F_{\rm Th}/(F_{\rm Th}+F_{\rm NT})$, where $F_{\rm Th}$ and $F_{\rm NT}$ are the thermal and non-thermal continuum fluxes of the fitted model in that band. We quote it in two bands. Within our fitted band, $f_{\rm Th}^{0.7\text{--}2.5}=$ 0.23, 0.26, and 0.08 for the Low-Z, Mixed, and Metal-only Th+PL models; this is the partition our data constrain directly. We also quote $f_{\rm Th}^{4\text{--}10}$, the fraction in the 4~keV to 10~keV band. That band lies outside our data, and these values are extrapolations of the fitted models. We quote them because 4~keV to 10~keV is where~\citet{Maeda2009} measured the partition with leverage from 3.4~keV to 40~keV, so it is the only band in which our models can be checked against a remnant-integrated measurement. We find $f_{\rm Th}^{4\text{--}10}=0.30$, 0.33, and 0.08 for the Low-Z, Mixed, and Metal-only models, respectively. The soft band therefore bounds $f_{\rm Th}^{4\text{--}10}$ from $\sim$0.08 to 0.33 and excludes $f_{\rm Th}^{4\text{--}10}=1$. Only the Metal-only value falls close to the~\citet{Maeda2009} range of 0.1 to 0.2. Taken at face value, their constraint mildly favors a metal-rich electron source for the thermal continuum. However, our extrapolation of a $kT\approx1.9$~keV to 2.1~keV fit likely underestimates the thermal share if a hotter component is present. 
The 4~keV to 6~keV Resolve fits of~\citet{Agarwal2026} give a non-thermal fraction of 47\% to 90\% across 1-arcmin regions, with a flux-weighted mean of 84\%. Because a steep thermal continuum contributes a larger share at 4~keV to 6~keV than at 4~keV to 10~keV, this is consistent with the $f_{\rm Th}^{4\text{--}10}\lesssim0.2$ found by~\citet{Maeda2009} and our Metal-only model. Their fits, however, also assume a pure-metal plasma, so this agreement shows consistency rather than an independent constraint on the electron source.

\textit{Thermal plus synchrotron (Th+SR).} To test whether a physical synchrotron spectrum can replace the power law, we use the synchrotron model \texttt{srcut}, fixing the radio index at $\alpha=0.77$ and the 1~GHz flux at its epoch-2022 value of 2.1$\times10^{-23}$~W m$^{-2}$ Hz$^{-1}$ (2100~Jy; \citealt{Trotter2017}). We pair it with the Metal-only plasma, the case most favorable to synchrotron emission, and fix $N_{\rm H}$ at $1.48\times10^{22}$~cm$^{-2}$. This radio-anchored model fits significantly worse than Th+PL ($C=517.6$, $\Delta{\rm AIC}=+28.6$). Below its roll-off, \texttt{srcut} approaches $\Gamma=1+\alpha\approx1.8$, much harder than the data require. Freeing $N_{\rm H}$ narrows the gap to $\Delta{\rm AIC}=+12.3$, but only by pushing the roll-off to $6.7\times10^{17}$~Hz ($h\nu\approx2.8$~keV) and lowering $N_{\rm H}$ to $1.24\times10^{22}$~cm$^{-2}$, 16\% to 20\% below the Th+PL fits. Freeing the normalization instead (Low-Z plasma, $\alpha=0.7$) requires 3.8$\times10^{-23}$~W m$^{-2}$ Hz$^{-1}$ (3800~Jy), $\approx1.8$ times the radio flux. \citet{Maeda2009} found a smaller excess of the same kind ($\sim$40\%) at 3.4~keV to 40~keV. 
The roll-off varies across the remnant, from $\sim$0.4~keV to $\sim$2.3~keV ($\sim$1$\times10^{17}$~Hz to 6$\times10^{17}$~Hz) in the srcut-equivalent estimates of~\citet{Grefenstette2015}, who also find that the hard X-ray steepening is more gradual than a single cutoff allows and attribute it to a range of electron cutoff energies.
Over 0.7~keV to 2.5~keV, a $\Gamma=3.1$ power law is also close in shape to the continuum of a hotter thermal plasma, and $\Gamma=3.1$ is the index~\citet{HelderVink2008} used as the thermal/non-thermal dividing line. The excess is therefore consistent with, but not proof of, the soft extension of the known synchrotron component.

\textit{Robustness of the mass ratios.} The \texttt{bvpshock} mass ratios fit to the thermal models shown in Table~\ref{tab:continuum} can be separated into robust and model-dependent quantities. Across the Th+PL models, Mg/Si and S/Si agree to within 3\% and Ne/Si to within 10\%. The Th+SR fit stays within $\sim$6\% of these for Mg/Si and S/Si, and within $\sim$20\% for Ne/Si. O/Si is not a measurement: O is fixed in all but the Mixed model (see above). Removing the non-thermal component (Th) distorts even the line-bearing ratios. Ne/Si more than doubles, since the Ne\,\textsc{ix}--\textsc{x} lines lie at the soft edge of the band where they blend with Fe~L. Mg/Si rises by $\sim$45\%, S/Si falls by $\sim$15\% (S\,\textsc{xv} He$\alpha$ lies at the band edge), and O/Si rises by a factor of $\sim$4.5 as O becomes the main continuum source. We therefore regard Mg/Si and S/Si as measured, Ne/Si as measured to $\sim$20\% once a non-thermal continuum is included, and O/Si as set by the continuum model. \citet{Plucinsky2025} see a milder form of the same effect: in their SE region, attributing more continuum to the thermal plasma under a newer AtomDB release lowered all fitted abundances. Note also that the Metal-only Th+PL plasma is not O-dominated. With Si and S at $\sim$9 to 10 times their solar ratio to O, O and Si+S each supply $\sim$42\% of the free electrons. Only in the Th fit does O supply more than half the free electrons (68\%).

As discussed in Section~\ref{sec:abund}, the Fe-L emission is modeled through the separate Fe-rich component in all Th+PL models. The \texttt{bvpshock} takes up Fe only when the non-thermal continuum is absent or misshapen: Fe/Si reaches 0.09 in the Th+SR fit and 0.95 in the Th fit, where Fe~L absorbs the continuum mismatch.

These conclusions are limited by four factors. (i) The shape degeneracy between a steep power law and hot bremsstrahlung is intrinsic to the band. (ii) Without reliable data above 2.5~keV, a hot thermal component is unconstrained: a linked-abundance two-temperature model converges to similar temperatures (1.88~keV and 2.26~keV) rather than to the cool and hot phases that Resolve separates using Fe~K (Section~\ref{sec:abund}). (iii) Atomic data are incomplete, and mismodeled Fe~L can mimic continuum: even with Resolve, the cool and hot thermal normalizations in the SE region rose by 22\% and 40\%, respectively, between AtomDB releases, while the power-law normalization fell by 35\%~\citep{Plucinsky2025}. (iv) The Th+SR test assumes a single-zone \texttt{srcut}. A co-spatial CCD spectrum with an independent response, and a joint fit extending above 2.5~keV, would address (ii) and (iii). In summary, the spectrum requires a continuum component beyond a single thermal plasma, but does not determine whether that component is thermal or non-thermal.

\begin{deluxetable*}{lccccc}
    \tablecaption{Comparison of Continuum Models\label{tab:continuum}}
    \tablehead{
      \colhead{Continuum} & \colhead{Th+PL} & \colhead{Th+PL} & \colhead{Th+PL} &
      \colhead{Th+SR} & \colhead{Th} \\
      \colhead{Electron Source} & \colhead{Low-Z} & \colhead{Mixed} &
      \colhead{Metal-only} & \colhead{Metal-only} & \colhead{Metal-only}
    }
    \startdata
        $N_{\rm H}$ ($10^{22}$~cm$^{-2}$) & 1.48 & 1.47 & 1.54 & 1.48\tablenotemark{a} & 2.13 \\
        $kT$ (keV) & 1.92 & 1.86 & 2.09 & 1.57 & 1.78 \\
        O/Si & 1.455 & 1.153 & 1.566 & 1.787 & 6.762 \\
        Ne/Si & 0.215 & 0.207 & 0.227 & 0.247 & 0.479 \\
        Mg/Si & 0.158 & 0.157 & 0.160 & 0.167 & 0.233 \\
        S/Si & 0.760 & 0.766 & 0.746 & 0.772 & 0.643 \\
        Fe/Si\tablenotemark{b} & $<$0.067 & $<$0.054 & $<$0.063 & 0.091 & 0.946 \\
        \hline
        $K_{\rm bvpshock}$ & 0.446 & 0.542 & 0.469 & 0.611 & 2.77 \\
        $K_{\rm PL}$ & 0.652 & 0.621 & 0.842 & \nodata & \nodata \\
        $S_{\rm 1\,GHz}$ (Jy) & \nodata & \nodata & \nodata & 2100\tablenotemark{a} & \nodata \\
        $f_{\rm Th}^{0.7\text{--}2.5}$ (0.7~keV to 2.5~keV) & 0.23 & 0.26 & 0.08 & 0.11 & 1 \\
        $f_{\rm Th}^{4\text{--}10}$ (4~keV to 10~keV) & 0.30 & 0.33 & 0.08 & 0.04 & 1 \\
        \hline
        $C$ / d.o.f. & 487.0/434 & 486.7/433 & 487.2/434 & 517.6/435 & 685.9/435 \\
        $\Delta$AIC & 0 & $+1.7$ & $+0.2$ & $+28.6$ & $+196.9$
    \enddata
    \tablecomments{The thermal + \texttt{powerlaw} (Th+PL) models include a
    $\Gamma=3.1$ power law. The thermal + \texttt{srcut} (Th+SR) model replaces the
    power law with the synchrotron model \texttt{srcut} ($\alpha=0.77$). The
    thermal-only (Th) model has no non-thermal component. The electron source is
    solar H--N (Low-Z), Low-Z with O free (Mixed), or a metal-only plasma with H,
    He, C, and N set to zero (Metal-only). X/Si values are mass ratios in the
    \texttt{bvpshock} component, based on the solar abundances of
    \citet{wilm:2000}. $K_{\rm bvpshock}$ and $K_{\rm PL}$ are the component
    normalizations, and $S_{\rm 1\,GHz}$ is the \texttt{srcut} flux at 1~GHz.
    $f_{\rm Th}=F_{\rm Th}/(F_{\rm Th}+F_{\rm NT})$ is the thermal fraction of the
    continuum in the stated band; the 4~keV to 10~keV values are extrapolations of
    the fitted models (Section~\ref{sec:continuum}).}
    \tablenotetext{a}{Fixed.}
    \tablenotetext{b}{Where Fe and Ni are consistent with zero, the one-sided 90\%
    upper limit is listed.}
\end{deluxetable*}

\subsection{Limits on Charge Exchange}
\label{sec:cx}

We tested Cas~A for a charge exchange (CX) contribution following~\citet{Gu2025}, who found evidence for CX in XRISM/Resolve spectra of the supernova remnant N132D. To our best-fit (base) model (Section~\ref{sec:models}), we added the AtomDB CX model~\citep[\texttt{vacx2}, v2.1.0;][]{ACX2-3,ACX2-2,ACX2-1} with single-capture recombination (\texttt{recombtype}=1) and the separable $l$-distribution (\texttt{acxmodel}=8), convolved with \texttt{cflux} to fit the unabsorbed CX flux directly. The CX temperature, velocity broadening, redshift and abundances were linked to the \texttt{bvpshock} component, and the He donor fraction was fixed at the solar value of 0.09. We first fit only the component normalizations, plasma temperatures, CX collision velocity and CX flux, then thawed the remaining parameters and refit (Table~\ref{tab:xspec-cx}).

Adding CX lowers the C-statistic by 7.4 for two additional parameters ($\Delta$AIC = $-3.4$), so the base model has a relative likelihood of 18\% compared with the CX model. All parameters of the CX model lie within the 90\% confidence intervals of the base model. The largest change is in S, which rises from 10.4 to 12.1 and raises S/Si by 12\% to 0.85, above the 90\% confidence interval of the base model (Table 4) and further from the Resolve values. In N132D, adding CX lowered Si and S by 20\% and 4\%, respectively~\citep{Gu2025}, which likewise raised S/Si by $\sim$20\%. The fitted collision velocity is 37~km~s$^{-1}$. Within this model the unabsorbed CX flux is $5.2 \times 10^{-11}$ erg cm$^{-2}$ s$^{-1}$ in our 0.7 keV to 2.5 keV band, $\sim$2\% of the total unabsorbed flux.
Extrapolated to the 1.7~keV to 3.0~keV band of~\citet{Gu2025}, the 68\% upper limit, matching their convention, is 
$5.4\times10^{-11}$~erg~cm$^{-2}$~s$^{-1}$ ($\sim$5\% of the flux), comparable to the $\lesssim$4\% found in N132D.

The Micro-X spectrum thus shows only a slight preference for a CX contribution. The CX flux lies mainly within the broadened Si He$\alpha$, Si Ly$\alpha$ and Mg Ly$\alpha$ lines, where it is degenerate with the thermal emission, so a non-zero CX normalization does not by itself indicate CX. As~\citet{Plucinsky2025} showed, incomplete atomic data can leave line-like features that may look like charge exchange until new transition data are added. The most distinctive CX features in our band, Si XIII transitions from $n=8$ and $n=9$ near 2.41~keV, are obscured by the $\sigma_v\approx1900$~km~s$^{-1}$ broadening and by the detector's low-energy tail off the S He$\alpha$ line. A Gaussian at 2.407~keV, with width 0.02~keV to match the broadening, added to the base model is not favored ($\Delta C=-0.6$, $\Delta{\rm AIC}=+1.4$). The existing XRISM/Resolve observations~\citep{Plucinsky2025} cover both this feature and the Si\,\textsc{xiv} $n=8$ and $n=9$ lines near 2.63~keV and could test for CX features directly, as could future NewAthena/X-IFU spectra.

\begin{deluxetable}{llr}
    \tablecaption{Parameters of the Charge Exchange Model\label{tab:xspec-cx}}
    \tablehead{
      \colhead{Component} & \colhead{Parameter} & \colhead{Value}
    }
    \startdata
        \texttt{tbabs} & $N_{\mathrm{H}}$ ($10^{22}$~cm$^{-2}$) & 1.51 \\
        \texttt{bvpshock} & $kT_{\mathrm{e}}$ (keV) & 1.74 \\
         & Ne/Si & 0.206 \\
         & Mg/Si & 0.158 \\
         & S/Si & 0.848 \\
         & Norm & 0.411 \\
        \texttt{bvnei} & $kT_{\mathrm{e}}$ (keV) & 4.82 \\
         & Norm ($10^{-5}$) & 2.79 \\
        \texttt{powerlaw} & Norm & 0.700 \\
        \texttt{vacx2} & Collision velocity (km~s$^{-1}$) & 37 \\
         & $F_{\mathrm{CX}}$ ($10^{-11}$~erg~cm$^{-2}$~s$^{-1}$) & 5.19 \\
        \hline
        \multicolumn{3}{c}{Fit} \\
        \hline
        \multicolumn{2}{l}{C-stat / d.o.f.} & 479.6 / 432 \\
        \multicolumn{2}{l}{$\Delta$AIC} & $-3.4$
    \enddata
    \tablecomments{X/Si values are mass ratios in the \texttt{bvpshock} component.
    $F_{\mathrm{CX}}$ is the unabsorbed charge exchange flux in the 0.7~keV to
    2.5~keV band. $\Delta$AIC is relative to the base model
    (Table~\ref{tab:xspec-model}).}
\end{deluxetable}

\section{Cosmic-Ray Detector Interactions}
\label{sec:cosmic-rays}

Cosmic ray (CR) interactions with a microcalorimeter array can produce a significant non-X-ray background (NXB), and are especially relevant during the observation of faint, distributed sources. Identifying and rejecting these events is an important requirement of imaging X-ray spectrometers operating in space, such as XRISM/Resolve and NewAthena/X-IFU, both of which require a dedicated anti-coincidence detector for this purpose as well as the implementation of pixel-to-pixel coincidence screening. Micro-X lacks an anti-coincidence detector, but its observation of events coincident across multiple pixels may be beneficial to the detector design and rejection algorithms of future X-ray missions. For this purpose, we include here a brief description of such events. These results complement the existing knowledge base for cosmic-ray effects in silicon-thermistor-based X-ray microcalorimeters, represented by \citet{Kilbourne_2018}, \citet{Kilbourne_2006}, and \citet{Kilbourne_2004}.

During the 328.4~s observation of Cas~A, 23 triggers in the TES detector array are consistent with CRs depositing energy as minimum-ionizing particles passing through the detector chip. CRs, primarily protons, deposit energy proportional to their track length in various parts of the detector chip and produce a thermal signal in the TES pixels. For example, a typical CR might deposit 116~keV as it passes through the 300~$\mu$m Si substrate of the Micro-X detector chip~\citep{Takahashi2026}. Details of the Micro-X detector chip materials and geometry are described in~\citet{Eckart2013}. Particles that pass through the Bi absorber of a pixel can mimic an X-ray, whereas a CR that passes through the Si frame between pixels or in the large area outside of the close-packed pixels can produce a thermal event measurable across the array. The Si frame will receive larger energy impulses than the absorbers, causing a temperature change on the frame that results in a measurable response on all pixels simultaneously. Additionally, a CR may generate secondary particles as it passes through the detector housing materials, causing two or more non-adjacent TES detectors to trigger simultaneously. While Micro-X lacks an anti-coincidence detector to validate the presumed CR origin of a subset of these interactions, CRs can be differentiated from X-rays if they deposit out-of-band energy or produce a distributed thermal event across the array.  We note that for X-IFU and Resolve, the anti-coincidence detector is designed to veto CRs that interact within the area of the array, not the entire silicon frame outside of the array.  For Resolve, 8.3\% of the NXB is rejectable only by pixel-to-pixel coincidence or pulse shape.  We also note that coincidence does not always indicate a CR origin. As first reported in \citet{Kilbourne_2006}, escape electrons from one absorber can scatter into another absorber, distributing the energy of the X-ray across two pixels and the surface of scattering. Even if not of CR origin, it is important to identify and characterize all coincident events that occur at rates higher than expected from Poisson statistics and the source flux.

\begin{figure*}[htbp]
    \centering
    \begin{tabular}{c c}
        \includegraphics[width=0.45\textwidth]{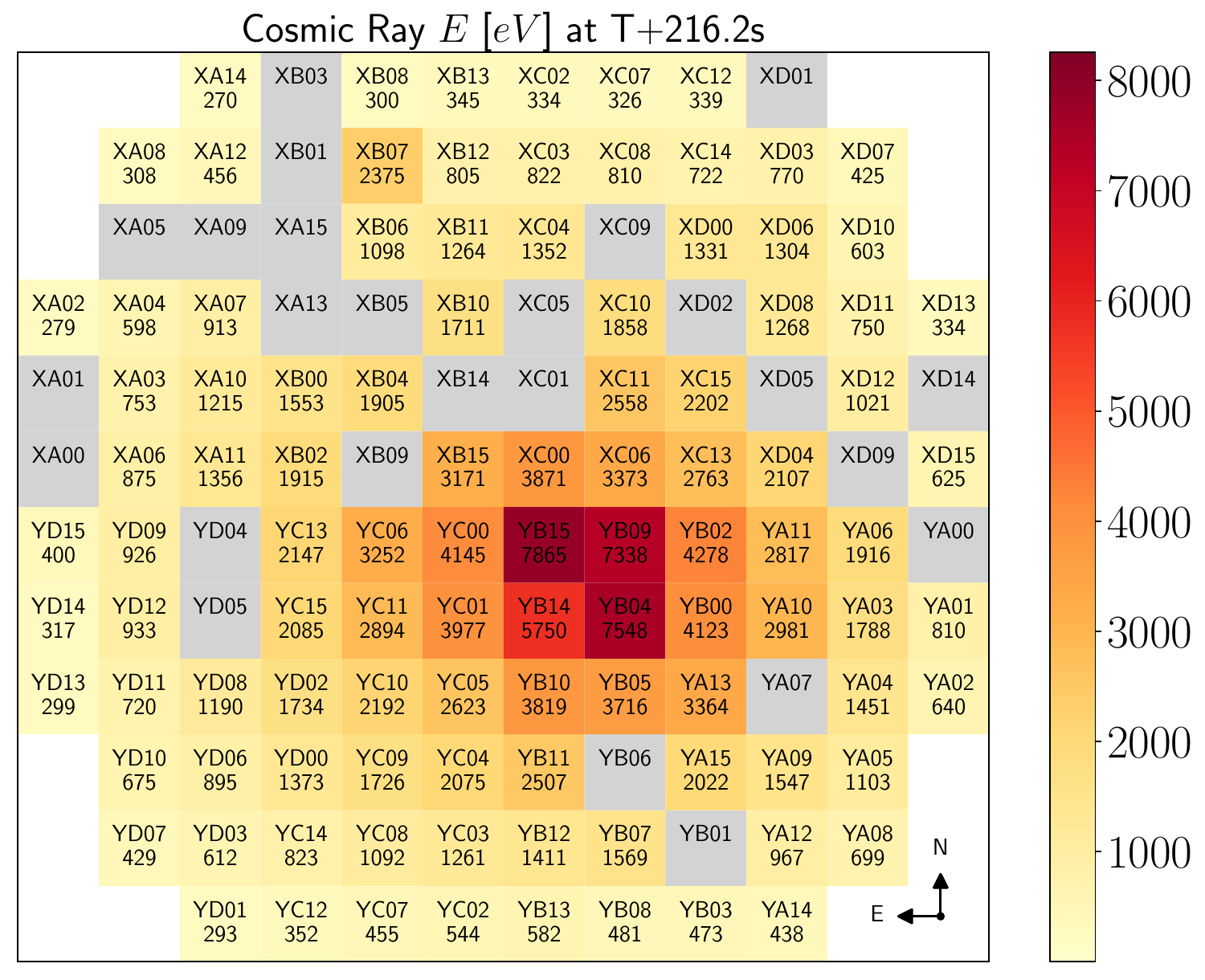} &
        \includegraphics[width=0.45\textwidth]{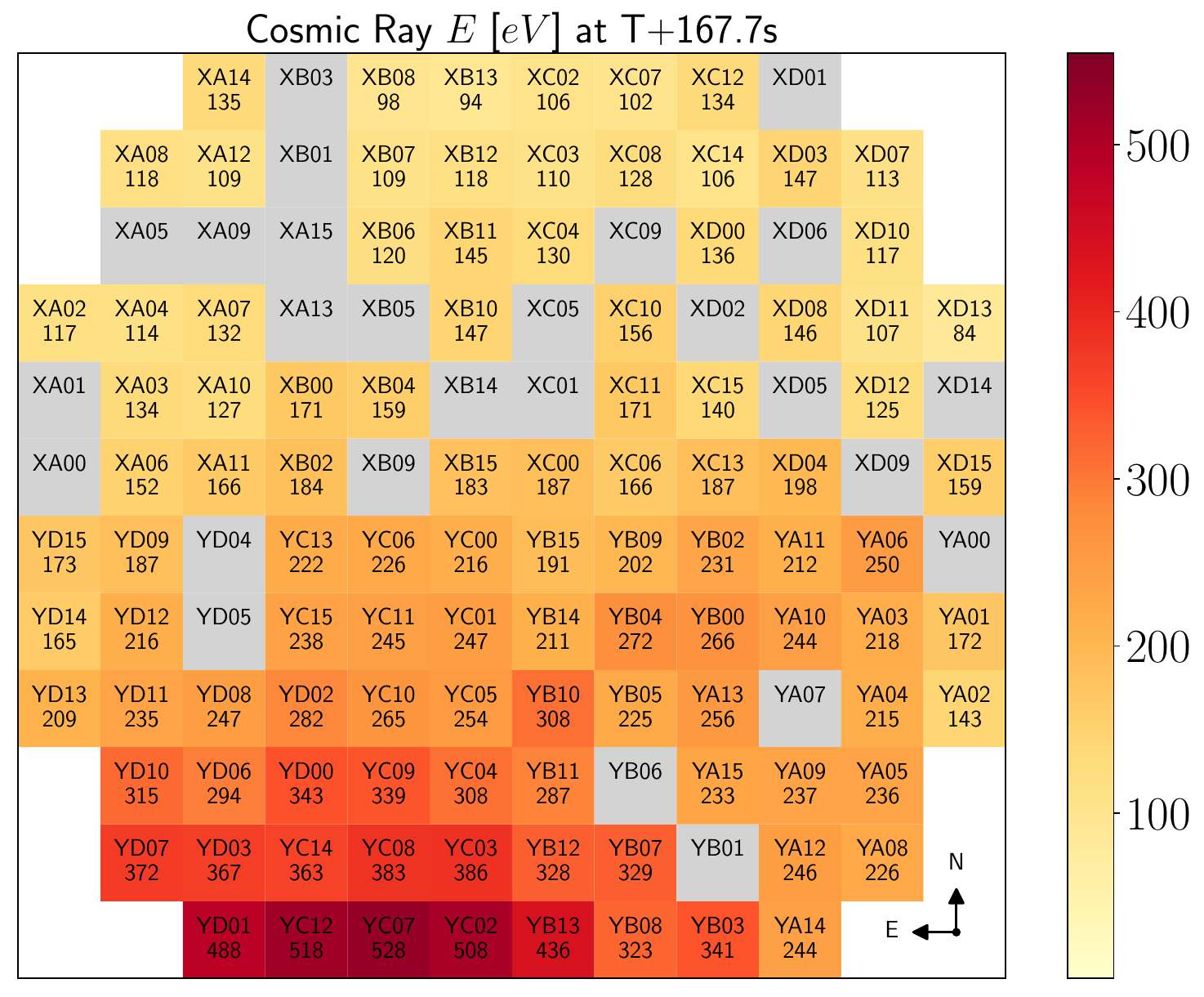} \\
        \includegraphics[width=0.45\textwidth]{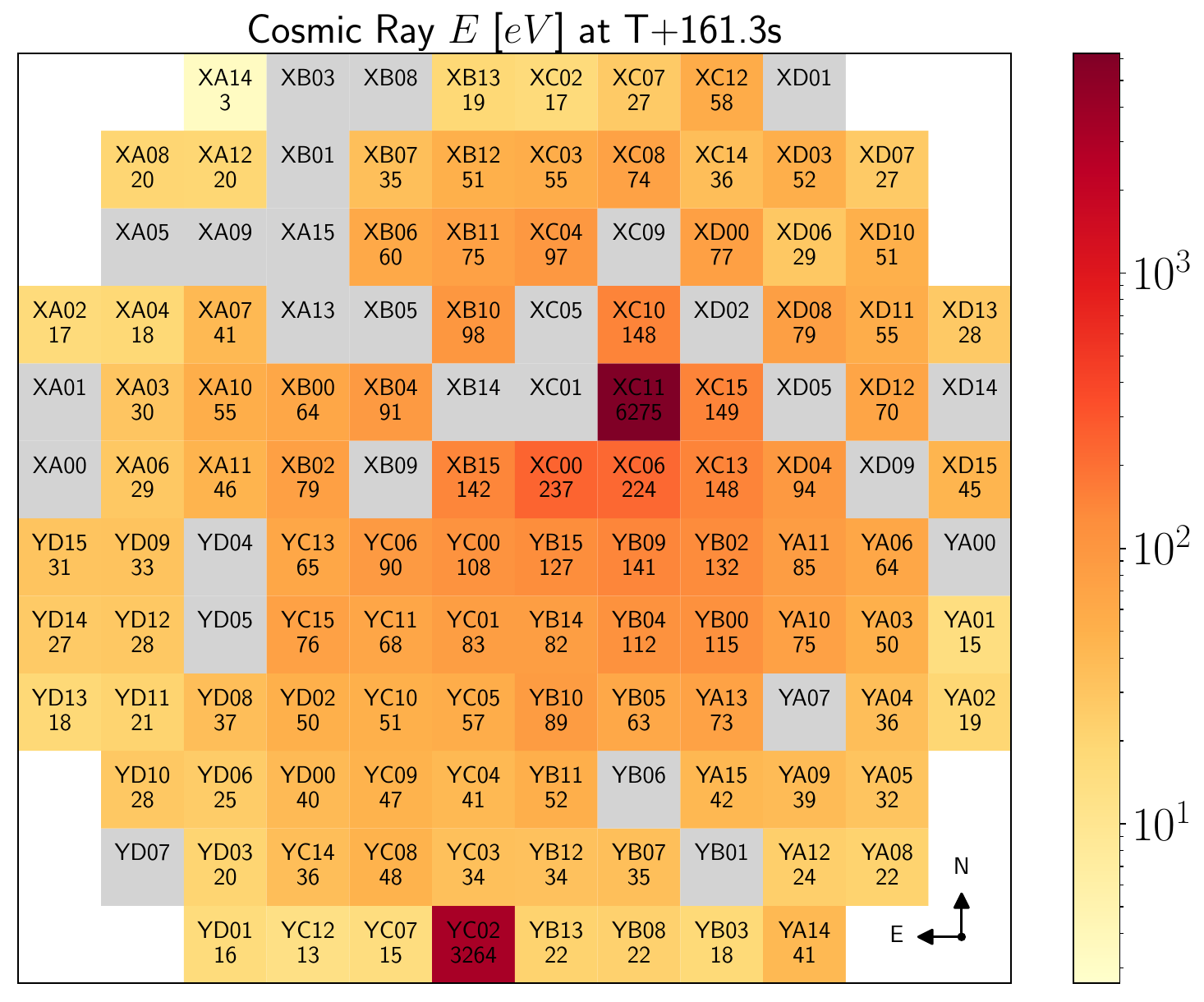} &
        \includegraphics[width=0.45\textwidth]{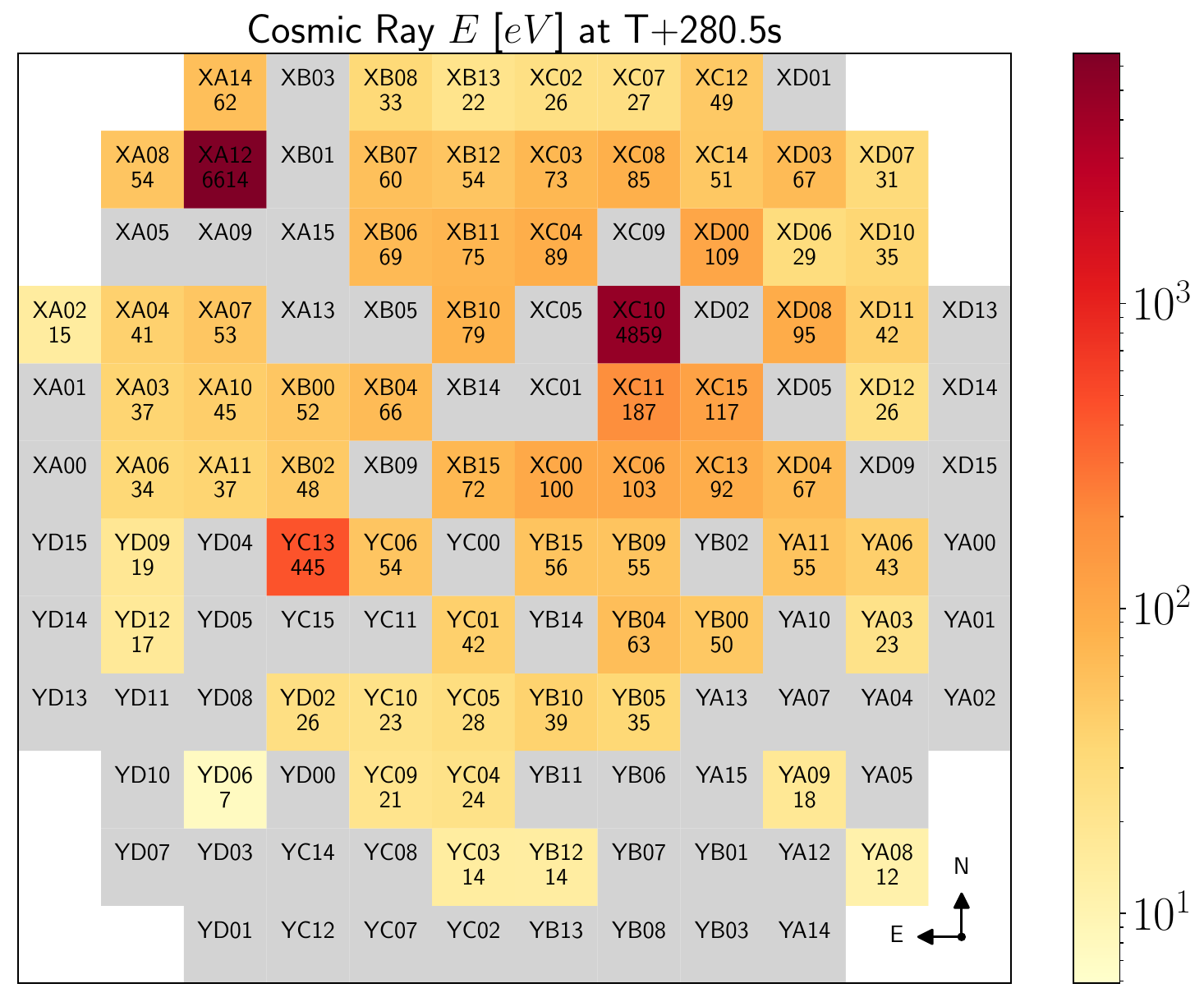} \\
        \includegraphics[width=0.45\textwidth]{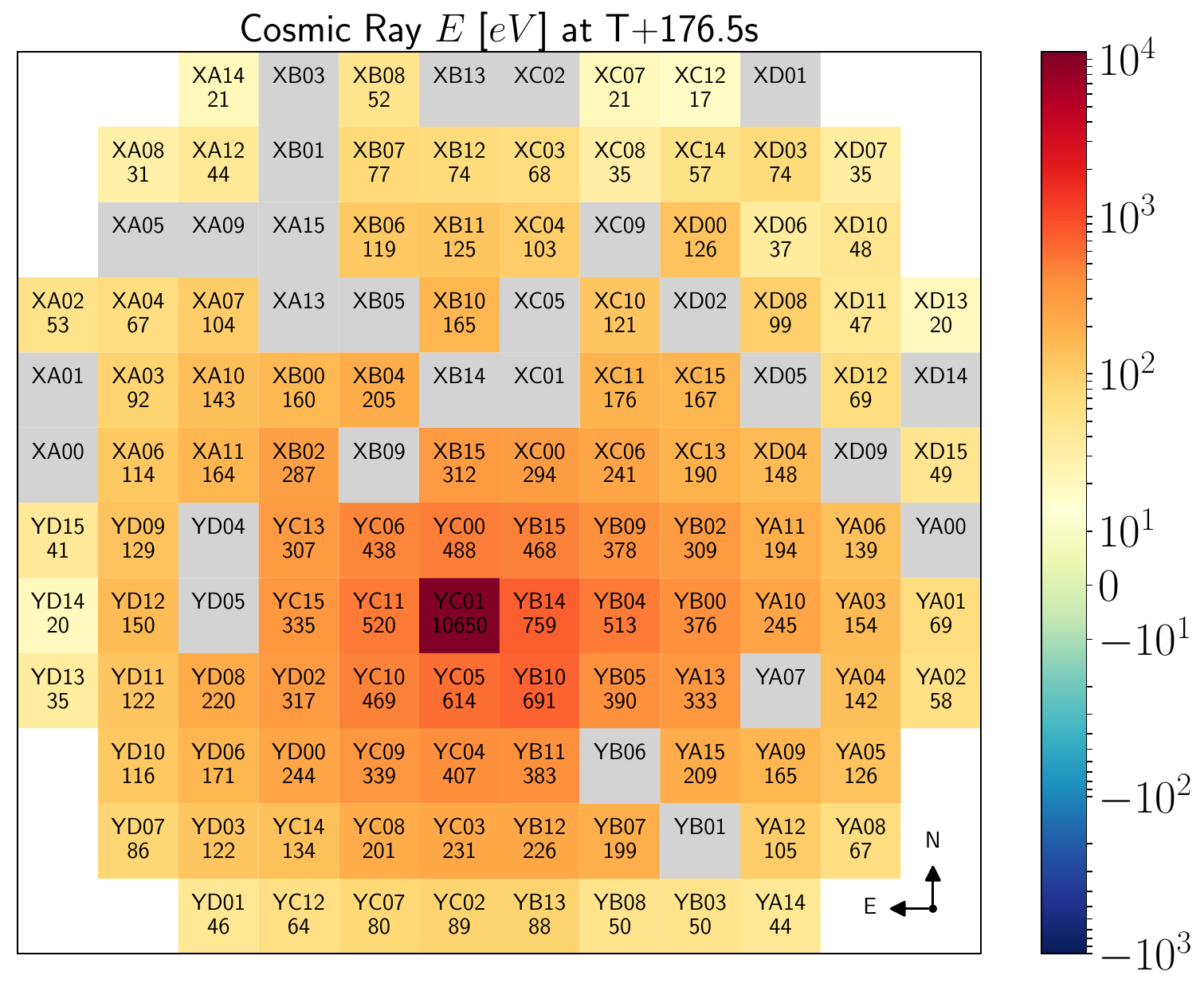} &
        \includegraphics[width=0.45\textwidth]{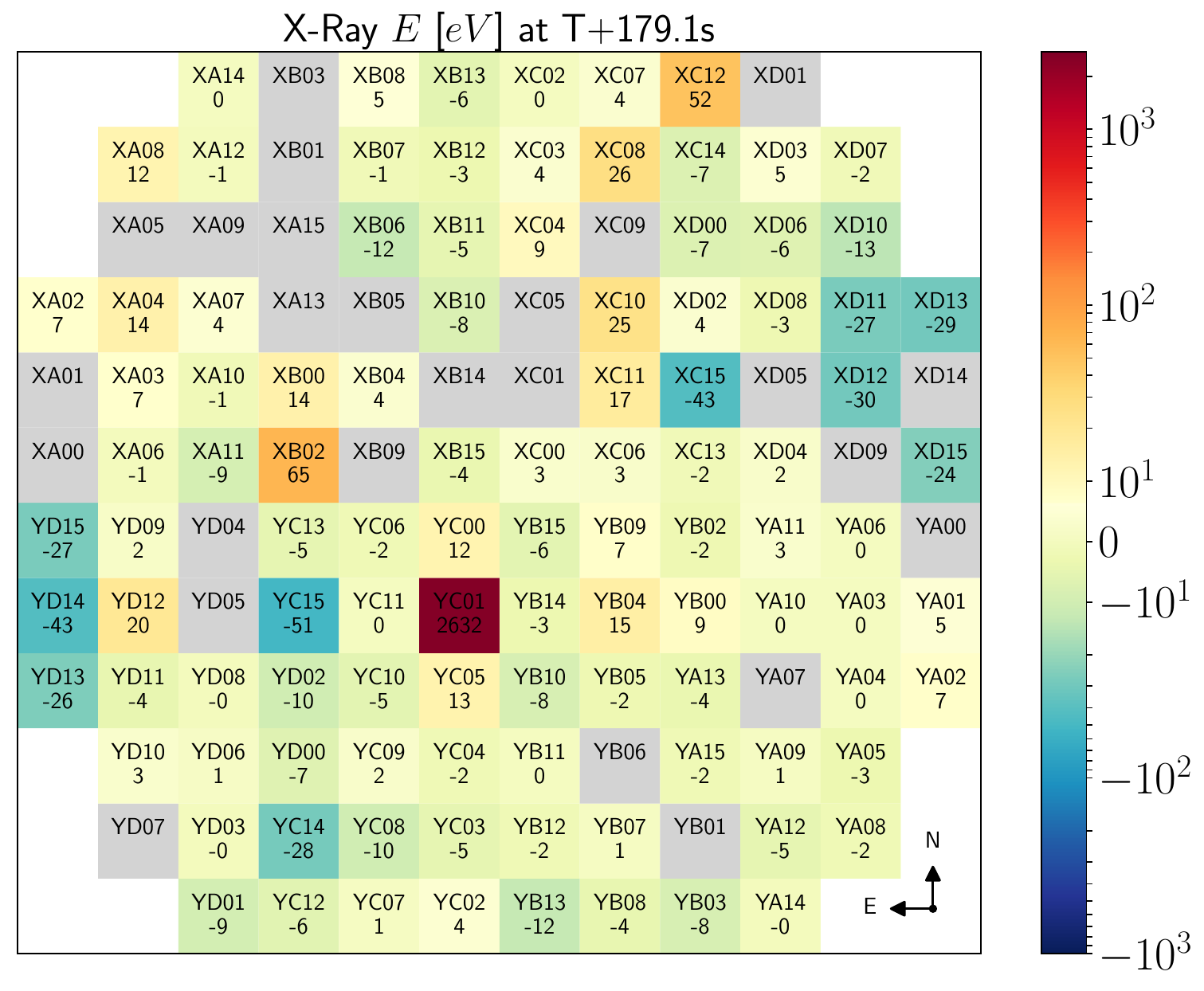} \\
    \end{tabular}
    \caption{Select cosmic ray interactions in flight. The color bars show energy measured per pixel in eV. (Top Left) The most energetic cosmic ray interaction at T+216.2~s. A total of 171.8~keV was measured in the TES array. This event is an example interior frame hit near YB15, with a secondary particle or coincident X-ray at XB07. (Top Right) An example off-array frame interaction recorded at T+167.7~s. (Middle Left) An example absorber hit with a log-scale colorbar to show the energy gradient away from the impact at XC11. A secondary particle or coincident X-ray is measured on YC02. (Middle Right) The CR interaction at T+280.5~s with a log-scale colorbar to show energy gradients away from two interaction sites at XC10 and XA12. The pulse on YC13 is likely a coincident X-ray with lag of -7.3 samples (336~$\mu$s). (Bottom) Comparison of a cosmic ray interaction (Left) and calibration X-ray (Right) originating on the same pixel, YC01. The colorbar is shown with a symmetric log-scales to contrast the thermal gradient of the CR interaction with the sampled noise of the X-ray interaction.}
    \label{fig:cosmicray}
\end{figure*}

Cosmic-ray candidate events were identified by searching the continuous, untriggered data stream for coincident pulses and sudden correlations in pixel output. For each candidate event, traces from all active pixels were generated at the identified time and in each case were found to exhibit pulses with a typical X-ray pulse shape. The analysis steps presented in Section~\ref{sec:XrayPulseProc} were applied to assign an energy to each event. The energies of the correlated events were summed to estimate the lower limit for the total amount of energy deposited by the candidate event. %
Figure~\ref{fig:cosmicray} shows maps of the energies measured by each TES during five example CR interactions and, for comparison, one X-ray event.

Events were sorted into three classes of possible CR interactions: absorber hits, frame hits within the array,
and off-array frame hits.
For absorber hits, a large pulse with X-ray-like energy on a single pixel is coincident with proportionally small pulses across the rest of the array. In this case, it is likely that a primary CR passed through the absorber and the membrane and possibly a very small volume of the Si frame, so only a small fraction of the total energy was deposited outside of the absorber to be measured by nearby pixels. Frame hits within the array, in contrast, are characterized by a strong gradient in energy away from the point of impact without a standout energy deposition as in the absorber hit case. Some events identified as interior frame hits could actually be CR absorber hits on dead (non-read-out) pixels, or gamma rays absorbed directly by the frame at the gap between absorbers. The two largest CR energy depositions (recording 171.8~keV and 82.1~keV respectively) are believed to be frame hits by primary CRs. Lastly, an off-array frame hit produces a gradient of energies across the array without a peak.

In some cases a CR may be accompanied by a secondary event, such as an electron freed from the detector housing by the primary CR. Events with a coincident pulse that stands above the primary CR energy gradient are classified as having a secondary interaction if the lag of the secondary is within $\pm$5 samples (a 507~$\mu$s window), or as having a coincident X-ray if the lag is greater than 5 samples. The CR in Figure~\ref{fig:cosmicray} (Middle Right) shows a primary interaction at XA12 and a possible secondary interaction at XC10. Only in this case, both the primary and secondary interaction sites appear to have a thermal gradient away from the interaction sites. All other candidate secondary interactions, such as XB07 in the largest CR interaction shown in Figure~\ref{fig:cosmicray} (Top Left), lack this secondary gradient. It is likely that many of these secondary events are actually coincident X-rays rather than secondary CR particles. The in-flight probability of measuring at least one X-ray on any pixel within $\pm$5 samples of a CR event, including calibration X-rays and adjusting for data loss on detector side Y, is 9.0\%. Thus 2.1 of the 23 observed CR events are expected to include a coincident X-ray. Assuming the secondary particle in the CR at T+280.5~s is a true secondary interaction due to the twin energy gradients, the four remaining secondary interactions are consistent with the coincident X-ray rate $P(X\ge4)=14.7\%$.

Table~\ref{tab:cr-energies} lists the classifications for the 23 observed CR events along with their arrival times, interaction locations, measured energies, and possible secondary interactions. The hit location and peak energy of each event and its secondary interactions are noted. While the interaction site of off-array events is unknown, the listed peak gives an indication of the location where the event occurred. We note that the total energy measured for each event, $E_{\mathrm{Total}}$, is not the energy deposited by the CR, but an approximation of the total energy sensed by the pixels in the array, and is used only as a benchmark for comparison. %

\begin{deluxetable*}{lcccccc}
    \tablecaption{Cosmic-Ray Energy Depositions in the Micro-X TES Array\label{tab:cr-energies}}
    \tablehead{
      \colhead{Classification} & \colhead{Time} &
      \colhead{$E_{\mathrm{Total}}$} & \colhead{Peak} &
      \colhead{$E_{\mathrm{Peak}}$} & \colhead{Secondary} &
      \colhead{$E_{\mathrm{Sec}}$} \\
      \colhead{} & \colhead{(s)} & \colhead{(keV)} & \colhead{Pixel} &
      \colhead{(eV)} & \colhead{Pixel} & \colhead{(eV)}
    }
    \startdata
        Off-array frame & 115.4 & 11.6\tablenotemark{a} & XD07 & 374 & \nodata & \nodata \\
        Absorber + sec. & 161.3 & 15.3 & XC11 & 6275 & YC02 & 3264 \\
        Off-array frame & 167.7 & 22.2 & YC07 & 528 & \nodata & \nodata \\
        Interior frame & 169.6 & 13.4 & XA03 & 876 & \nodata & \nodata \\
        Absorber & 176.5 & 28.8 & YC01 & 10,650\tablenotemark{b} & \nodata & \nodata \\
        Off-array frame & 185.1 & 6.0 & XD15 & 145 & \nodata & \nodata \\
        Off-array frame & 214.4 & 11.0 & XC02 & 290 & \nodata & \nodata \\
        Interior frame + sec. & 216.2 & 171.8 & YB15 & 7865\tablenotemark{b} & XB07 & 2375 \\
        Interior frame + sec. + sec. & 222.4 & 80.2\tablenotemark{a} & XA10 & 5946 & XC10, YB00 & 3380, 1371 \\
        Off-array frame & 245.0 & 5.2 & XD15 & 148 & \nodata & \nodata \\
        Absorber + coin. & 257.6 & 17.4 & XB10 & 1384 & YC13 & 5470 \\
        Interior frame & 262.0 & 4.6 & XB04 & 196 & \nodata & \nodata \\
        Off-array frame & 278.2 & 4.5 & YD15 & 150 & \nodata & \nodata \\
        Absorber + sec. + coin. & 280.5 & 15.2\tablenotemark{a} & XA12 & 6614 & XC10, YC13 & 4859, 445 \\
        Off-array frame & 300.9 & 13.3 & XD15 & 323 & \nodata & \nodata \\
        Absorber & 312.8 & 14.3 & XA11 & 6724 & \nodata & \nodata \\
        Absorber & 329.1 & 7.6 & XB11 & 1491 & \nodata & \nodata \\
        Off-array frame + coin. & 344.0 & 22.1 & XD03 & 482 & YB09 & 2943 \\
        Interior frame & 346.7 & 5.3\tablenotemark{a} & XC03 & 390 & \nodata & \nodata \\
        Absorber & 357.9 & 6.8\tablenotemark{a} & XB07 & 1618 & \nodata & \nodata \\
        Off-array frame + coin. & 368.2 & 9.5 & XD15 & 167 & YC04 & 2261 \\
        Interior frame & 409.5 & 14.7\tablenotemark{a} & XA12 & 863 & \nodata & \nodata \\
        Off-array frame + coin. & 410.3 & 10.0 & XA14 & 210 & XC13 & 1939
    \enddata
    \tablecomments{Times are relative to ignition (T = 0). Secondary interactions
    (sec.) and coincident X-rays (coin.) are both listed in the secondary columns,
    in the order given in the classification. The uncertainty on
    $E_{\mathrm{Total}}$ is approximately 0.1~keV, and the
    uncertainty on $E_{\mathrm{Peak}}$ and
    $E_{\mathrm{Sec}}$ varies from 5 to 20~eV depending on the energy
    resolution of the pixel (Appendix~\ref{ap:performance}).}
    \tablenotetext{a}{The cosmic ray arrived during a major frame drop on side Y,
    reducing $E_{\mathrm{Total}}$ compared to other events.}
    \tablenotetext{b}{Peak energy above the valid pixel energy calibration.}
\end{deluxetable*}

The 23 candidate CR events have interesting implications for NewAthena/X-IFU and similar X-ray microcalorimeter space missions. Only two of these events produced signals with total energy in the range of a typical CR deposition in the Si frame. In other cases, we speculate that the SiN$_\mathrm{x}$ membrane carries a thermal signal across the array before it is thermalized into the Au heat-sinking layer that covers the backside of the Si frame. \citet{Crowder:2012} found that a Au coating on the Si substrate of their thermistor-based microcalorimeter array reduced CR triggers from 0.1~counts~s$^{-1}$~mm$^{-2}$ to 0.007~counts~s$^{-1}$~mm$^{-2}$, but notably did not eliminate such events. Heat-sinking Au added to the front and back of the Hitomi/SXS array reduced the size of frame events by a factor of $\sim20$ relative to Suzaku/XRS \citep{Kilbourne_2018}, making most of them smaller than the trigger threshold, shifting them from background to noise. In our observation, events classified as absorber hits may be the result of a small energy deposition directly into the thin SiN$_\mathrm{x}$ membrane within the array, whereas off-array events are likely to have deposited more energy ($\sim$100~keV) but with faster thermalization in the backside Au layer. 

The geometry of the X-IFU TES array and pixels differs significantly from the Micro-X design, but they use similar materials, including the backside Au heat-sinking layer. Measurements and modeling of the response of an X-IFU prototype to alpha particles \citep{Hull_2023} suggest that the current X-IFU heat-sinking design will comply with the term in the energy-resolution budget allocated to thermal noise from cosmic rays.  The use of pixel-to-pixel coincidence screening is already included in the plans for minimizing the X-IFU background \citep{Lotti_2021}; these Micro-X results demonstrate the efficacy of this approach.

\section{Summary}
\label{sec:conclusions}

On August 21, 2022, the Micro-X sounding rocket observed the supernova remnant Cas~A, collecting the first astrophysical data with TES microcalorimeters and their time-division multiplexed SQUID readout in space. The cryogenic systems regulated the detectors at 75~mK~$\pm$~10~$\mu$K from T+118~s, 32~s earlier than on the first flight because of the lower 200~mK launch temperature. Cas~A was imaged $\sim$2~arcmin from the array center, consistent with the 1.7~arcmin~$\pm$~0.2~arcmin post-flight alignment offset and well within the 5~arcmin pointing requirement. Although a large fraction of the side~Y flash data was lost, the redundant telemetry stream preserved all data for pixels in the telemetry mask. For the remaining pixels, we adapted the multi-pulse fitting technique of~\citet{fowler_microcalorimeter_2015} to fit piled-up pulses and traces with missing data using the corresponding sub-matrix of the noise covariance. The 328.4~s observation recorded 17,899 events in the science band, for an effective exposure of 237.5~s. Including an energy-dependent gain uncertainty, which is the dominant systematic uncertainty of the observation ($\sigma_{\rm gain} = 2.8$~eV at 1856~eV), the co-added energy resolution is 8.4~eV~FWHM at the calibration lines, 11.0~eV at Si~He$\alpha$, and at most 11.9~eV across the 0.7~keV to 2.5~keV science band.

The remnant-integrated spectrum is dominated by the Si He$\alpha$ complex, with strong Si Ly$\alpha$, Mg He$\alpha$, and S He$\alpha$ lines and Fe-L emission near 1~keV. It is well described by an absorbed plane-parallel shock (\texttt{bvpshock}), a separate Fe-rich NEI plasma, and a $\Gamma = 3.1$ power law (C/d.o.f.~$=487.0/434$). The shocked-ejecta component has $kT = 1.92$~keV, $\tau_u = 1.12\times10^{11}$~s~cm$^{-3}$, and Si and S abundances of $\sim$10 times solar, identifying it with reverse-shocked ejecta. Its temperature is an emission-weighted average of the multi-temperature ejecta. It lies between the cool and hot components resolved by XRISM/Resolve~\citep{Plucinsky2025} and close to the Chandra average~\citep{Hwang2012}. The ionization timescale shows that the Si- and S-emitting ejecta are far from collisional ionization equilibrium and implies $n_e \gtrsim 10$~cm$^{-3}$. Lines are broadened by $\sigma_v = 1900$~km~s$^{-1}$ (90\% CI 1785~km~s$^{-1}$ to 1946~km~s$^{-1}$), equivalent to a thin shell expanding at $\approx$3300~km~s$^{-1}$. This width is consistent with the bulk velocities of bright knots~\citep{Lazendic:2006, Rutherford:2013a} and with the $\approx$2200~km~s$^{-1}$ width obtained by combining the Resolve SE and NW components. The Fe-L emission requires a distinct Fe-rich composition, not only a separate temperature ($\Delta$AIC~$=+41.5$ without it). Its temperature and ionization timescale, however, are degenerate when constrained by Fe-L alone.

Relative to Si, the Mg and S mass ratios of the shocked ejecta (Mg/Si~$=0.158$, S/Si~$=0.76$) are robust, changing by $\lesssim$6\% across all continuum models that include a non-thermal component. Ne/Si is constrained to $\sim$20\%, while O/Si is set by the continuum assumption and is not measured. Mg/Si agrees with Chandra and XMM-Newton results~\citep{Hwang2012, Willingale:2002} and is about half the Resolve values. S/Si is higher than other measurements, possibly because S He$\alpha$ lies at the edge of our band. The spectrum requires a continuum component beyond a single thermal plasma ($\Delta$AIC~$\geq 84$). It strongly rejects a thermal-only continuum supplied by O and heavier elements ($\Delta$AIC~$=+197$), the convention of Chandra ejecta studies, although this test does not apply to fits of small, ejecta-dominated regions. Once a non-thermal component is included, the electron source of the thermal plasma is unconstrained. The models allowed by the data extrapolate to a 4~keV to 10~keV thermal fraction of $\sim$0.1 to 0.33, and only the metal-only plasma falls near the 0.1 to 0.2 range measured by Suzaku~\citep{Maeda2009}. A single-zone synchrotron model normalized to the radio flux is disfavored ($\Delta$AIC~$=+28.6$), so the excess continuum is consistent with, but does not prove, a soft extension of the known synchrotron emission.

Adding a charge exchange (CX) component improves the fit only slightly ($\Delta$AIC~$=-3.4$). It contributes $\sim$2\% of the 0.7~keV to 2.5~keV flux, with a 68\% upper limit of $\sim$5\% in the 1.7~keV to 3.0~keV band, comparable to the limit found in N132D~\citep{Gu2025}. Because the CX flux lies mostly within the velocity-broadened thermal lines and the most distinctive CX features are not resolved, the Micro-X spectrum does not establish a CX contribution. 

During the observation, 23 candidate cosmic-ray interactions were identified and classified as absorber, frame, or off-array hits. Only two deposited a total energy typical of a minimum-ionizing particle crossing the Si frame, suggesting that smaller energy depositions spread thermal signals across the array through the SiN$_\mathrm{x}$ membrane. Planned pixel-to-pixel coincidence screening for similar events in NewAthena/X-IFU is likely to reduce the background from cosmic rays not recorded by its anti-coincidence detector.

While the XRISM gate valve remains closed, the Micro-X spectrum complements Resolve by measuring the Ne, Mg, Si, and Fe-L emission below 2~keV. A joint fit with the Resolve observations of Cas~A~\citep{Plucinsky2025, Agarwal2026} would break the temperature--ionization degeneracy of the Fe-rich ejecta through Fe~K and constrain the hot plasma phase and the thermal/non-thermal continuum partition above 2.5~keV. It would also refine the Micro-X gain scale and flux calibration and allow a direct test for CX through the Si~\textsc{xiii} and Si~\textsc{xiv} high-$n$ transitions near 2.41~keV and 2.63~keV. A co-spatial Chandra ACIS spectrum, with an independent response, would provide a check on mismodeled Fe-L emission and on the continuum. It would also constrain interstellar absorption and possible ice on the IR filters, which motivated excluding data below 0.7~keV~\citep{porter_xqc_2000, Crowder:2012}.

\section*{}

We gratefully acknowledge the technical support of Ernie Buchanan, John Bussan, Travis Coffroad, Sam Gabelt,
Rob Hamersma, Kurt Jaehnig, Frank Lantz, Ken Simms, Tomomi Watanabe, George Winkert, and Mike Witthoeft.
We also gratefully acknowledge the support of the NASA Wallops Flight Facility (WFF) and WSMR teams, whose significant efforts quite literally got us off the
ground: Dave Brooks, Chuck Brodell, Max King, Adam Blake, Bob Camiano, Eric Taylor, John Peterson, Cliff Murphy, Freddy Ayala, Tom Shockley, Rob Marshall, Tom Russell, Jim Diehl, Nate Wroblewski, Charlie Kupelian, John Young, Lupe Archuleta, Christian Najar, Chris Garza, and countless others who stepped up
to provide their time and expertise. Micro-X has been supported by NASA grants NNX10AE25G, NNX13AD02G,
NNX14AM57H, NNX16AL94G, NNX17AC96G, 80NSSC18K1445, 80NSSC20K0430, 80NSSC21K1856, and the MIT
Marble Foundation. Part of this work was performed under the auspices of the U.S. Department of Energy by
Lawrence Livermore National Laboratory under Contract DE-AC52-07NA27344.

\appendix
\section{Full Array Pixel Performance}
\label{ap:performance}

\begin{figure*}[tb]
    \centering
    \begin{tabular}{ c c }
        \includegraphics[width=0.45\textwidth]{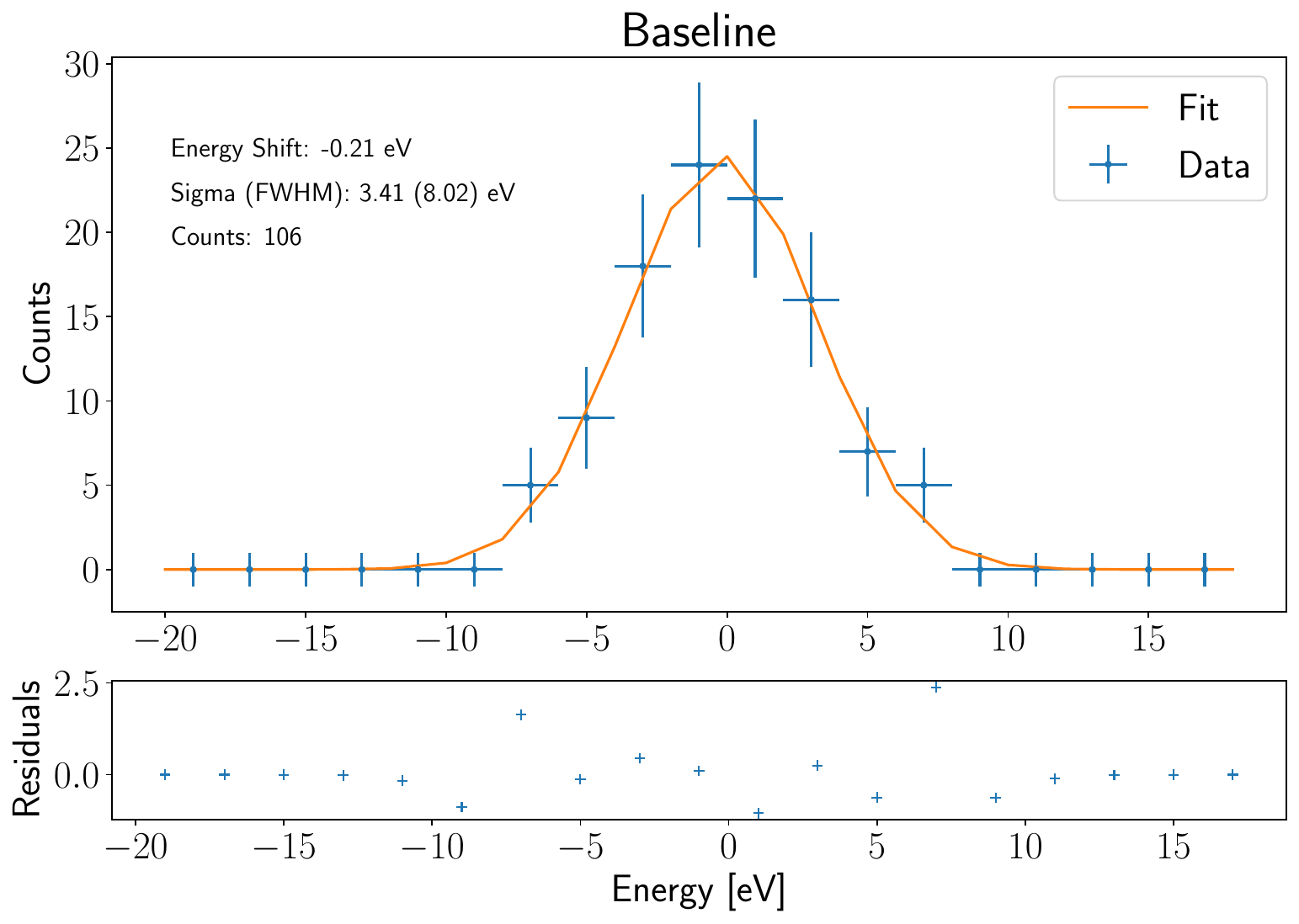} &
        \includegraphics[width=0.45\textwidth]{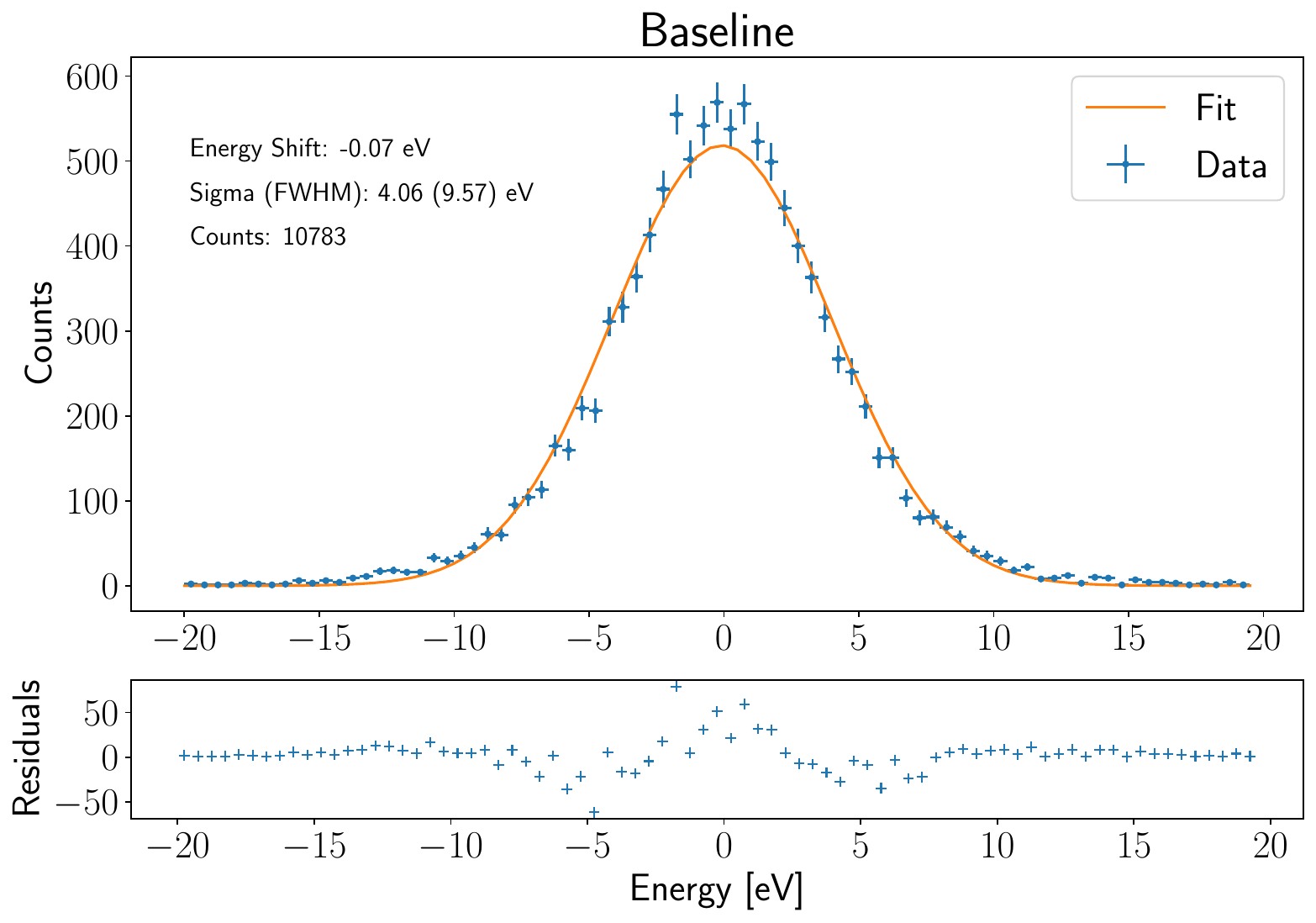} \\
        \includegraphics[width=0.45\textwidth]{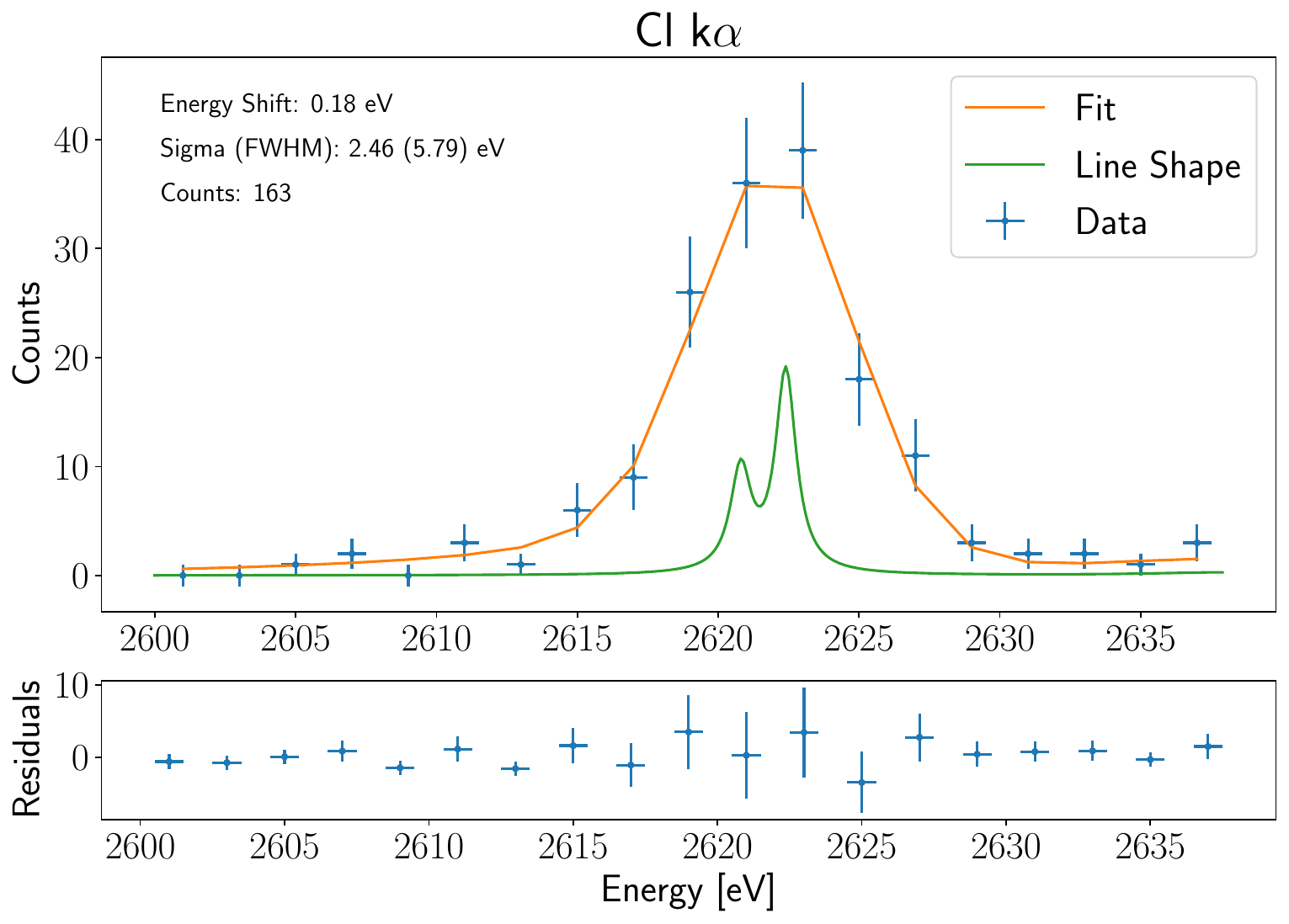} &
        \includegraphics[width=0.45\textwidth]{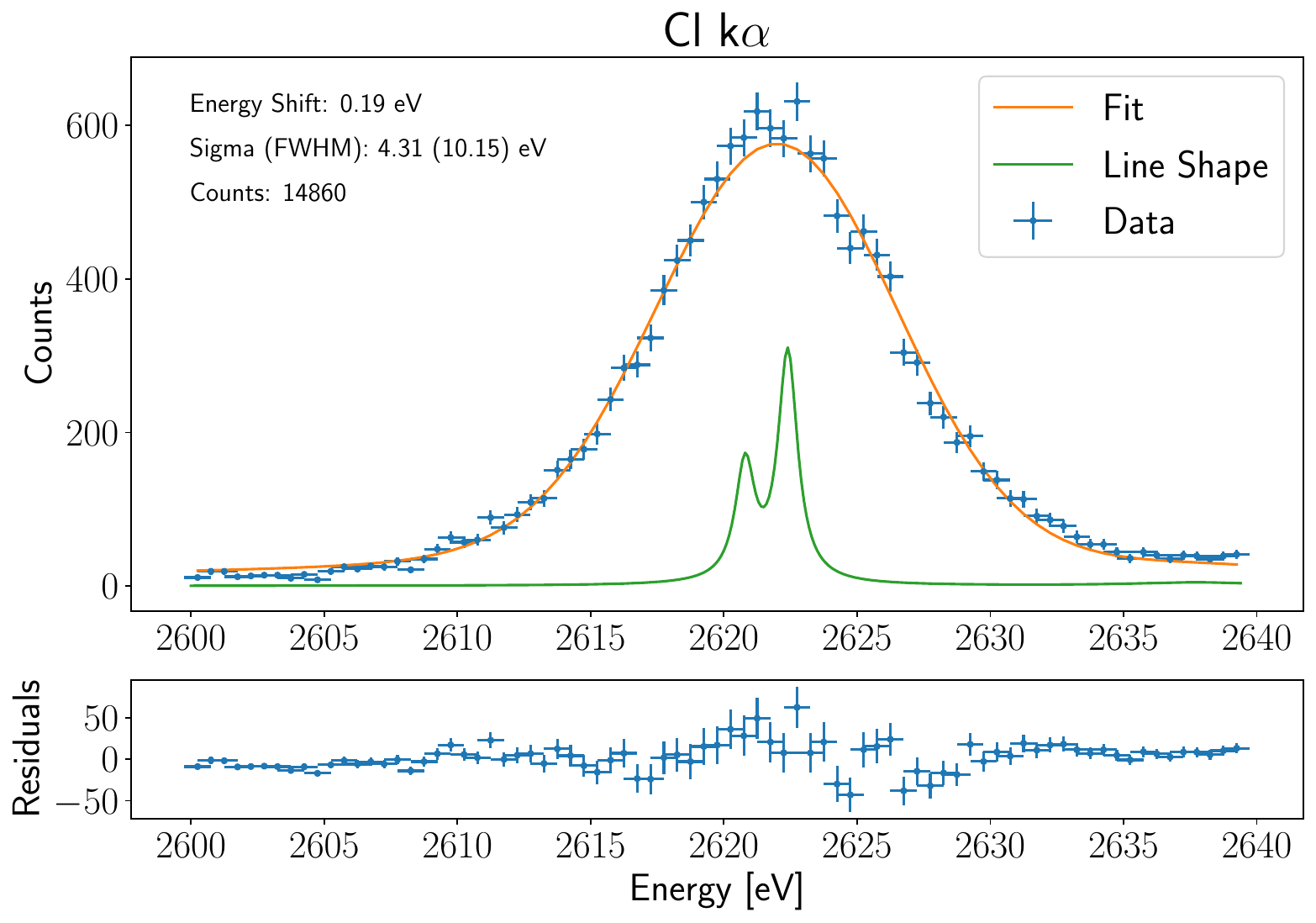} \\
        \includegraphics[width=0.45\textwidth]{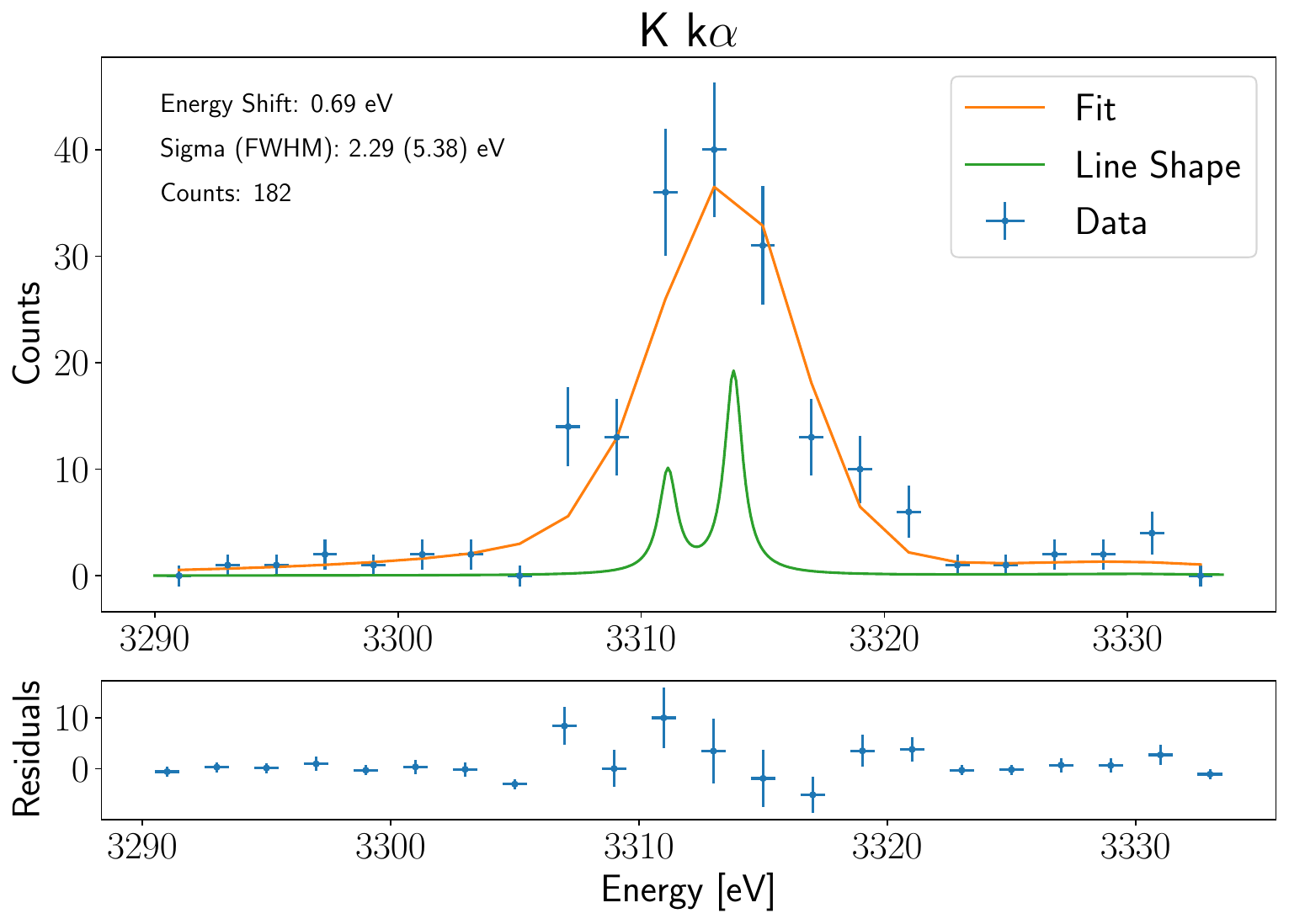} &
        \includegraphics[width=0.45\textwidth]{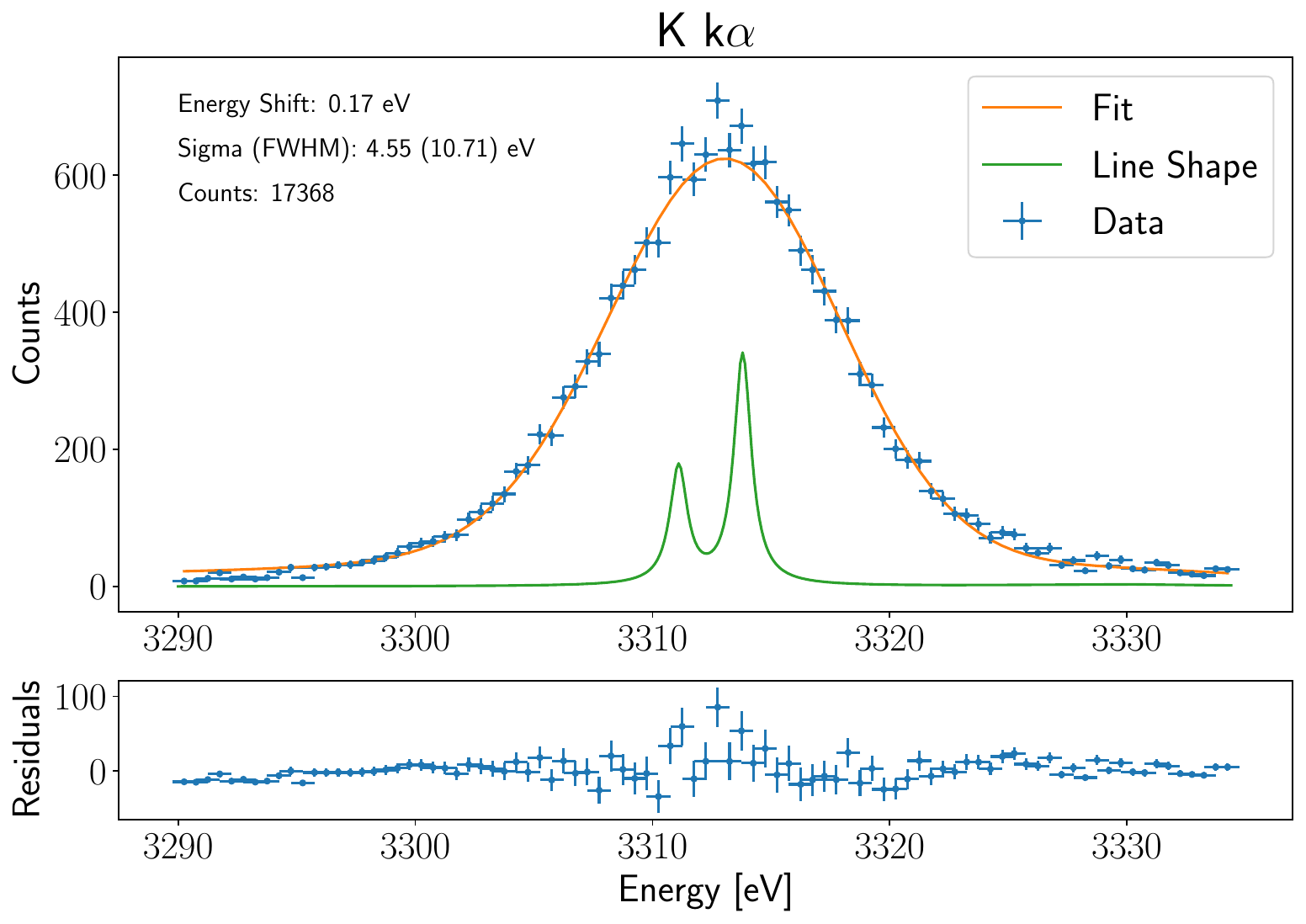}
    \end{tabular}
    \caption{Example fits to in-flight calibration data for pixel XC06 (left) and the full co-added array (right). Fits to random-triggered noise (top), Cl~K$\alpha$ (center), and K~K$\alpha$ (bottom). Low-energy tail parameters were fixed for all fits. The co-added calibration line fits shown here display a worse energy resolution than the Cas~A weighted RMF discussed in Section~\ref{sec:dE} due to the inclusion of poorly behaved pixels along the edges of the array.}
    \label{fig:ap-cal-line-fits}
\end{figure*}

\begin{figure*}[tb]
    \centering
    \begin{tabular}{ c c }
        \includegraphics[width=0.45\textwidth]{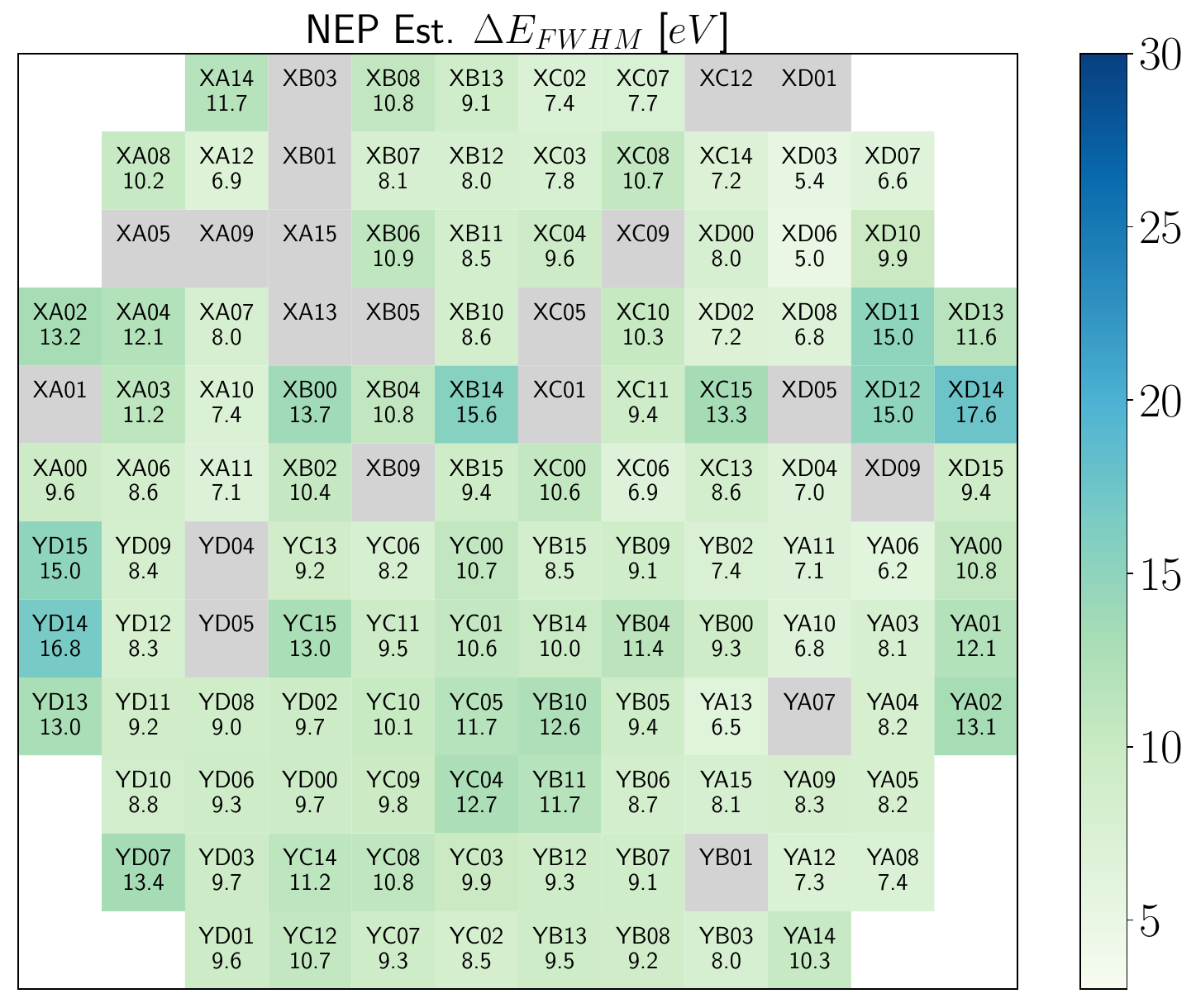} &
        \includegraphics[width=0.45\textwidth]{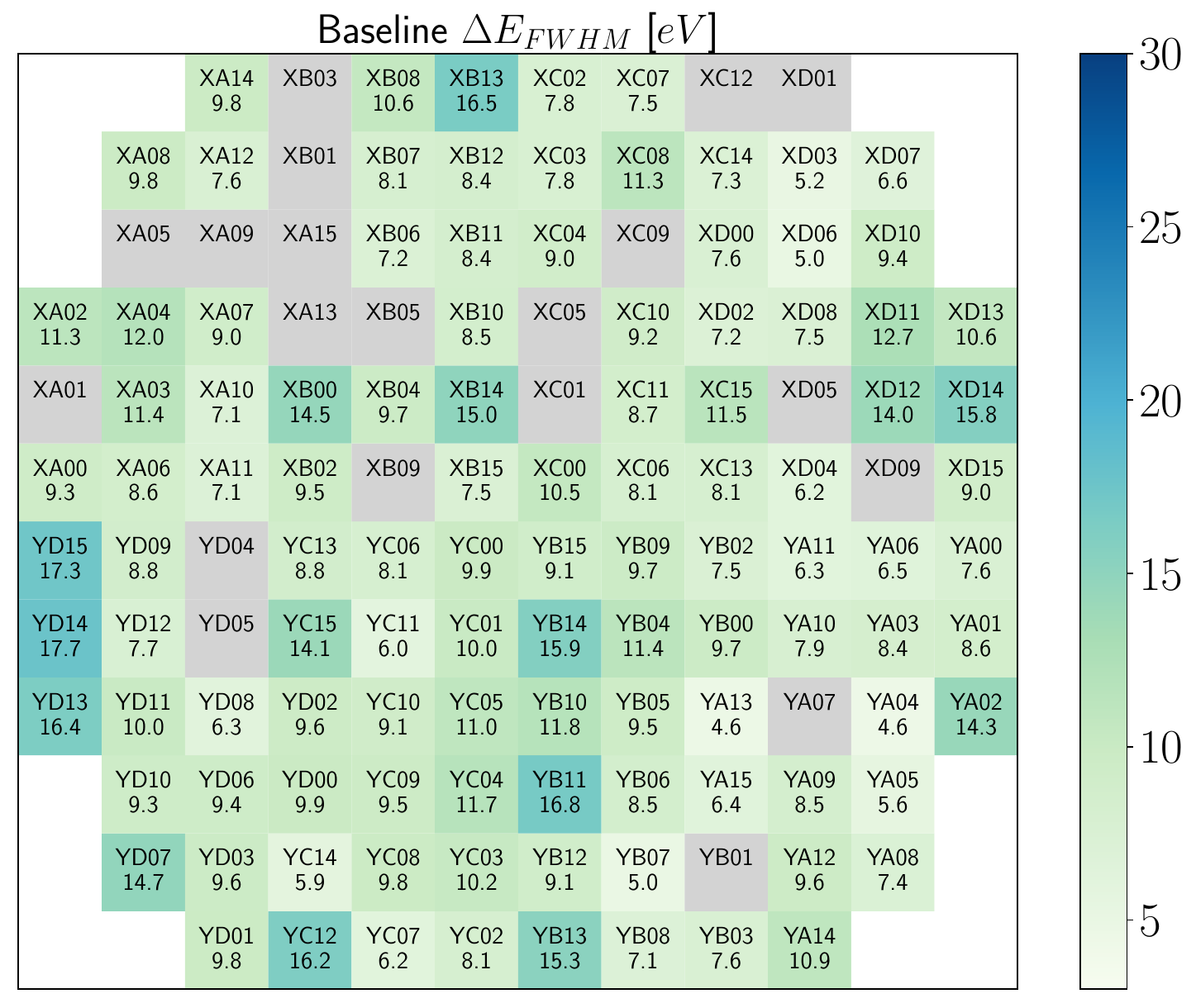} \\
        \includegraphics[width=0.45\textwidth]{sections/Detector_Analysis/figures/clka_fwhm_map_SV.pdf} &
        \includegraphics[width=0.45\textwidth]{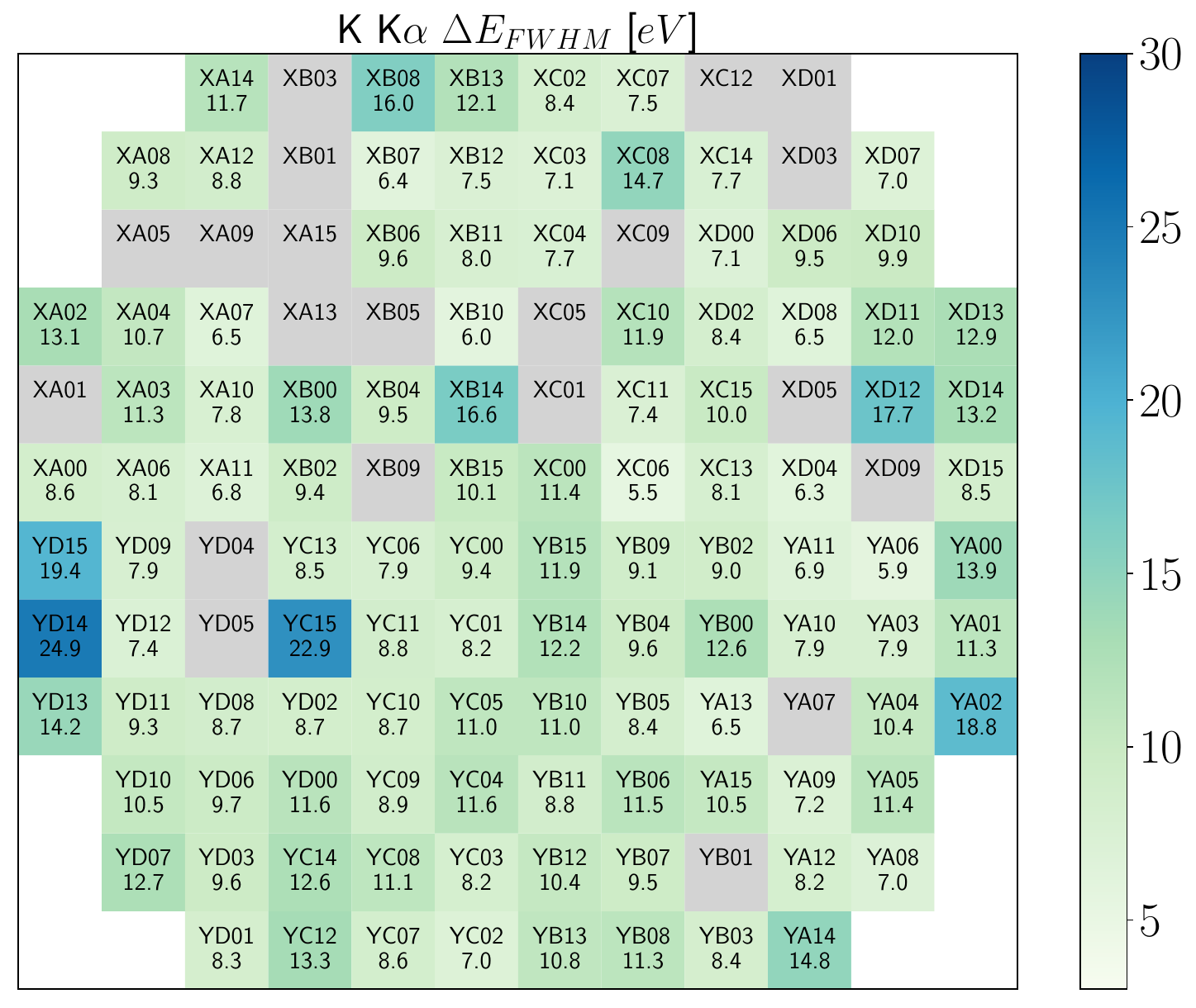} \\
    \end{tabular}
    \caption{Pixel energy resolution estimates during the Cas~A observation by NEP-estimated $\Delta E_{\mathrm{FWHM}}$ (top-left) and calibration-line fits to randomly triggered noise (top-right), Cl K$\alpha$ (bottom-left), and K K$\alpha$ (bottom-right). Example fits for pixel XC06 are shown for each energy resolution estimate in Figure~\ref{fig:ap-cal-line-fits} (left).}
    \label{fig:ap-fwhm_maps}
\end{figure*}

The full-array results of Section~\ref{sec:Detector} are shown in Figure~\ref{fig:ap-cal-line-fits}, which shows fits to the baseline (noise) traces, Cl~K$\alpha$, and K~K$\alpha$ calibration lines for an example pixel and the co-added array, and Figure~\ref{fig:ap-fwhm_maps}, which shows array maps of the corresponding per-pixel fits to the baseline and calibration lines, as well as an energy resolution estimate derived from the noise-equivalent power (NEP). The co-added Cl~K$\alpha$ fit width (10.2~eV~FWHM) is higher than the FWHM of the co-added RMF at the same energy (8.4~eV) primarily due to the difference in how the pixels are weighted. Here, all pixels receive a roughly equal weight due to the flat illumination of the array by the calibration source, whereas the RMF is weighted by counts in the science band. Pixels near the end of the multiplexed row order are known to pick up additional RF noise and 77.5~Hz noise due to the layout of bias lines in the multiplexing electronics stacks. These high-susceptibility bias lines generally correspond to pixels at the edge of the array where fewer Cas~A counts were recorded.

\section{Observation Files}
\label{ap:files}

The Micro-X observation data and instrument calibrations will be made available as XSPEC compatible files. The binned spectrum will be available as \texttt{MicroX\_CasA.pi} with the raw event energies and associated reduced quantities available in the event file \texttt{MicroX\_CasA.evt}. The Ancillary Response File (ARF) for the instrument is \texttt{MicroX\_CasA.arf}, which includes the mirror effective area, IR filter transmission, and detector quantum efficiency. A second ARF will be available that includes attenuation by 1~$\mu$m of ice on the outermost IR filter. Redistribution matrix files (RMFs) will be available for each pixel, with a co-added RMF available as \texttt{MicroX\_CasA.rmf} created with the \texttt{ftaddrmf} task from FTOOLS, weighted by counts in the science band as described in Section~\ref{sec:rmf}.

Table~\ref{tab:RQs} lists the analysis flags and reduced quantities derived for each pulse trace that are available in the observation event file for data reduction. Quantities with the ``F" prefix are boolean values that detail how a pulse was processed according to Section~\ref{sec:XrayPulseProc}. Those with the ``P" prefix are calculated globally for each TES pixel, and therefore cuts applied on such quantities remove all pulses from pixels outside the cut values.

\begin{deluxetable*}{llc}
    \tablecaption{Reduced Quantities and Flags in the Observation Event File\label{tab:RQs}}
    \tablehead{
      \colhead{Name} & \colhead{Description} & \colhead{Unit}
    }
    \startdata
        \multicolumn{3}{c}{Pixel Flags and Related Values} \\
        \hline
        \texttt{P\_KKA\_FWHM} & FWHM of K K$\alpha$ calibration line & eV \\
        \texttt{P\_CLKA\_FWHM} & FWHM of Cl K$\alpha$ calibration line & eV \\
        \texttt{P\_BASELINE\_FWHM} & FWHM of line fit to randomly triggered noise & eV \\
        \texttt{P\_KKA\_SHIFT} & Energy offset of K K$\alpha$ fit from nominal line energy & eV \\
        \texttt{P\_CLKA\_SHIFT} & Energy offset of Cl K$\alpha$ fit from nominal line energy & eV \\
        \texttt{PF\_GAIN\_USED\_KKB}\tablenotemark{a} & True if the K K$\beta$ line was used in the gain curve & \nodata \\
        \texttt{PF\_GAIN\_USED\_MNKA} & True if the Mn K$\alpha$ line was used in the gain curve & \nodata \\
        \texttt{PF\_CORR\_APPLIED\_*} & True if the specified correction was accepted & \nodata \\
        \hline
        \multicolumn{3}{c}{Pulse Flags and Reduced Quantities} \\
        \hline
        \texttt{TRIG\_TIME} & Time of the event trigger since ignition (T = 0) & s \\
        \texttt{PHA0} & Primary pulse amplitude estimate without varied pulse arrival time & A \\
        \texttt{PHA} & Primary pulse amplitude estimate with varied pulse arrival time & A \\
        \texttt{LAGPHASE} & Primary pulse arrival time relative to trigger & sample \\
        \texttt{SLOPE} & Fit slope of trace & A sample$^{-1}$ \\
        \texttt{MEANBASE} & Fit DC baseline of trace & A \\
        \texttt{RISETIME} & Pulse rise time calculated from the slope at 50\% amplitude on the rising edge & ms \\
        \texttt{MFPHI} & Phase of the 77.5~Hz pickup from the MF data cycle at \texttt{TRIG\_TIME} & rad \\
        \texttt{CHISQ} & Reduced $\chi^2$ statistic of MP trace fit & \nodata \\
        \texttt{F\_SINGLE\_PULSE} & True if the primary pulse is the only trigger in the trace & \nodata \\
        \texttt{F\_NAN\_IN\_TRACE} & True if any value in the trace is NaN & \nodata \\
        \texttt{F\_NAN\_IN\_PRETRIG} & True if any value in the 1024 samples before the trace trigger is NaN & \nodata \\
        \texttt{F\_NAN\_NEAR\_PULSE} & True if any value in the 300 samples after the trace trigger is NaN & \nodata \\
        \texttt{F\_XTALK} & True if a known crosstalk source pixel triggered during the trace & \nodata \\
        \texttt{F\_XTALK\_COINCIDENCE} & True if a crosstalk trigger is within [$-100$, $+200$] samples of \texttt{TRIG\_TIME} & \nodata
    \enddata
    \tablecomments{Quantities are available for each triggered trace. The prefix
    \texttt{P} marks values calculated once per pixel, \texttt{PF} marks boolean
    pixel flags, and \texttt{F} marks boolean pulse flags. The asterisk in
    \texttt{PF\_CORR\_APPLIED\_*} stands for the name of the correction. MF is major
    frame, and MP is multi-pulse.}
    \tablenotetext{a}{True for all pixels except XD03, which unlocked on K~K$\beta$
    pulses.}
\end{deluxetable*}

\clearpage
\bibliography{MicroX-CasA}{}
\bibliographystyle{aasjournal}

\end{document}